\documentclass[prd,aps,
amsmath,onecolumn,superscriptaddress,amssymb,nofootinbib,preprintnumbers,longbibliography]{revtex4-2}
\usepackage{graphicx,array}
\usepackage[hidelinks]{hyperref}
\usepackage{color}
\usepackage[T1]{fontenc}
\usepackage{amsmath,amssymb,slashed,latexsym,xspace}
\usepackage{bm}
\usepackage{float}
\usepackage[normalem]{ulem}
\definecolor{lightblue}{rgb}{0.1, 0.5, 1.0}
\usepackage{lineno}
\usepackage{amsmath,amssymb}

\usepackage{tikz}
\usetikzlibrary{arrows.meta,backgrounds}

\DeclareRobustCommand{\Eq}[1]{Eq.~(\ref{#1})}

\hypersetup{
    colorlinks=true,
    linkcolor=blue,
    filecolor=magenta,      
    urlcolor=blue,
    pdftitle={CSI neutrino mass},
    pdfpagemode=FullScreen,
    citecolor=blue
    }

\begin{document}
\title{
Exploring KATRIN neutrino mass data with Bayesian probabilistic modeling}
\author{Ezequiel Alvarez}\email{sequi@unsam.edu.ar}
\affiliation{International Center for Advanced Studies (ICAS), UNSAM,\\
25 de Mayo y Francia, CP1650, San Mart\'{\i}n, Buenos Aires, Argentina}
\affiliation{CONICET, Argentina}
\author{Luciano Carullo}\email{luchibedia@gmail.com }
\affiliation{International Center for Advanced Studies (ICAS), UNSAM,\\
25 de Mayo y Francia, CP1650, San Mart\'{\i}n, Buenos Aires, Argentina}
\affiliation{Department of Physics, University of Buenos Aires\\ Intendente Guiraldes S/N, CP1428 Buenos Aires, Argentina}
\author{Anabella De Bortoli}\email{debortolianabella@gmail.com }
\affiliation{International Center for Advanced Studies (ICAS), UNSAM,\\
25 de Mayo y Francia, CP1650, San Mart\'{\i}n, Buenos Aires, Argentina}
\affiliation{Department of Physics, University of Buenos Aires\\ Intendente Guiraldes S/N, CP1428 Buenos Aires, Argentina}
%

%
\begin{abstract}
The neutrino mass is a key parameter in cosmology and an important probe of physics beyond the Standard Model. The KATRIN experiment probes the effective electron-neutrino mass through precision measurements of the tritium beta-decay spectrum near its endpoint. Its standard analysis treats the squared neutrino mass as a fit parameter and, using a prescription to extend the spectrum for $m_\nu^2<0$, constructs confidence intervals in the physical region. We present an alternative Bayesian framework that dispenses with this prescription and directly parametrizes the physical neutrino mass, $m_\nu\geq 0$, while allowing selected components of the spectral model to vary jointly with it. Motivated by their sizable contributions to the measured spectral shape, we introduce flexibility in the electron–tritium scattering energy-loss distribution and the molecular final-state distribution. We assign phenomenological, uncalibrated priors centered on their nominal predictions, allowing controlled variations subject to some physical constraints. When applied to KATRIN data, the framework yields a marginalized neutrino-mass posterior concentrated near zero and constraints broadly consistent with KATRIN’s reported limits. We also analyze a near-endpoint subset of the data for which the signal is largely insensitive to the inelastic scattering energy-loss distribution. This restricted analysis yields similar mass constraints and motivates further study of its sensitivity to modeling uncertainties.  We discuss the limitations of this initial analysis and possible refinements of the framework, as well as the steps needed to assess the robustness of its conclusions.

\end{abstract}
\maketitle

\newpage
\tableofcontents
\section{Introduction}
Proposed by Pauli in 1930 \cite{pauli}, the neutrino was first directly detected in 1956 through inverse beta decay using reactor antineutrinos \cite{Cowan1956}. In 1998, Super-Kamiokande reported compelling evidence for atmospheric-neutrino oscillations, establishing that neutrinos have nonzero masses \cite{Fukuda1998}. Although oscillation measurements determine differences between squared masses, establishing the absolute neutrino-mass scale remains a longstanding experimental challenge. This scale is important for cosmological models \cite{Lesgourgues2012}, particularly predictions of structure formation \cite{Lesgourgues2006}, and provides a crucial constraint on extensions of the Standard Model that explain the origin of neutrino masses \cite{deGouvea2016}. Recent cosmological analyses place upper limits as stringent as $\sum_i m_i \lesssim 0.06\,\mathrm{eV}$ at 95\% confidence within the standard $\Lambda$CDM model \cite{cosmoneutrinos}. These bounds are indirect and depend on the assumed cosmological model and combination of datasets, in contrast to KATRIN’s direct laboratory measurement based on the kinematics of tritium beta decay. Neutrino properties also play a central role in a broad range of high-energy physics experiments and theoretical frameworks, further underscoring the importance of determining their absolute mass scale. Meeting this challenge requires outstanding experimental precision. By combining cleverly designed instrumentation with exceptional control of systematic effects, the KATRIN experiment \cite{details} probes the squared effective electron-neutrino mass $m_\nu^2=\sum_i |U_{ei}|^2m_i^2$ through precision measurements of the tritium beta-decay spectrum near its endpoint, with an ambitious design sensitivity of $0.2\,\mathrm{eV}$ at 90\% confidence in the 2004 Design Report \cite{designreport}. 

On the other hand, advances in computational statistics and probabilistic programming in recent years have made increasingly complex Bayesian models practical to implement and explore. In particular, developments in automatic differentiation, gradient-based Monte Carlo sampling, and computational diagnostics facilitate joint inference over physical parameters and flexible multi-variable models. These developments have expanded our ability to construct and fit complex generative models, in which observations are modeled to arise from probability distributions governed by unknown parameters and latent variables. Such models can explicitly represent physical processes and incorporate prior knowledge, allowing parameters to be inferred jointly while propagating their correlations. Probabilistic programming frameworks such as {\tt Stan} \cite{stan} and {\tt PyMC} \cite{Salvatier2016} have made these methods increasingly accessible, providing tools for model specification, posterior sampling, and diagnostic assessment. Together, these advances motivate exploring complementary approaches to the analysis of precision experiments such as KATRIN.

KATRIN probes the tritium beta-decay spectrum through electron counts measured at different retarding energies during given time intervals \cite{katrin}. Throughout this work we pivot on the analyses and results of Ref.~\cite{katrin}, which contains the latest KATRIN results, therefore for the sake of readability we refer to it as {\it KATRIN's paper}.   The observed rates reflect both the underlying decay spectrum and the experimental response, which the collaboration has extensively characterized and incorporated into its analysis. A slight excess of counts near the endpoint can favor negative values of the {\it fitted} parameter $m_\nu^2$, as seen in their current best fit. Here, we explore a complementary Bayesian approach that restricts the neutrino mass\footnote{For the sake of brevity, throughout this work we refer to the effective electron anti-neutrino mass as the neutrino mass.} to the physical region while introducing phenomenological flexibility in the electron–tritium scattering energy-loss distribution and the molecular final-state distribution. The measured count rates jointly constrain these contributions and the neutrino mass.  Using the KATRIN KNM5 campaign data, in this work we investigate how variations in the spectral model affect mass inference. Shared parameters and latent variables link observations across retarding energies and detector patches, enabling information to be combined consistently while exploiting correlation\footnote{Strictly speaking, we refer to statistical dependence, which is more general than correlation. Following common usage in the field, we use the term ``correlation'' in this broader sense throughout this work.} between parameters.

Importantly, the flexibility introduced in these selected contributions serves not merely to accommodate a possible excess of counts near the endpoint, but to capture information contained in the  {\it shape} of the data. As discussed and illustrated below, Bayes’ theorem combines the likelihood with priors specifying the allowed variations to yield a joint posterior for the model parameters, including the neutrino mass. These priors incorporate physical constraints and regularize otherwise weakly determined parameter combinations, while making the assumptions underlying the inference explicit. In this work we use exploratory priors, meaning that their quantitative specification is phenomenological rather than calibrated to uncertainties in the underlying theoretical calculations.

In this setting, Bayesian probabilistic modeling serves not only as an inference framework but also as a tool for exploratory data analysis. Varying physically motivated priors allows us to probe which features of the inferred spectral contributions are constrained by the measurements and which depend strongly on modeling assumptions. Stability across alternative specifications provides evidence of robustness within the explored model family, whereas sensitivity can expose degeneracies between the neutrino mass and other spectral contributions. Such sensitivity is itself informative: it identifies where additional measurements or stronger theoretical constraints may be needed. Throughout this work we find that the dependence of the posterior on the parameters suggests where data-taking can be more informative.   Each posterior remains conditional on its assumed likelihood and priors; exploring these assumptions does not, by itself, establish calibrated uncertainty for the physical quantities. We therefore interpret this analysis as an investigation of the information and ambiguities contained in the data, rather than as a replacement for the collaboration's validated neutrino-mass analysis.  In any case, we do compare our posterior on the neutrino mass with KATRIN's reported results and find it consistent.

The remainder of this paper is organized as follows. Section~\ref{sec:experiment} introduces the KATRIN experimental setup, emphasizing the features relevant to our analysis. Section~\ref{sec:techniques} describes the choice of model parameters and their priors, including the allowed spectral variations. Section~\ref{sec:model} presents the full probabilistic model, and Section~\ref{sec:results} reports the results obtained from the KATRIN KNM5 campaign data \cite{zenodo}. Section~\ref{sec:discussion} contains an assessment on the results (\ref{sec:assessment}) where we discuss their interpretation and implications and an outline (\ref{followup}) of the further work needed to explore the robustness of the findings and refine the analysis.  Finally, Section \ref{sec:conclusions} contains the conclusions of this work.  We review the numerical {\tt spline} method in Appendix \ref{spline} and give more details on the inferred posterior in Appendix \ref{details}.

\section{KATRIN experiment and phenomenology: Relevant aspects for this work}
\label{sec:experiment}

The KATRIN experiment was designed by combining a high-luminosity gaseous molecular tritium source where beta decay takes place, and a high-resolution spectrometer based on the Magnetic Adiabatic Collimation with Electrostatic (MAC-E) filter technique. Since the decaying tritium nucleus is bound within a molecule, the daughter molecular ion can occupy different rotational, vibrational, and electronic states. The corresponding excitation energies and transition probabilities define the molecular Final-State Distribution (FSD) \cite{Doss2006}, which determines the contribution of each molecular state to the beta-decay spectrum. In addition, the finite temperature of the source leads to Doppler broadening of the electron spectrum due to the thermal motion of the decaying molecules. This effect can be incorporated as a smearing of the FSD, providing an effective approximation to its impact on the spectrum. As electrons propagate through the source, they may undergo inelastic scattering with tritium molecules, resulting in energy losses that modify their initial spectrum. The probability of a given number of scattering events depends on the source column density and the inelastic scattering cross section. The resulting energy-loss distribution is obtained through successive convolutions of the single-scattering distribution. Further energy losses may arise from cyclotron radiation emitted by electrons traveling through the magnetic transport system.

The main spectrometer operates as a MAC-E filter, converting transverse electron momentum into longitudinal momentum through adiabatic motion in a decreasing magnetic field. An electrostatic retarding potential then selects electrons according to their kinetic energy, with a finite resolution determined by the magnetic-field configuration. This way, rather than measuring the differential electron energy spectrum directly, KATRIN measures the integrated electron rate above the retarding energy. Measurements are performed at a discrete set of retarding potentials, comprising 28 voltage setpoints in the KNM5 dataset considered in this analysis. The spectrometer response is described by the transmission function, which accounts for the probability that an electron reaches the detector at a given retarding energy. The transmitted electrons are recorded by a pixelated focal-plane detector, whose pixels are grouped into 14 patches arranged in concentric rings, providing radial information on the detected electron distribution.

All these effects must be incorporated into the theoretical description of the measured spectrum. The integrated spectrum at a given retarding energy is obtained by integrating the beta-decay spectrum, including the molecular final states, over electron energies above the retarding energy, weighted by the spectrometer transmission function, which accounts for the relevant energy-loss contributions during transport. To gain a comprehensive understanding of the experiment and its underlying spectral model, it is important to examine how variations in the model parameters affect the shape of the expected integrated spectrum. In particular, the endpoint energy $E_0$, and the neutrino mass $m_\nu$, play a fundamental role in determining its behavior near the endpoint. The former produces a displacement of the spectrum along the energy axis, while the latter modifies both its curvature and shifts the point at which the integrated transmitted spectrum vanishes relative to the endpoint energy.

In its analyses, the KATRIN Collaboration employs an extension of the standard spectral model that allows negative values of $m_\nu^2$, allowing it to be treated as a free fit parameter \cite{details}. This phenomenological parametrization allows for non-zero electron counts above the nominal endpoint and enables unconstrained statistical inference. In contrast, in this work we restrict $m_\nu$ to non-negative values, ensuring that it remains as a physical parameter and explore how variations in the energy-loss distribution due to inelastic scattering and in the molecular FSD affect the integrated spectrum. The former is described through a parameter $\alpha$ that generates a family of energy-loss distributions, whereas the latter is modeled as a combination of four Gaussian components centered at energies to approximate the molecular theory. Here, we illustrate how these ingredients affect the integrated spectrum to provide an intuitive understanding of the experimental setup, deferring their explicit formulations to the following section.

\begin{figure}[htbp]
    \centering

    \begin{minipage}[t]{0.33\textwidth}
        \centering
        \includegraphics[width=\linewidth]{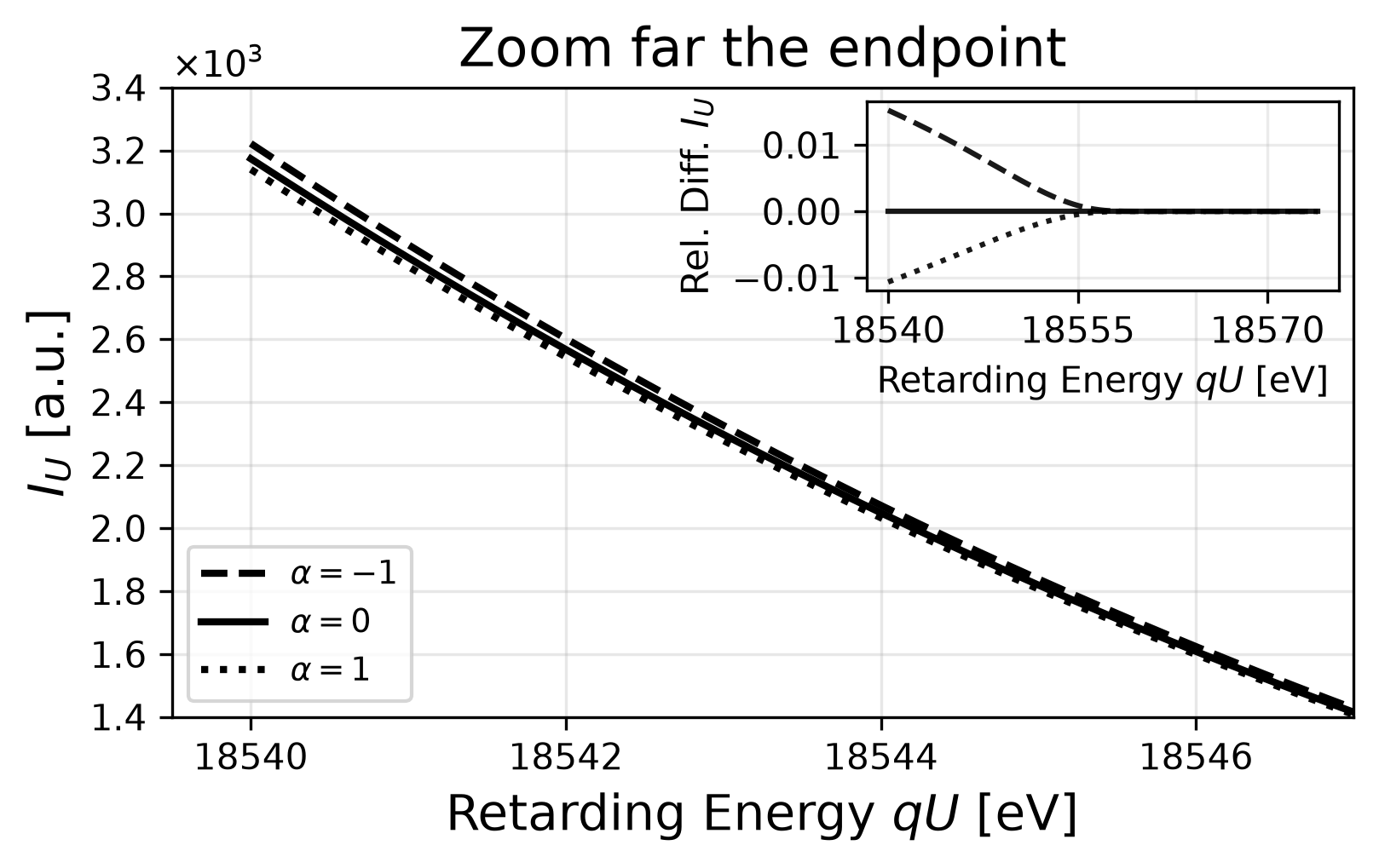}
        \par\vspace{2pt}
        (a)
    \end{minipage}\hfill%
    \begin{minipage}[t]{0.33\textwidth}
        \centering
        \includegraphics[width=\linewidth]{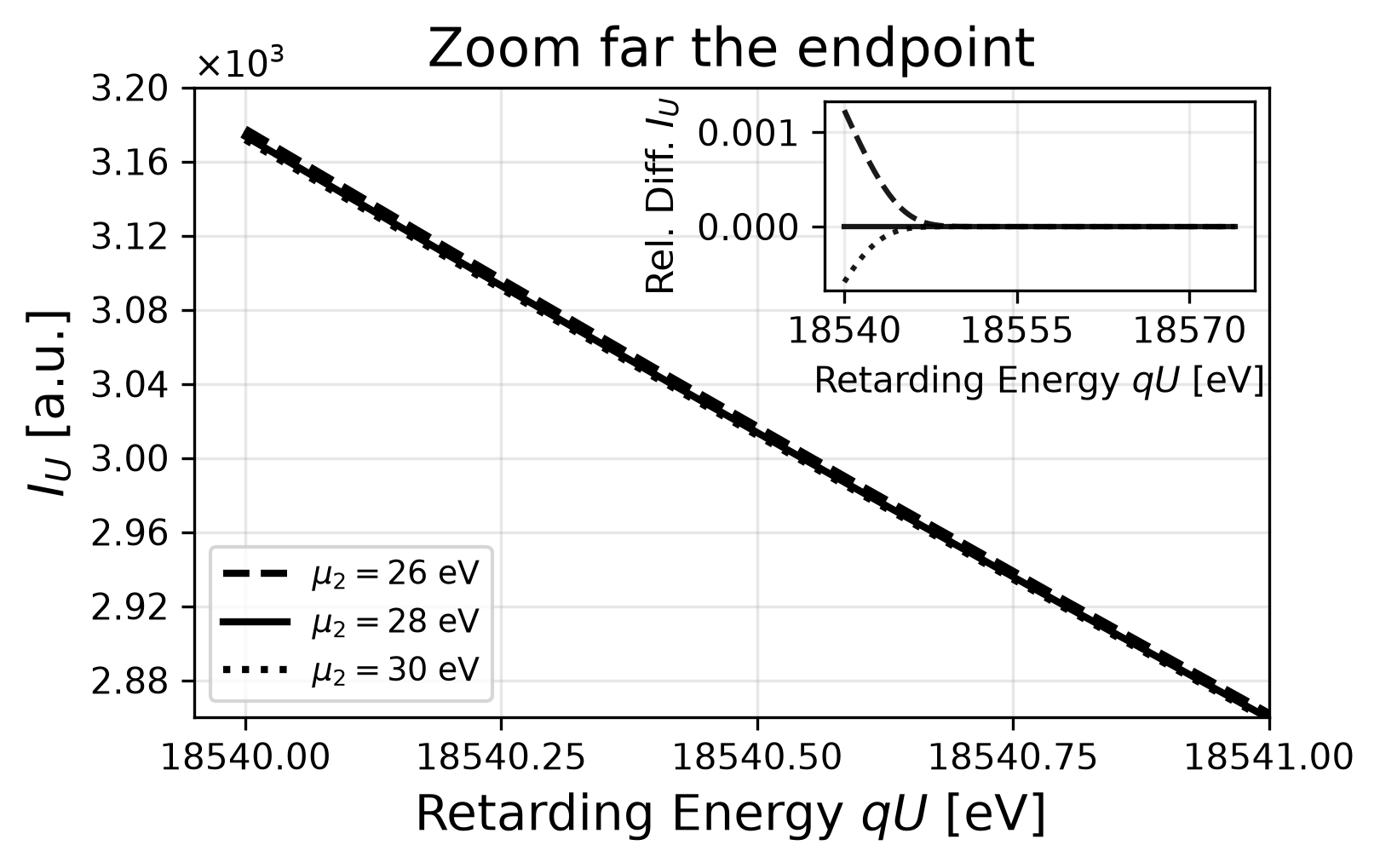}
        \par\vspace{2pt}
        (b)
    \end{minipage}
    \begin{minipage}[t]{0.33\textwidth}
        \centering
        \includegraphics[width=\linewidth]{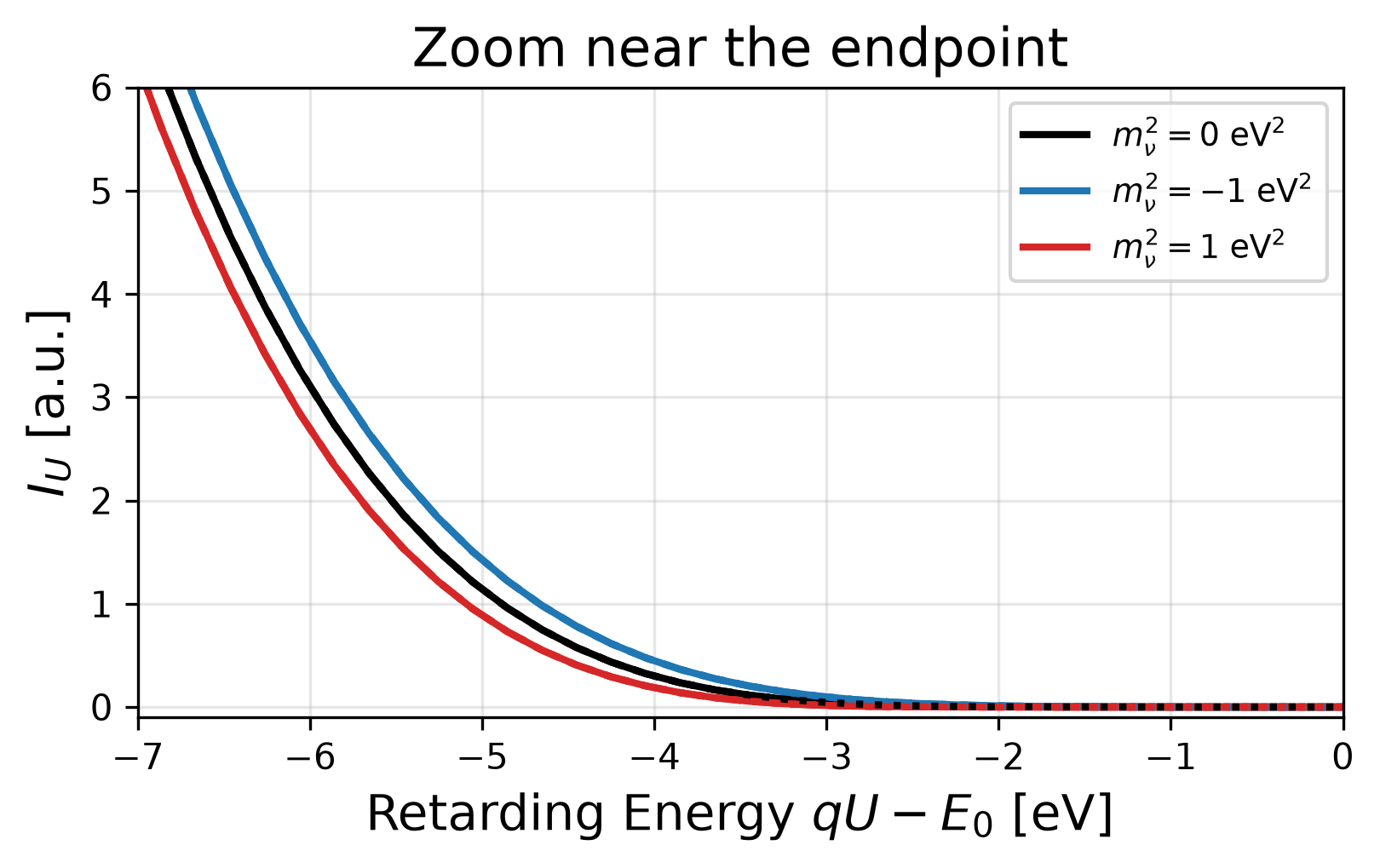}
        \par\vspace{2pt}
        (c)
    \end{minipage}

	\caption{Benchmark points to showcase the dependence of the integrated spectrum $I_U$ with (a) the electron--tritium scattering energy-loss function (controlled by $\alpha$, see next section), (b) the final state distribution of the tritium molecule energy levels (here showing $\mu_2$, see next section), and (c) the squared neutrino mass ($m_\nu^2$). The comparison shows that variations in $\alpha$ and $\mu_2$ mainly affect the integrated spectrum far below the endpoint, whereas they have no impact near the endpoint, where the spectral shape is sensitive to the neutrino mass.}
    \label{fig:spectrum}
\end{figure}

To understand how these two parameterizations affect the integrated spectrum, it is useful to examine how energy losses due to electron–tritium scattering and molecular excitations contribute to the integrated electron spectrum. Electrons propagating through the tritium source can undergo different numbers of inelastic scattering events. The total energy-loss probability distribution is therefore constructed as a weighted sum over the possible number of scatterings, where each contribution is given by the corresponding scattering probability multiplied by the energy-loss distribution after that number of events. The zero-scattering contribution corresponds to electrons that preserve their initial energy. The first non-zero energy-loss contribution is concentrated around an energy loss of approximately 12 eV. Consequently, electrons detected at retarding energies sufficiently close to the endpoint cannot have undergone inelastic scattering, since their initial energies would not be high enough to overcome both the retarding energy and the energy lost during the collision. The precise transition is somewhat broadened by the energy distributions involved and the finite spectrometer resolution. A similar argument applies to the molecular final-state distribution, its second Gaussian component, with a mean excitation energy of approximately $\mu_2 = 28$ eV, only contributes to the integrated spectrum when the retarding energy is sufficiently far below the endpoint. Figure~\ref{fig:spectrum} illustrates these dependencies by showing the integrated spectrum as the values of the parameters $\alpha$, $\mu_2$, and $m_{\nu}^2$ vary. The first two plots show the effects of varying $\alpha$ and $\mu_2$, respectively, with insets displaying the relative differences with respect to their nominal values. As discussed above, both parameters modify the integrated spectrum at retarding energies sufficiently far below the endpoint, consistently with the characteristic energy-loss and excitation scales associated with each process. The relative differences are considerably smaller for variations in $\mu_2$ than in $\alpha$. This is also related to the characteristic energy scales of each process, molecular excitations redistribute electrons approximately 28 eV below the endpoint, where the integrated spectrum is already much larger, resulting in a smaller relative change. In contrast, scattering affects the spectrum around 12 eV below the endpoint, where the integrated spectrum is comparatively lower, leading to larger relative differences. Finally, the third plot shows a zoomed-in region near the endpoint, illustrating the sensitivity of the integrated spectrum to variations in the squared neutrino mass. Unlike the other two parameters, whose effects become negligible in this region, $m_\nu^2$ modifies the spectral shape and the rate at which the spectrum approaches zero at the endpoint. Understanding these dependencies is essential for the statistical analysis, as it allows us to identify which parameters must be allowed to vary simultaneously to reproduce the observed spectral shape.

\section{Bayesian techniques on KATRIN's leading features}
\label{sec:techniques}

Bayesian probabilistic modeling describes observations through probability distributions that depend on unknown parameters and latent variables. Bayes' theorem combines the likelihood of the observations with prior distributions for these quantities to obtain their joint posterior distribution. Beyond incorporating independently calibrated prior information, this framework supports exploratory analyses using priors chosen to investigate plausible model variations. Such analyses can provide valuable insights into the system under study: posterior dependencies can reveal parameter degeneracies, identify competing explanations of spectral features, and guide further measurements or model refinement. These insights remain conditional on the adopted model and priors. In a likelihood-dominated regime, posterior constraints may be relatively insensitive to reasonable changes in the priors, allowing informative uncertainty estimates even when the priors have not been independently calibrated. Whether this regime applies must, however, be assessed rather than assumed, and prior insensitivity alone does not establish model adequacy. Bayesian methods have a long history in statistics and are widely used in machine learning and across the sciences; detailed introductions can be found in Refs.~\cite{bishop,blei}.

A key advantage of this framework is its ability to combine information from multiple observations that depend on shared parameters or latent variables, even when those dependencies take different forms. Another advantage is the explicit incorporation of prior knowledge through prior distributions, which can constrain otherwise weakly determined quantities and help regularize inference. Observe that priors play a similar role to the {\it constrained parameters} in KATRIN's paper, however in the current implementation the dependence between these parameters can go beyond a multivariate Gaussian, and therefore eventually capture stronger correlations.    In this work, we allow flexibility in selected model inputs to investigate how the model accommodates the data under the physical constraint of a non-negative neutrino mass, which is one of the main motivations.  

The KATRIN data consist of electron counts measured at different electrostatic retarding potentials. Apart from a small background contribution, these electrons originate from molecular tritium beta decay, whose emitted spectrum can be calculated theoretically. At a given retarding energy, the transmitted spectrum describes the differential energy distribution of electrons that pass through the spectrometer, after accounting for transport through the source and beamline and the spectrometer’s energy-dependent transmission probability. Integrating this spectrum over electron energy gives the predicted signal count rate. In addition to the neutrino mass, the transmitted spectrum depends on several physical and instrumental effects, including electron–tritium scattering, synchrotron energy losses, Doppler broadening due to the thermal motion of the tritium molecules, and variations in the source electric potential. The molecular final-state distribution (FSD) enters the emitted spectrum itself: it specifies the probabilities of populating daughter-molecule states with different excitation energies, thereby determining the energy available to the electron and neutrino in each decay channel. Both the FSD and electron–tritium scattering redistribute spectral weight over energy scales extending to tens of electronvolts (eV), making them natural candidates for an exploratory study of spectral-model sensitivity. Small shifts in these distributions relative to their nominal predictions can introduce additional nuances into the modeled spectral shape, allowing the posterior to capture alternative descriptions of the data within the adopted model assumptions.  Moreover, this flexibility is intended to capture, at an effective level, some of the spectral variations associated with features not modeled explicitly. For example, rather than dividing the tritium source into spatial slices and assigning a separate scattering energy-loss distribution to each slice, we infer a single effective distribution that represents their combined, experimentally weighted contribution. The data thus constrain an aggregate description within the available functional flexibility.

For the scattering energy-loss function, we motivate this exploration by its modeling uncertainty and by the discrepancies discussed following data unblinding in the KATRIN's paper analysis. We therefore provide more flexibility to this function while keeping some physical grounds in its shape. For simplicity, in this initial exploratory study we describe the deviation using a single parameter, as detailed below, rather than the multiparameter description adopted in KATRIN's analysis. For the FSD, our motivation is more exploratory. The molecular calculations of Ref.~\cite{Doss2006} are based on isolated, field-free molecules, with source conditions incorporated through the initial rotational populations and isotopic composition. In the experimental source, interactions with surrounding particles and external fields could, in principle, perturb molecular states or modify their populations. The relevance of such effects to the FSD would require dedicated quantitative assessment. We therefore interpret the flexibility introduced here as a phenomenological sensitivity test, rather than as evidence for environmental shifts of the molecular energy levels. We focus on these two contributions as detailed below, and use the data to constrain their variations jointly with the other fit parameters.  In summary, our primary motivation is to assess the sensitivity of the inferred neutrino mass to deviations in mainly two energy-redistribution mechanisms; determining whether any allowed deviations have a specific physical origin requires additional justification that goes beyond the scope of this exploratory study.

The nominal FSD and electron-scattering energy-loss distributions are described in the KATRIN publications and associated references \cite{katrin, details}. Several approaches can be used to introduce deviations from these predictions. The choice depends primarily on {\it i)} which features of the distributions are allowed to vary, given the underlying physics, and {\it ii)} the computational feasibility of exploring those variations. For example, Gaussian processes can describe smooth deviations from a nominal curve, with suitable constraints to preserve positivity and normalization, whereas Dirichlet distributions can describe variations in normalized bin probabilities, with a concentration parameter controlling their dispersion around the nominal values. Here, we adopt separate parameterizations for the FSD and the scattering energy-loss distribution, tailored to some of the physical features of each.

To introduce flexibility in the energy-loss probability distribution, we start from the nominal parametrization adopted from KATRIN's in-situ precision measurements \cite{scattering}, which combines three Gaussian components with a tail based on the relativistic BED model \cite{Kim2000}. A single parameter $\alpha$ modifies the Gaussian positions, widths, and amplitudes according to
\begin{equation}
\mu_i(\alpha)=\mu_i^{(0)}+d_i\alpha,
\qquad
\sigma_i(\alpha)=\sigma_i^{(0)}e^{b_i\alpha},
\qquad
a_i(\alpha)=a_i^{(0)}e^{(c_i-b_i)\alpha},
\qquad i=1,2,3,
\end{equation}
where the superscript $(0)$ denotes the nominal baseline values, $d_i$ carries units of energy ($\mathrm{eV}$), and $b_i, c_i$ are dimensionless deformation coefficients. The tail contribution above the molecular ionization threshold $E_{\mathrm{ion}} \approx 15.49\,\mathrm{eV}$ is modified by a positive, $\alpha$-dependent factor while preserving $C^0$ continuity at its junction with the Gaussian region, and the full distribution is re-normalized to unity over $[0, E_{\mathrm{max}}]$. The exact numerical values of the nominal parameters and deformation coefficients, along with the analytic junction conditions and normalization scheme, are fully specified in our repository \cite{github}.

\begin{figure}[H]
    \centering
    \begin{minipage}[t]{0.49\textwidth}
        \centering
        \includegraphics[width=\linewidth]{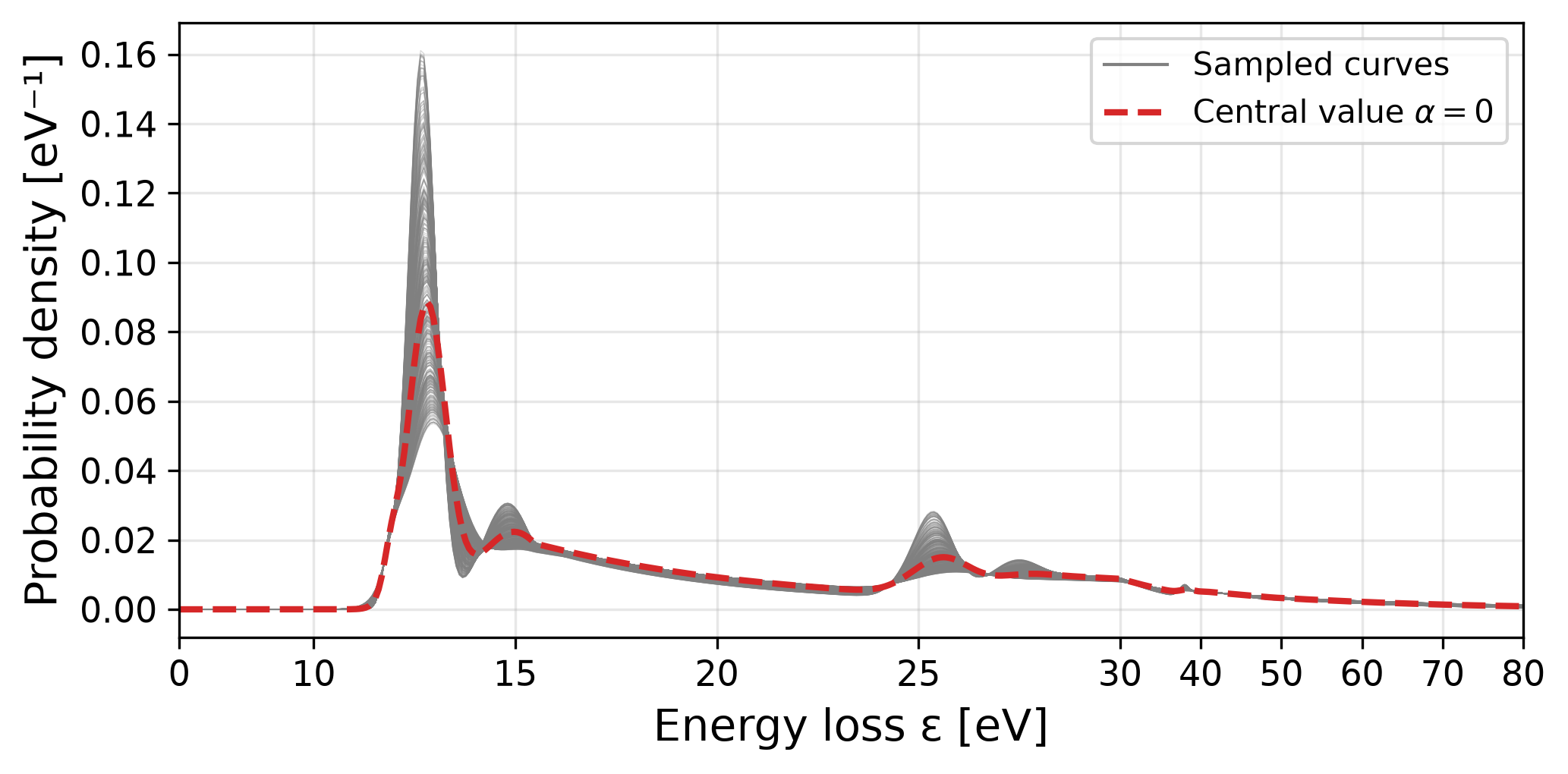}
        \par\vspace{2pt}
        (a)
    \end{minipage}\hfill%
    \begin{minipage}[t]{0.49\textwidth}
        \centering
        \includegraphics[width=\linewidth]{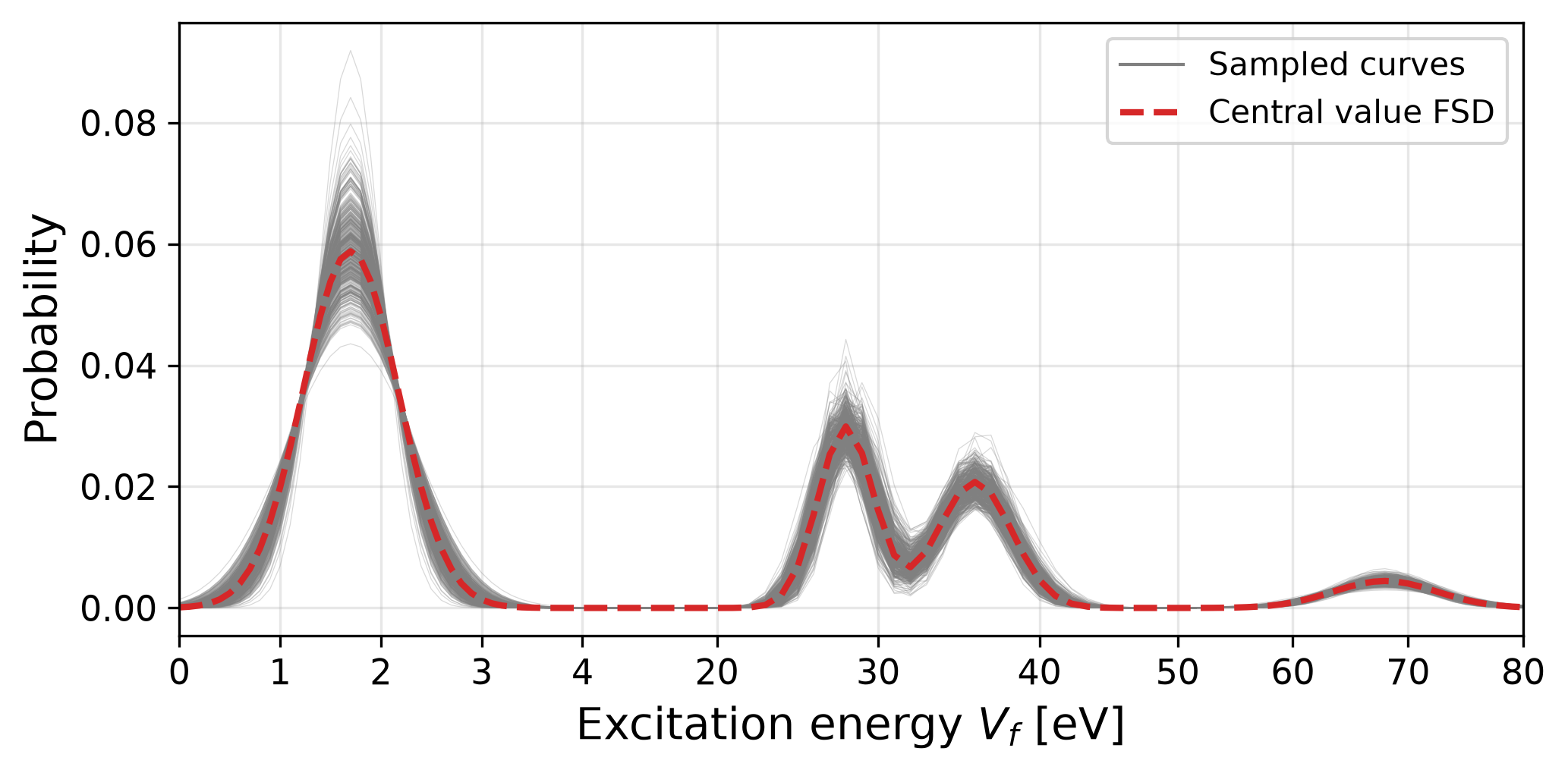}
        \par\vspace{2pt}
        (b)
    \end{minipage}
    \caption{Implemented flexibility for the (a) energy-loss function in electron--tritium scattering and (b) final-state distribution (FSD) of molecular tritium. This flexibility produces specific spectral modifications; fitting these modifications to the data yields posterior distributions for the parameters controlling the shapes of these curves.  Observe the non-linear and not continuous scale of both plots x-axis. }
    \label{fig:flexibility1}
\end{figure}

This construction defines a phenomenological family of correlated variations, rather than a calibrated propagation of uncertainties in the energy-loss function. Crucially, the deformation direction $(d_i, b_i, c_i)$ was chosen a priori to define a smooth, physically plausible family of spectral variations, constructed independently of the KNM5 dataset analyzed in Section~\ref{sec:results}. The resulting dependence on $\alpha$ for the total energy-loss distribution, including up to four scattering events, is illustrated in Fig.~\ref{fig:flexibility1}a. We assign $\alpha$ a standard normal prior truncated to the interval $[-1,1]$, restricting the deformation to the range considered in this analysis.

On the other hand, we represent the FSD phenomenologically as a mixture of four Gaussian components, chosen to approximate the nominal distribution obtained from free molecular calculations \cite{Doss2006}. We allow the component means and standard deviations to vary separately\footnote{One of the means (the first one) is fixed to its nominal prediction to avoid degeneracies in the inference; see below.}, together with their relative weights, subject to positivity and normalization of the latter. The free means have normal priors centered on their nominal values and are constrained to remain ordered. The intrinsic widths also have normal priors centered on their nominal values, restricted to positive values, and a fixed Doppler broadening is added in quadrature. The relative weights follow
\begin{equation}
\boldsymbol{w}\sim
\operatorname{Dirichlet}\!\left(\kappa\boldsymbol{w}^{(0)}\right),
\end{equation}
where $\boldsymbol{w}^{(0)}$ contains the nominal weights and a large $\kappa=2500$ controls small variations around these values. Figure~\ref{fig:flexibility1}b shows the nominal prediction alongside distributions drawn from this prior model, illustrating the range of FSD shapes allowed before conditioning on the data. These variations are intended as a phenomenological exploratory probe of how changes in the FSD can accommodate the data; they are not currently calibrated to uncertainties in a calculation of a tritium molecule in the source plasma, which lies beyond the scope of this work.

In addition to the flexibility introduced in the scattering energy-loss distributions and the FSD, we allow the endpoint energy $E_0$ and the neutrino mass $m_\nu$ to vary. Both parameters affect the predicted electron spectrum and, consequently, the expected KATRIN count rates. We assign $E_0$ a normal prior with mean $18574\,\mathrm{eV}$ and standard deviation $1\,\mathrm{eV}$. In contrast to the primary analysis in KATRIN's paper, which allows negative values of the fitted parameter $m_\nu^2$, we impose the physical constraint $m_\nu\geq 0$. Specifically, we adopt a uniform prior between $0$ eV and $1$ eV, with zero density outside this interval, although we also explore below the effect of a half-normal prior also truncated above $1$ eV.

The model also includes parameters describing the background and the overall signal normalization. These are commonly referred to as \textit{nuisance} parameters. We argue, however, that this label can be misleading --particularly within the Bayesian framework adopted here-- because all parameters and their correlations provide valuable information toward a more complete understanding of the system.  Specifically, we introduce 14 background rates, one for each detector patch, and a common source normalization parameter accounting for uncertainty in the emitted electron rate. These parameters are inferred jointly with the spectral parameters, so that their uncertainties and correlations are propagated through the analysis. To break the approximate degeneracy between the endpoint energy $E_0$ and an overall shift in the FSD energy scale, we fix the mean energy of the first Gaussian component in our FSD parameterization to its nominal value.  

In the following section we define the probabilistic model using the above parameterizations.

\section{The probabilistic model for KATRIN}
\label{sec:model}

In Bayesian probabilistic modeling, one represents a system, including its components and outcomes, through a probability distribution. This does not imply that every aspect of the system is intrinsically random; rather, the framework uses probability to represent our uncertainty and/or ignorance of some of the processes. The advantage of this approach is that, by describing the system through interconnected random variables, observations of some quantities allow us to infer probability distributions for others. This inference is performed using Bayes’ theorem, which also allows to exploit any prior knowledge on the parameters.  This setup is implemented in this work numerically through Hamiltonian Monte Carlo in the probabilistic programming language {\tt Stan} \cite{stan,github}.  

In this first exploratory analysis, we model several aspects of the KATRIN experiment probabilistically. Although additional details and parameters could be included, the model presented below offers a practical balance between computational cost and the relevance of the parameters considered.  

The data measured by KATRIN consist of electron counts at different retarding-potential settings $U_j$, with $j=1,\ldots,J$ ($J=28$ in the KNM5 campaign considered in this work). As described in Section~\ref{sec:experiment}, these electrons originate predominantly from tritium beta decay, with a small background contribution, and several processes modify their energy spectrum before detection. The probability that an electron passes the electrostatic barrier is obtained by integrating the normalized electron spectrum against the transmission function at each setting $U_j$. In the idealized case of a sharp transmission threshold, this reduces to the fraction of the spectrum above the corresponding barrier energy. Together with the source normalization, measurement times, and background rates, these transmission probabilities determine the expected electron counts. Our strategy is to express these expected counts in terms of the parameters to be inferred and construct the likelihood $p(\mathrm{data}\mid\mathrm{parameters})$. The parameters enter the integrands and, in some cases, the integration limits, making numerical evaluation necessary for the model considered here.

At the level of detail adopted in this analysis, the parameters of the probabilistic model are: the means, standard deviations, and weights of the Gaussian components representing the FSD; the luminosity of the tritium source; the endpoint $E_0$ of the tritium beta-decay spectrum; the parameter $\alpha$ controlling the shape of the electron–tritium scattering energy-loss distribution, as explained above; the 14 background rates, one for each patch; and the neutrino mass $m_\nu$, whose prior is restricted to the physical region $m_\nu \geq 0$.

With these definitions, we can write
\begin{equation}
I_U = \sum_l \int_{q\,U}^{E_0 - V_l - m_\nu}
S_l(E)\,\mathcal{T}(E,U)\,\mathrm{d}E ,
\label{I_U}
\end{equation}
where $S_l(E)$ is the contribution to the beta-decay spectrum from the molecular final state with excitation energy $V_l$, including its probability weight, and $\mathcal{T}(E,U)$ is the effective transmission function, including the effects of electron transport. These read
\begin{align}
S_l(E)
&=
P_l\,F(Z,E)\,p_e(E)\,(E+m_e)\,
\epsilon_l(E)\sqrt{\epsilon_l^2(E)-m_\nu^2},
\qquad
\epsilon_l(E)=E_0-V_l-E,
\label{S}
\\
\mathcal{T}(E,U;\alpha)
&=
\frac{1}{\mathcal{N}_\theta}
\int_0^{\theta_{\max}}
\sin\theta\,\epsilon_{\mathrm{det}}(\theta)
\sum_{s=0}^{s_{\max}}
\mathcal{P}_s(\theta)\,
C_s\!\left(E-q\,U-D(\theta);\alpha\right)
\,\mathrm{d}\theta .
\label{transmission}
\end{align}
Here $P_l$ is the probability of the molecular final state with
excitation energy $V_l$, $E$ and $p_e(E)$ are the electron kinetic
energy and momentum, and $F(Z,E)$ is the Fermi function accounting
for the Coulomb interaction. The effective transmission function averages
over the accepted emission angles, weighted by the angular detector
efficiency $\epsilon_{\mathrm{det}}(\theta)$, with normalization
$\mathcal{N}_\theta=\int_0^{\theta_{\max}}
\sin\theta\,\epsilon_{\mathrm{det}}(\theta)\,\mathrm{d}\theta$.
The quantity $\mathcal{P}_s(\theta)$ is the probability of $s$
scatterings, averaged over the source column depth, and
$C_s(x;\alpha)$ is the cumulative distribution of the corresponding
total energy loss, with $C_0(x)=\Theta(x)$ for unscattered electrons.
The angular threshold $D(\theta)$ accounts for the magnetic
transmission condition and synchrotron energy losses. Patch
indices are suppressed for readability; the effective retarding
energy $qU$ and the response are evaluated separately for each
detector patch.

The spectral expression applies within the kinematically allowed
interval for $m_\nu\geq0$. Terms for which the upper integration
limit lies below $qU$ are taken to be zero. With this convention,
$I_U$ is an unnormalized signal integral whose conversion into a
count rate is absorbed into the overall signal normalization,
equivalently written as $A=L/I_0$ in \Eq{likelihood}. Here, we allow
selected features of the effective transmission function to vary
phenomenologically with the data, rather than modeling all details of the source
and electron transport explicitly.

The electron count at setpoint $U_j$ in detector patch $p$ is modeled as a Poisson random variable,
\begin{equation}
\mathrm{counts}_{j,p} \sim \mathrm{Poisson}
\left[\eta_{j,p}
\left(L\,\frac{I_{U_j}}{I_0}+B_p\right)\Delta t_j
\right].
\label{likelihood}
\end{equation}
Here, $\eta_{j,p}$ is the setpoint-patch efficiency, $L$ sets the signal-rate normalization, $B_p$ is the background rate in patch $p=1,\ldots,14$, and $\Delta t_j$ is the measurement time at setpoint $U_j$.  

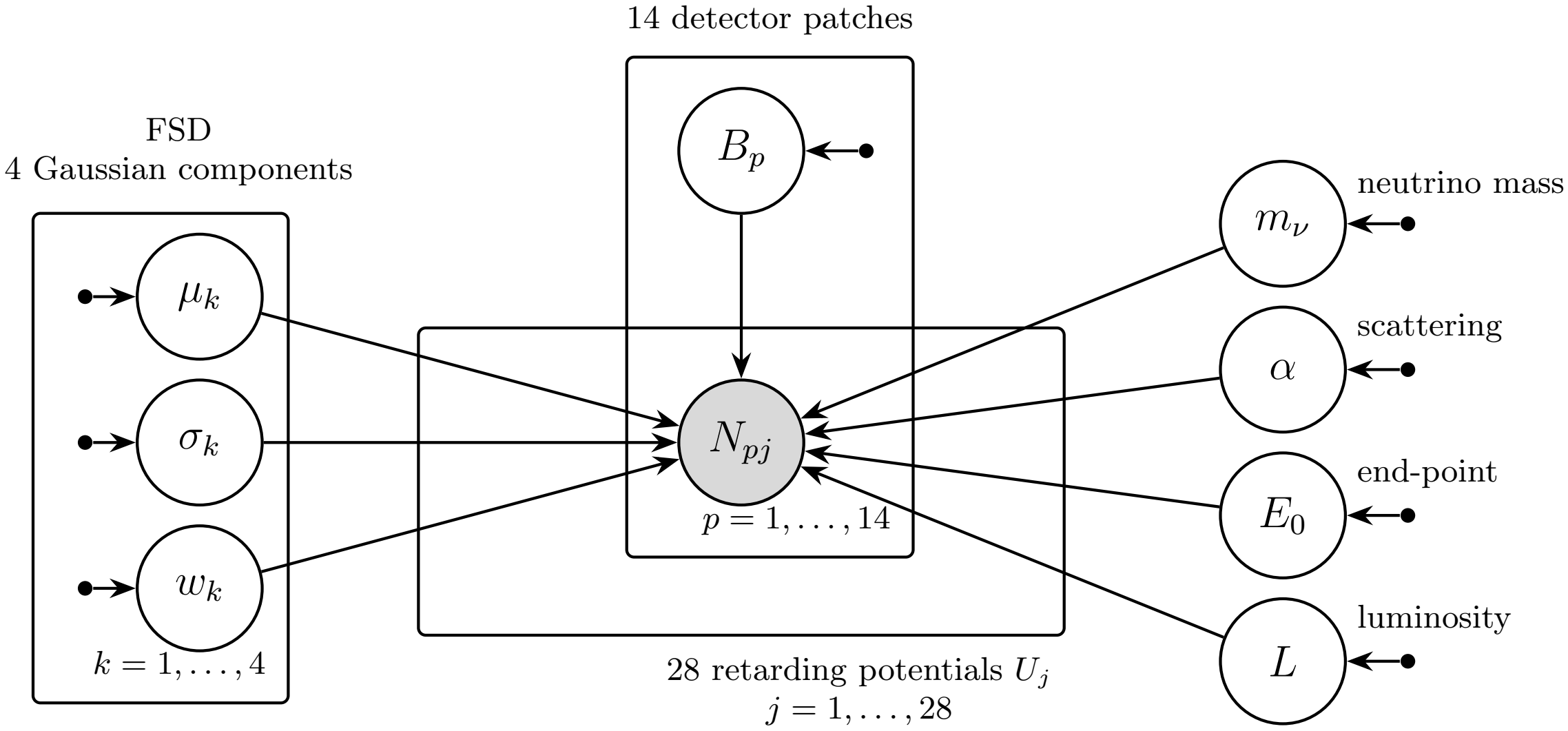
\begin{figure}[htbp]
    \centering
\begin{tikzpicture}[
    latent/.style={
        circle,
        draw,
        thick,
        minimum size=12mm,
        inner sep=1pt,
        font=\large
    },
    observed/.style={
        latent,
        fill=gray!30
    },
    fixed/.style={
        circle,
        fill=black,
        minimum size=4pt,
        inner sep=0pt
    },
    edge/.style={
        -{Stealth[length=2.5mm]},
        thick
    },
    plate/.style={
        draw,
        thick,
        rounded corners=2pt
    },
    annotation/.style={
        font=\small,
        align=center
    }
]
\node[latent] (mu)    at (-5.2,  1.4) {$\mu_k$};
\node[latent] (sigma) at (-5.2,  0.0) {$\sigma_k$};
\node[latent] (weight)at (-5.2, -1.4) {$w_k$};
\node[fixed] (hmu)    at (-6.3,  1.4) {};
\node[fixed] (hsigma) at (-6.3,  0.0) {};
\node[fixed] (hweight)at (-6.3, -1.4) {};
\draw[edge] (hmu)     -- (mu);
\draw[edge] (hsigma)  -- (sigma);
\draw[edge] (hweight) -- (weight);
\node[latent] (background) at (0, 2.8) {$B_p$};
\node[fixed] (hbackground) at (1.2, 2.8) {};
\draw[edge] (hbackground) -- (background);
\node[observed] (counts) at (0, 0) {$N_{pj}$};
\node[latent] (mass)     at (5.2,  2.1) {$m_\nu$};
\node[latent] (alpha)    at (5.2,  0.7) {$\alpha$};
\node[latent] (endpoint) at (5.2, -0.7) {$E_0$};
\node[latent] (amplitude)at (5.2, -2.1) {$L$};
%
\node[fixed] (hmass)      at (6.4,  2.1) {};
\node[fixed] (halpha)     at (6.4,  0.7) {};
\node[fixed] (hendpoint)  at (6.4, -0.7) {};
\node[fixed] (hamplitude) at (6.4, -2.1) {};
\draw[edge] (hmass)      -- (mass);
\draw[edge] (halpha)     -- (alpha);
\draw[edge] (hendpoint)  -- (endpoint);
\draw[edge] (hamplitude) -- (amplitude);
%
\draw[edge] (mu)         -- (counts);
\draw[edge] (sigma)      -- (counts);
\draw[edge] (weight)     -- (counts);
\draw[edge] (background) -- (counts);
\draw[edge] (mass)       -- (counts);
\draw[edge] (alpha)      -- (counts);
\draw[edge] (endpoint)   -- (counts);
\draw[edge] (amplitude)  -- (counts);
%
\begin{scope}[on background layer]

    \draw[plate]
        (-6.8,-2.5) rectangle (-4.35,2.2);

    \draw[plate]
        (-1.1,-1.1) rectangle (1.65,3.7);

    \draw[plate]
        (-3.1,-1.85) rectangle (3.1,1.1);

\end{scope}

\node[annotation, anchor=south]
    at (-5.4,2.35)
    {FSD\\4 Gaussian components};

\node[annotation, anchor=south east]
    at (-4.45,-2.4)
    {$k=1,\ldots,4$};

\node[annotation, anchor=south]
    at (0.275,3.8)
    {14 detector patches};

\node[annotation, anchor=south east]
    at (1.55,-1.0)
    {$p=1,\ldots,14$};

\node[annotation, anchor=north east]
    at (3.1,-1.95)
    {28 retarding potentials $U_j$\\$j=1,\ldots,28$};

\node[annotation, anchor=west]
    at (5.8,2.5)
    {neutrino mass};

\node[annotation, anchor=west]
    at (5.8,1.1)
    {scattering};

\node[annotation, anchor=west]
    at (5.8,-0.3)
    {end-point};

\node[annotation, anchor=west]
    at (5.8,-1.7)
    {luminosity};
    
\end{tikzpicture}
\caption{
        Graphical representation of the probabilistic model.         Open circles denote inferred parameters (latent variables), the  shaded circle denotes observed electron counts (observed variables), and filled dots denote fixed prior hyperparameters. Plates indicate repetition over the four FSD components, 14 detector patches, and 28 retarding potentials. The FSD weights are jointly normalized, and the mean of the first FSD component is fixed. (More details about Graphical Models can be found in Ref.~\cite{bishop}.)  The observation of the 14 x 28 counts yields the simultaneous inference over all the latent variables, in particular the neutrino mass.  Having the variables outside the main plate makes them to be shared across all the different measurements, and therefore providing identifiability to the inference model.
    }
    \label{fig:graphical-model}
\end{figure}

The probabilistic model can be represented as a graphical model \cite{bishop}, as shown in Fig.~\ref{fig:graphical-model}. Open circles denote unobserved quantities, including the parameters to be inferred, whereas the shaded circle denotes the observed electron counts. Arrows indicate conditional dependencies, and rectangular plates indicate repetition over the FSD components, detector patches, and retarding-potential settings. This representation highlights how shared parameters influence multiple observations, allowing the data to constrain them jointly and potentially helping to resolve parameter degeneracies.

The model in Fig.~\ref{fig:graphical-model} is relatively simple: it contains no additional hierarchy in which unobserved parameters govern the distributions of other latent quantities that, in turn, affect the observations. More elaborate extensions could, for example, introduce a shared latent contribution to the background rates across detector patches, representing a common radioactive background source in the spectrometer. Similarly, the parameters of the four Gaussian components used to model the FSD could depend on shared parameters. Such hierarchical models are common in statistics and can encode additional physical structure, potentially improving parameter constraints when supported by the data.  In particular, Bayesian models are more straightforward for hierarchical systems since it is natural to incorporate them to the modeling.

We implemented this model in {\tt Stan}, with the code available in Ref.\cite{github}. Although its dependency structure is relatively simple, the model involves complex integrals in the expected Poisson counts that are not readily expressed in closed form. We therefore use {\tt spline} interpolation \cite{spline} to construct a continuously differentiable (${\cal C}^1$) approximation to functions evaluated numerically on a grid, enabling posterior sampling with Hamiltonian Monte Carlo. Details of this implementation are provided in Appendix \ref{spline}. We applied the model to the KATRIN KNM5 data available in Ref.~\cite{zenodo}. In the following section, we present the inference results for three model configurations, one for comparison with KATRIN's available results, and two others for the physical-mass inference.

\section{Results}
\label{sec:results}

In this section, we present inference results for the neutrino mass for three treatments. First, to facilitate comparison with the published KATRIN results, we follow their convention of treating $m_\nu^2$ as a fitting parameter that can take negative values. This comparison is subject to the caveats discussed below. Second, we treat $m_\nu$ as a physical parameter subject to the constraint $m_\nu \geq 0$.  And third we restrict the retarding energies to be larger than 18563 eV, which ensures that the seen electrons have not undergone any tritium scattering, hence we remove the uncertainties related to the scattering loose function, at the price of reducing the data.

\subsection*{Model 1: KATRIN-like}
\subsubsection*{$m_\nu^2$ fitting parameter can take negative values using a prescription for extended spectrum}

The first analysis provides a partial validation against the KATRIN results. We infer all parameters of our model allowing negative values of $m_\nu^2$ through the spectrum extension adopted by KATRIN \cite{katrin}:
\begin{equation}
\epsilon_l \sqrt{\epsilon_l^2 - m_\nu^2}
\;\longrightarrow\;
\left(\epsilon_l + \mu e^{-\epsilon_l/\mu - 1}\right)
\sqrt{\epsilon_l^2 - m_\nu^2},
\label{eq:extension}
\end{equation}
where \(\mu = 0.72 \, \sqrt{-m_\nu^2}\) for \(m_\nu^2 < 0\), and $\epsilon_l = E_0 - V_l - E$. For \(m_\nu^2 \geq 0\), we retain the physical spectrum.\footnote{Although this extension is not unique, KATRIN demonstrates that its frequentist interval construction achieves the stated coverage. Exploring the sensitivity of the resulting interval to alternative extension prescriptions could provide a useful complementary check.}

\begin{figure}[htbp]
    \centering
    \includegraphics[width=0.49\textwidth]{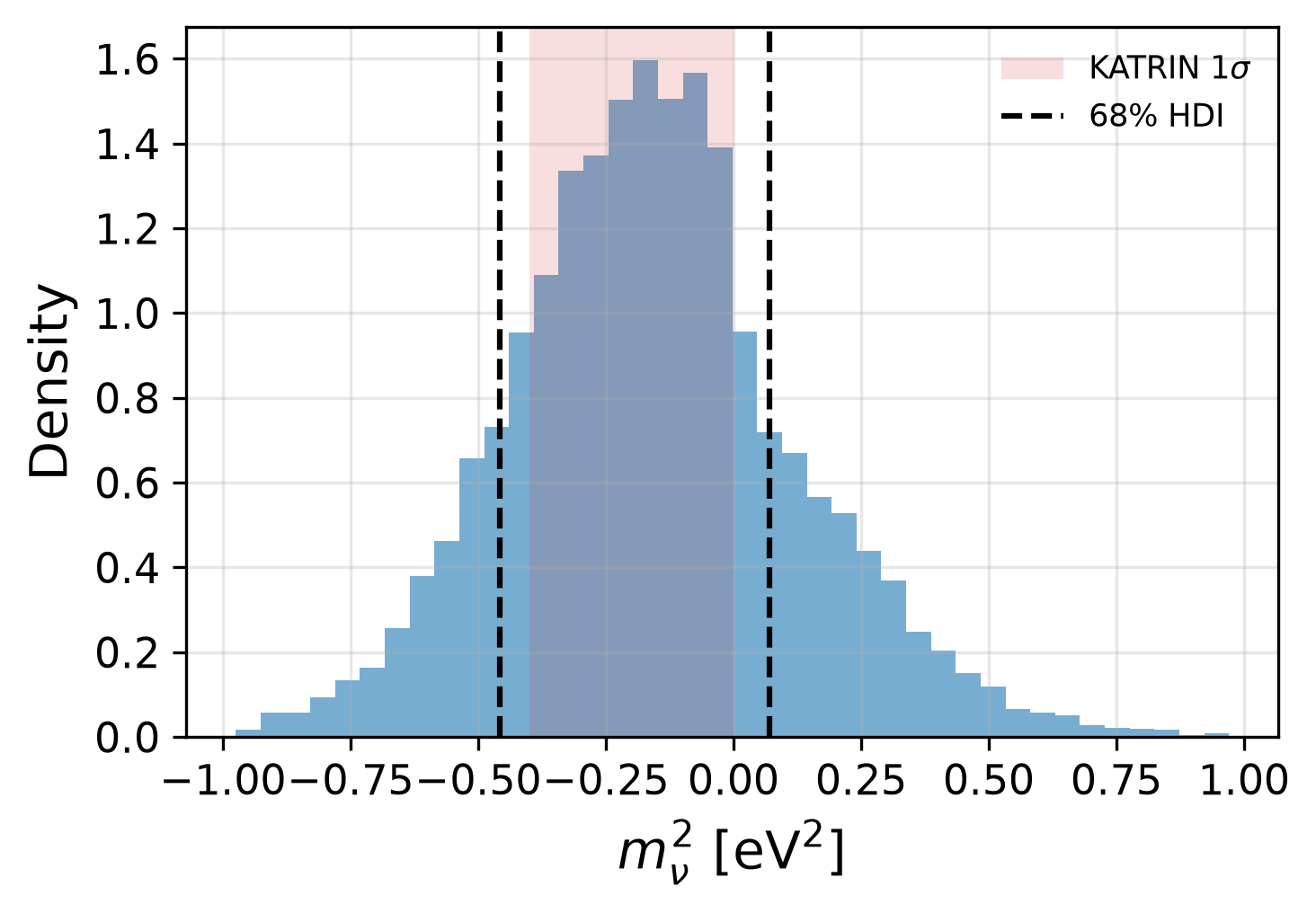}%
    \includegraphics[width=0.49\textwidth]{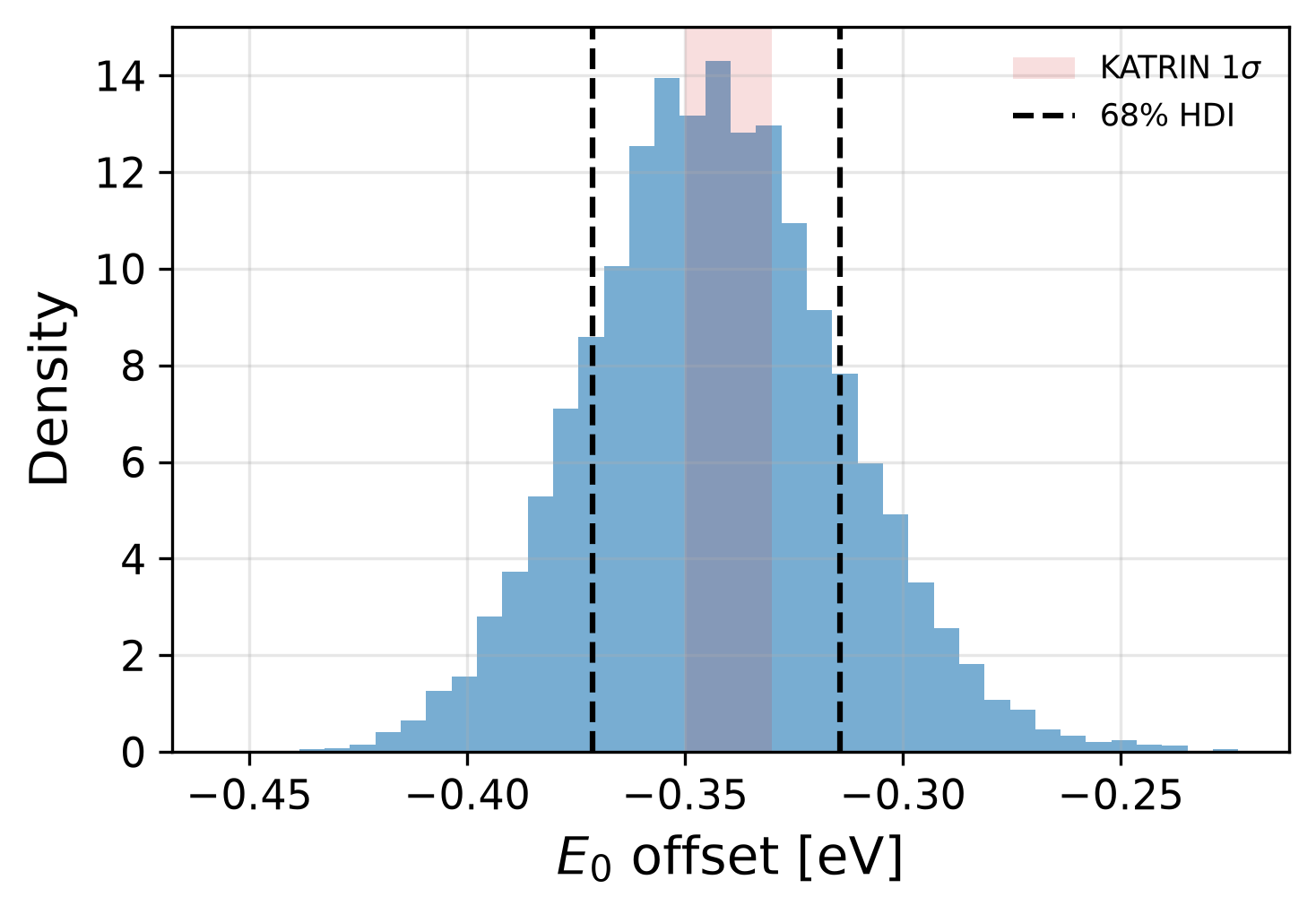}
    \par\nobreak
    \makebox[0.49\textwidth]{(a)}%
    \makebox[0.49\textwidth]{(b)}
    \par

    \includegraphics[width=\textwidth]{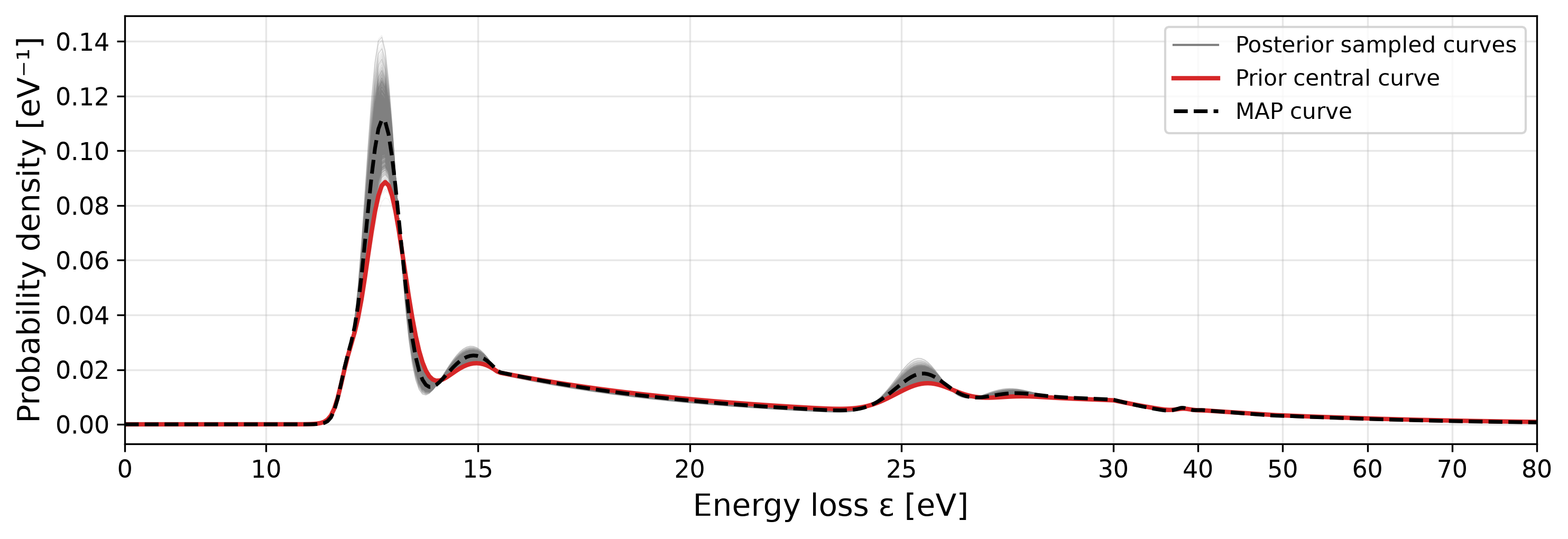}
    \par\nobreak
    \makebox[\textwidth]{(c)}
    \par

    \includegraphics[width=\textwidth]{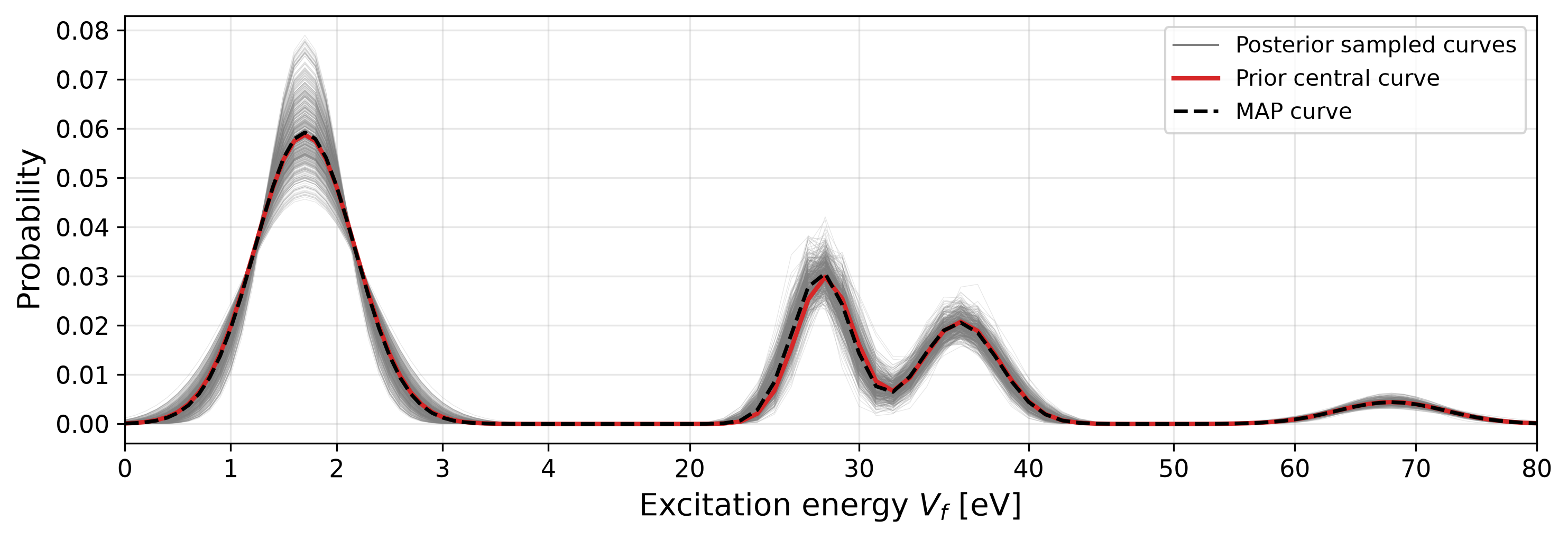}
    \par\nobreak
    \makebox[\textwidth]{(d)}
    \par
    \caption{Posterior for Model 1, partial validation against KATRIN's results. Following KATRIN, we treat $m_\nu^2$ as a fit parameter that can take negative values and extend the spectrum accordingly, c.f.~Eq.~\ref{eq:extension}. The comparison is not direct, as the two analyses use different so-called nuisance parameters and statistical treatments. Nevertheless, the marginal posterior distributions for $m_\nu^2$ (a) and the $E_0$ offset from the nominal 18574 eV value (b) yield constraints broadly consistent with KATRIN's results, suggesting some robustness to these modeling choices.  Panels (c) and (d) show the posterior distributions of the energy-loss and final-state probability distributions, respectively, highlighting the curves corresponding to the joint maximum a posteriori (MAP) estimate. The central prior curves are also shown for comparison with Fig.~\ref{fig:flexibility1}.  Notice that in the bottom panel the vertical axis refers to the probability for bin $l$ as in Eq.~\ref{I_U}.
}
    \label{fig:validation}
\end{figure}

The results are summarized in Fig.~\ref{fig:validation} and can be compared, with some caveats, to Fig.~17 of the KATRIN paper \cite{katrin}. The latter presents fit results for $m_\nu^2$ obtained by varying 42 unconstrained and approximately 144 constrained nuisance parameters.

In contrast, Fig.~\ref{fig:validation} presents our marginal posterior distributions, obtained by varying a smaller and different set of model parameters (28 in total, see Fig.~\ref{fig:graphical-model}). These include, most notably, parameters describing the shapes of the energy-loss distribution and the tritium final-state distribution (FSD).  The prior for the $m_\nu^2$ parameter is a Normal with mean 0 and standard deviation 1 eV$^2$, truncated at $\pm 1$ eV$^2$.  Despite these differences in statistical treatment and parameter selection, our inferred constraints on both $m_\nu^2$, when allowed to take negative values, and the endpoint energy $E_0$ are broadly consistent with the KATRIN results.

\subsection*{Model 2: Bayesian @KNM5 data} 
\subsubsection*{$m_\nu$ parameter is identified with the mass and takes its physical boundaries $m_\nu \geq 0$}

The second analysis constitutes one of the results of this exploratory study. Here, we treat $m_\nu$ as the physical neutrino mass and impose the constraint $m_\nu \geq 0$ through its prior. This constraint is incorporated directly into the probabilistic model. Of course that this approach need not be equivalent to restricting the posterior from the previous analysis to non-negative $m_\nu^2$ and transforming to $m_\nu$. Within the physical parameter space, MCMC samples the joint posterior, exploring how variations in the mass and the remaining model parameters affect the compatibility of the predicted spectrum with the data. In this formulation, the spectral extension in Eq.~\ref{eq:extension} is unnecessary.

\begin{figure}[htbp]
    \centering
    \includegraphics[width=0.5\textwidth]{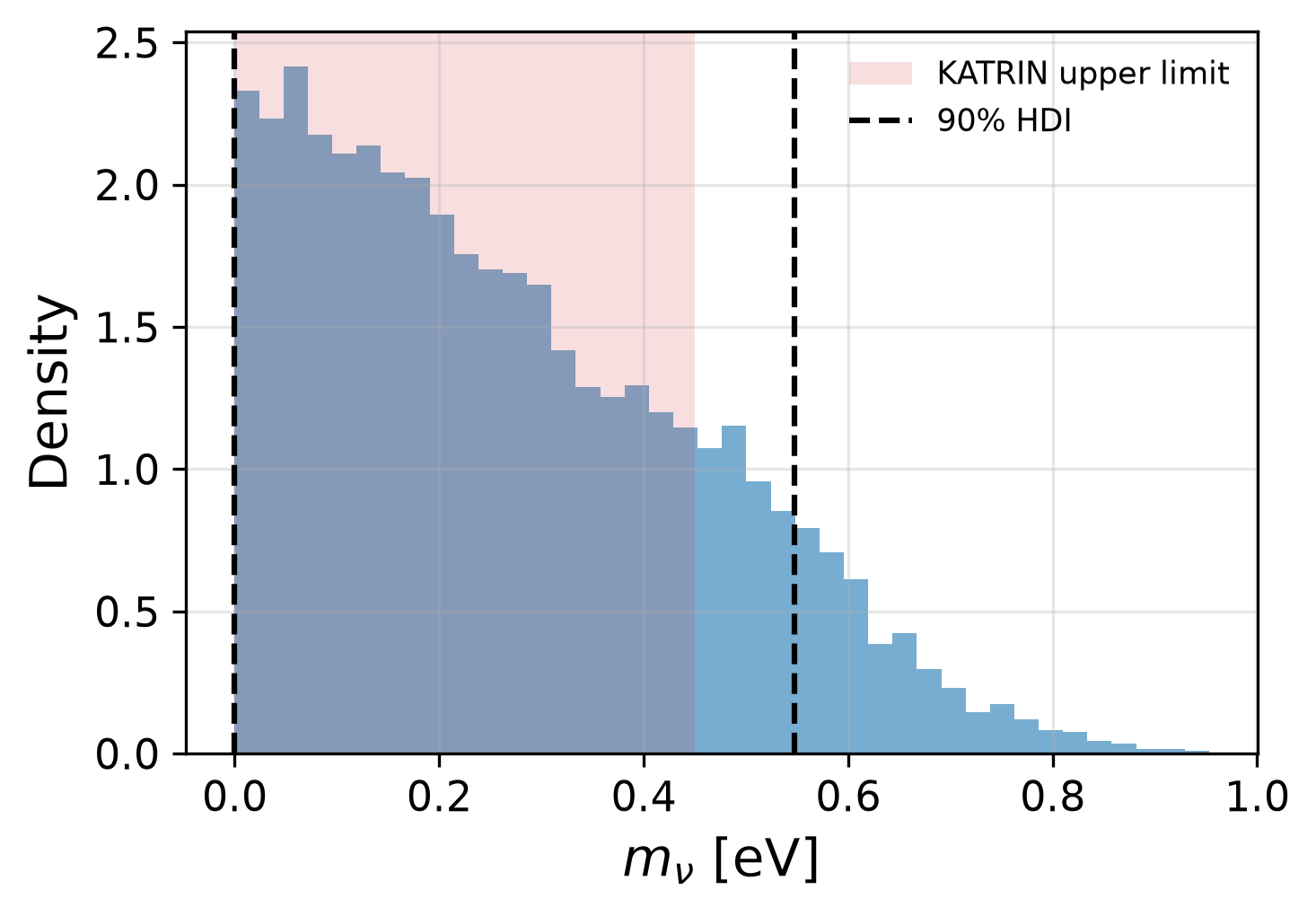}%
    \includegraphics[width=0.5\textwidth]{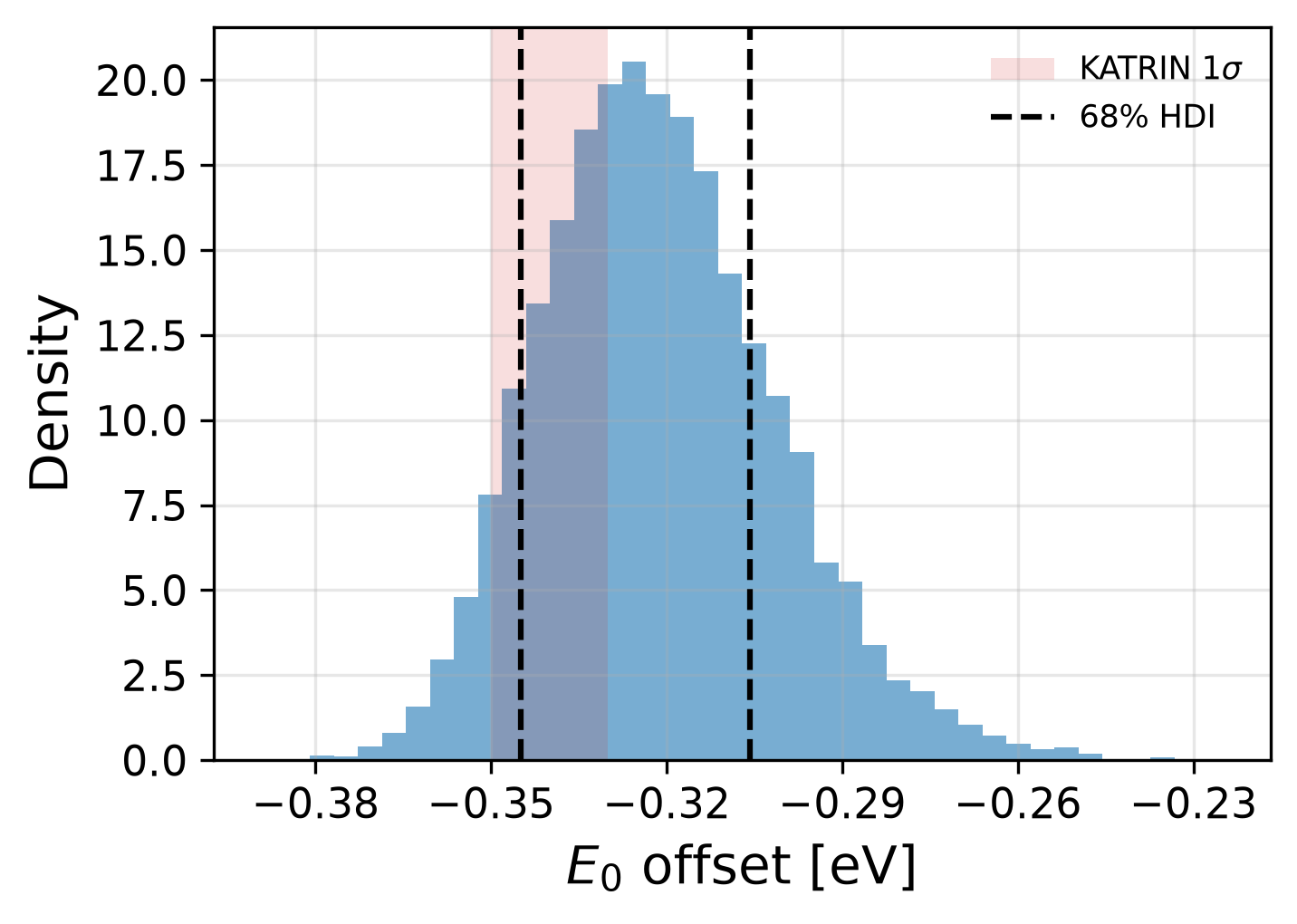}
    \par\nobreak
    \makebox[0.49\textwidth]{(a)}%
    \makebox[0.49\textwidth]{(b)}
    \par
    
    \includegraphics[width=\textwidth]{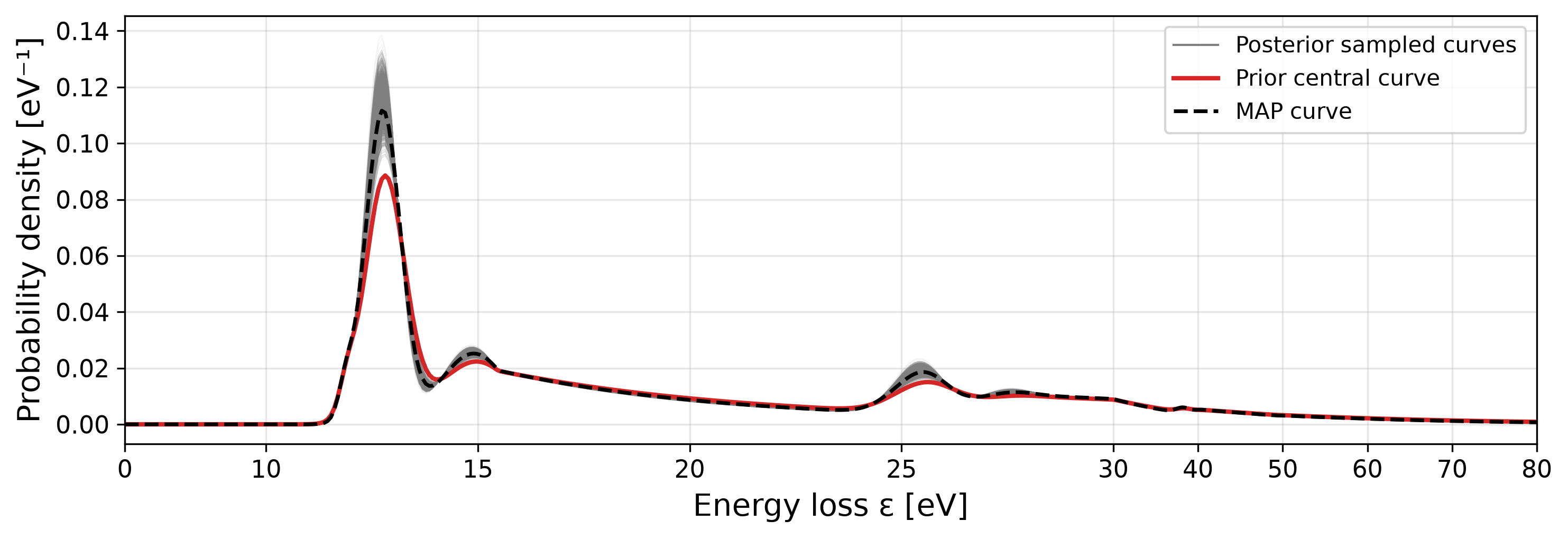}
    \par\nobreak
    \makebox[\textwidth]{(c)}
    \par
    \includegraphics[width=\textwidth]{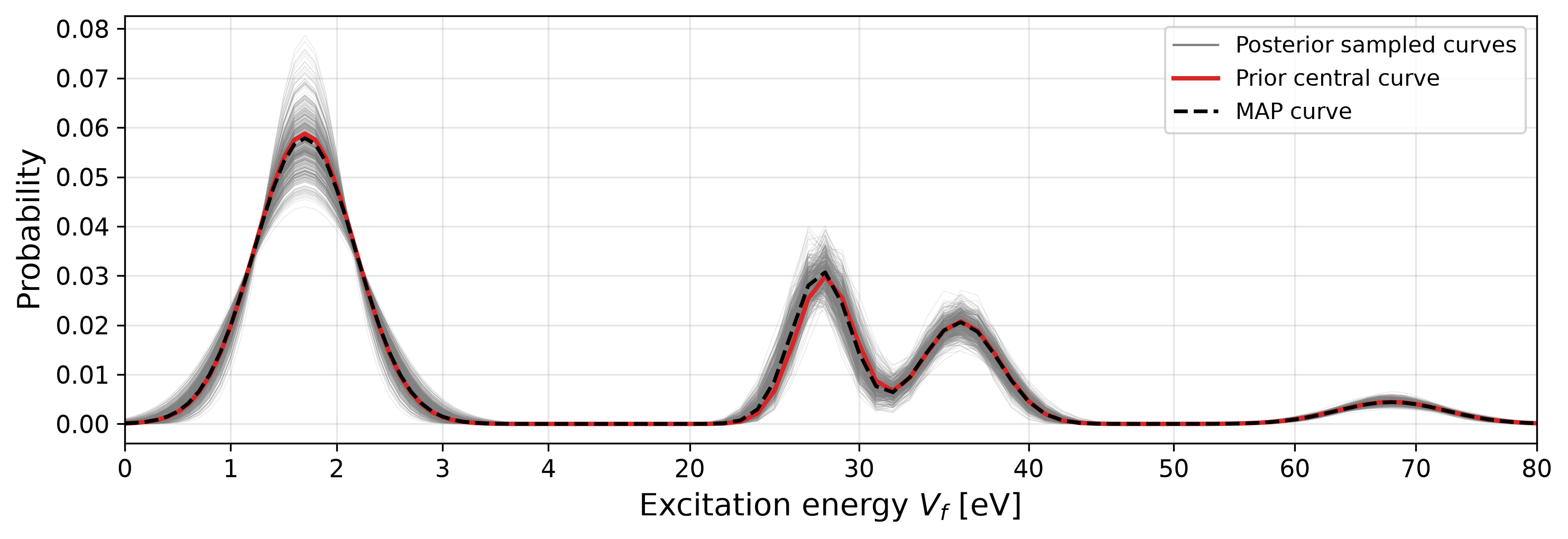}
    \par\nobreak
    \makebox[\textwidth]{(d)}
    \par
    \caption{Posteriors for Model 2 in which $m_\nu$ parameter corresponds to the physical neutrino mass, including its physical boundary $m_\nu \geq 0$ from its prior and without an extension to negative $m_\nu^2$.  Panel (a) show the posterior for the neutrino mass, which has high density near zero and yields HDI intervals compatible with KATRIN's obtained interval.  Also the posterior for the endpoint parameter $E_0$ yields an HDI compatible with KATRIN's results.  In the lower panel (c), and comparing with the previously discussed model (Fig.~\ref{fig:validation}c), we see that requiring $m_\nu \geq0$ yields a preference for an energy-loss distribution that loses less energy in the electron-tritium scattering.  In the FSD distribution (d) we see unimportant differences to the previous case.
    }
    \label{fig:results0}
\end{figure}

The results are shown in Fig.~\ref{fig:results0}. The marginal posterior for $m_\nu$ is concentrated near zero, and the inferred constraints are broadly consistent with the confidence interval reported by KATRIN. The inferred endpoint energy $E_0$ is also in line with the reported results. As shown in the lower panels of Fig.~\ref{fig:results0}, the posterior for the tritium scattering energy-loss distribution favors slightly more negative values of $\alpha$ than in the previous analysis. This shift corresponds to a larger probability of smaller energy losses during scattering (compare Figs.~\ref{fig:validation}c and~\ref{fig:results0}c), thereby increasing the predicted contribution of higher-energy electrons; which in this model cannot be provided by negative $m_\nu^2$. The FSD exhibits modest changes, similar to those found in the previous analysis.

\subsection*{Model 3: Bayesian @KNM5 selected data}
\subsubsection*{$m_\nu\geq0$ and data selected to remove uncertainties in electron-tritium scattering}

In the previous models we have used the same dataset used by KATRIN in their KNM5 campaign.  However, it is straightforward to observe that if the retarding energy is chosen to be closer to the endpoint that the minimum allowed loss of energy by electron-tritium scattering, then all electrons arriving to the detector plane should have not suffered any inelastic scattering.  Therefore, one removes a source of uncertainty (scattering energy-loss distribution, i.e.~$\alpha$) at the price of reducing the dataset by selecting $qU$ greater than a threshold. The signal still depends on the zero-inelastic-scattering probability
$P_0$, determined by $\lambda = \rho d\,\sigma_{\mathrm{inel}}$.
Its overall effect can be absorbed into the fitted normalization,
but angular effects may leave a residual dependence on $\lambda$. 

We have verified that this is a negligible dependence and the whole effect gets approximately absorbed in the source luminosity parameter.   
Also the FSD uncertainties get reduced because all electrons shall be those due to the tritium molecule staying in the lowest energy FSD component.  We include only the uncertainty on the width of this component as a parameter of the FSD to be inferred.  Since the location of the first FSD component is directly correlated with the endpoint energy, we do not include it to avoid degeneracies in the posterior.  Therefore, the probabilistic model is as in Fig.~\ref{fig:graphical-model}, but removing $\alpha$ and the last three components of the FSD distribution from the set of parameters to be inferred, and instead fixed at their nominal values.

This scenario has been already considered in the KATRIN TDR \cite{designreport} and at that point it was concluded that it was convenient to include some 30 eV below the endpoint to collect statistics, despite of the scattered electrons uncertainty.  However, the Model we are studying is not the same as in \cite{designreport} and the expected backgrounds could not match as well.

\begin{figure}[htbp]
    \centering
    \includegraphics[width=0.5\textwidth]{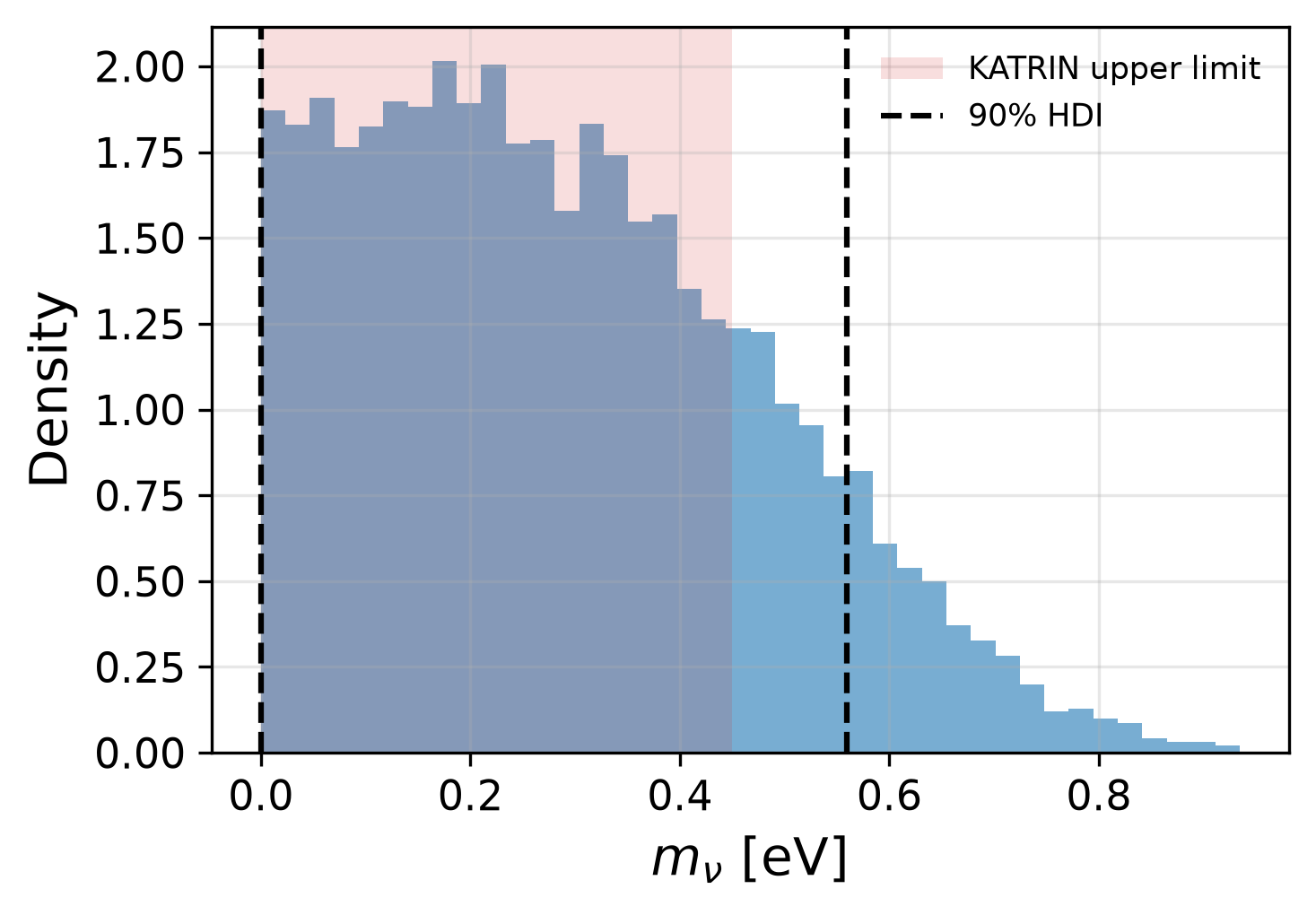}%
    \includegraphics[width=0.5\textwidth]{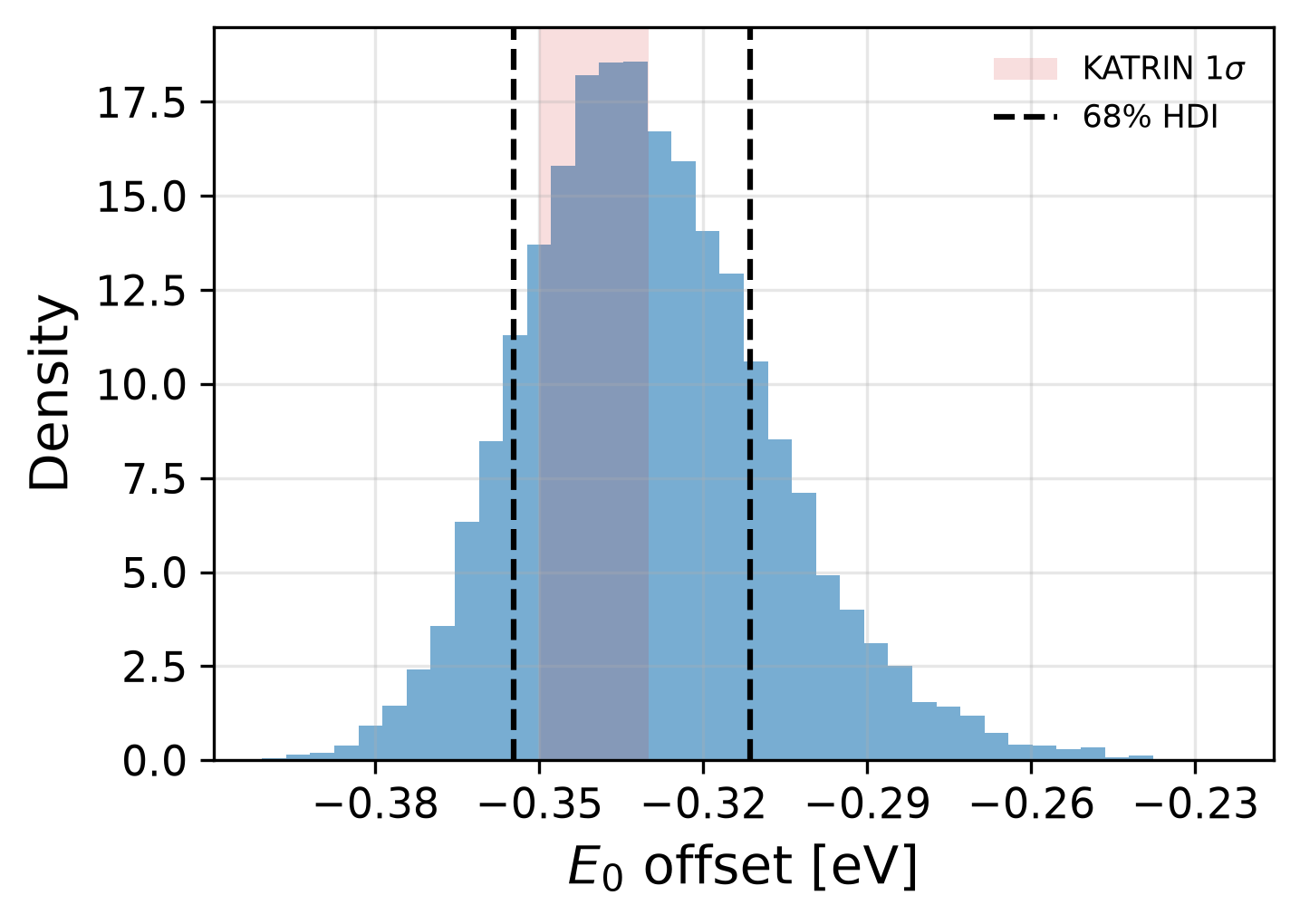}
    \par\nobreak
    \makebox[0.49\textwidth]{(a)}%
    \makebox[0.49\textwidth]{(b)}

    \par
    \includegraphics[width=\textwidth]{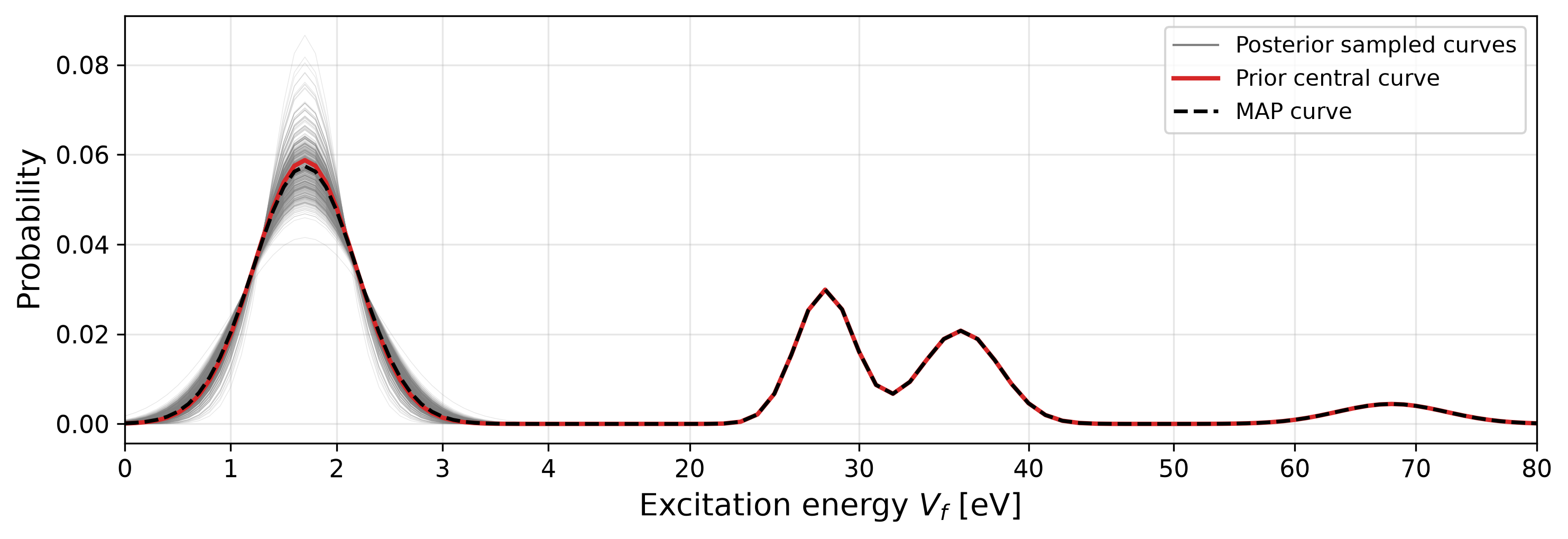}
    \par\nobreak
    \makebox[\textwidth]{(c)}
    \par
    \caption{Posteriors for Model 3 in which $m_\nu\geq0$ parameter corresponds to the physical neutrino mass, and data is selected for retarded potentials such that electrons do not undergo inelastic scattering with tritium molecules.  We find similar results to Model 2, with a small fraction of samples of the neutrino mass slightly shifted from zero, but without modifying any conclusion.}
    \label{fig:results3}
\end{figure}

We present the results for the inference on Model 3 in Fig.~\ref{fig:results3}.  Given the reduction in parameters of the model, we showcase here the neutrino mass, the endpoint and the resulting FSD curve.  As it can be observed in the neutrino mass posterior (a) the 90\% HDI is practically equal as in Model 2, despite that smaller HDIs do increase in width because some of the samples are slightly shifted from zero.  The offset in $E_0$ is also consistent with the previous cases and with KATRIN's results, whereas the FSD shows some uncertainty with respect to its nominal shape, but not a shift in its nominal standard deviation.

\section{Discussion}
\label{sec:discussion}

\subsection{Results assessment}
\label{sec:assessment}
The results presented above within a framework of a Bayesian probabilistic model, should be regarded as exploratory. Although the posterior intervals would be valid credible intervals conditioned on the adopted model and priors, their interpretation requires caution because the priors have not been calibrated against independent measurements. This does not, by itself, establish that the priors are unsuitable or that they substantially influence the inferred constraints; whether the analysis lies in a likelihood-dominated regime remains to be assessed. Prior-sensitivity tests and independent validation are therefore important for establishing the robustness of the posteriors. Nevertheless, exploratory priors are useful tools in Bayesian analysis \cite{bayesianworkflow}, allowing alternative modeling assumptions to be investigated, parameter degeneracies to be identified, and potentially overlooked features of the data or model to be brought to light.

\begin{figure}[htbp]
    \centering
    \includegraphics[width=0.48\textwidth]{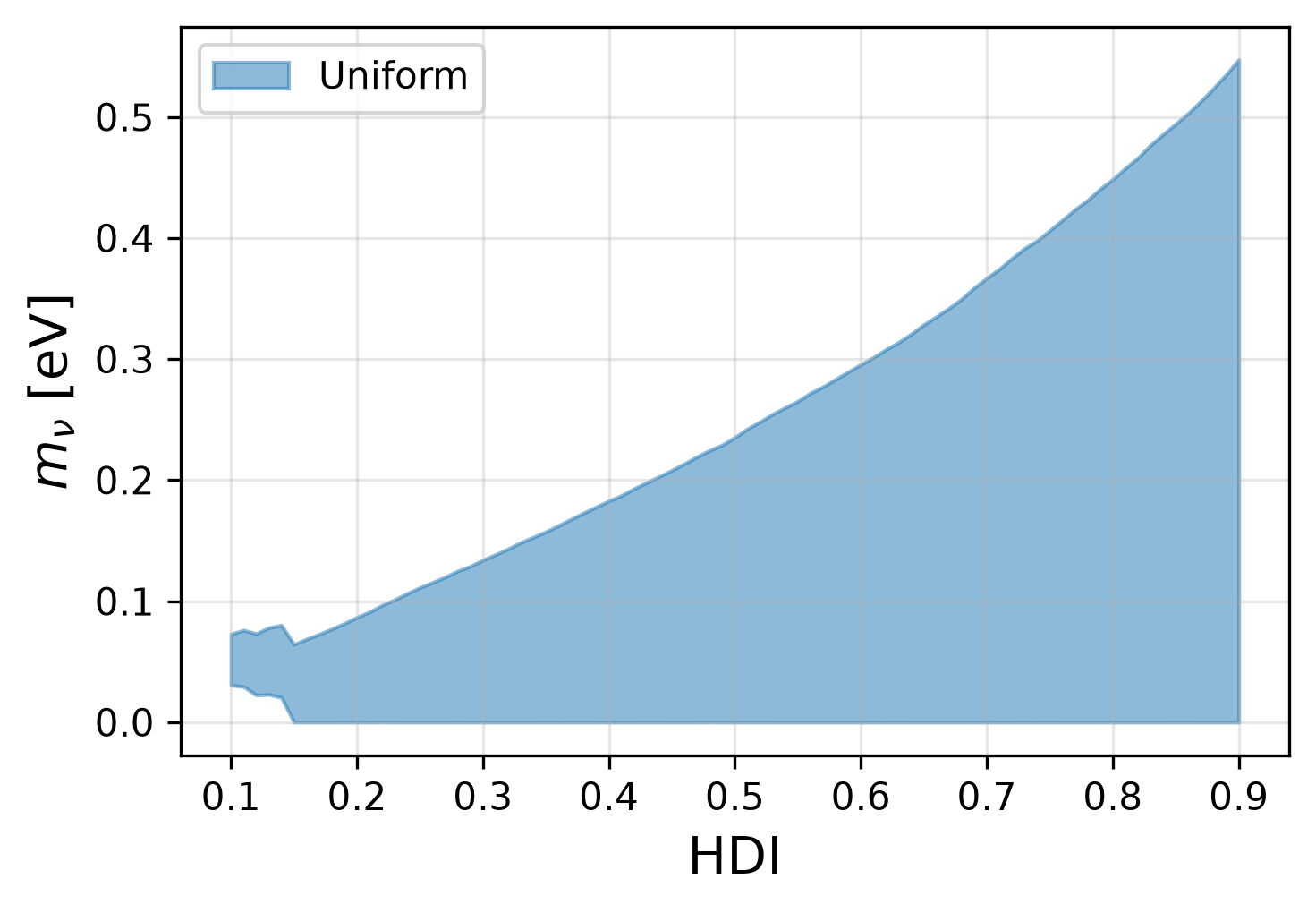}%
    \hfill
    \includegraphics[width=0.48\textwidth]{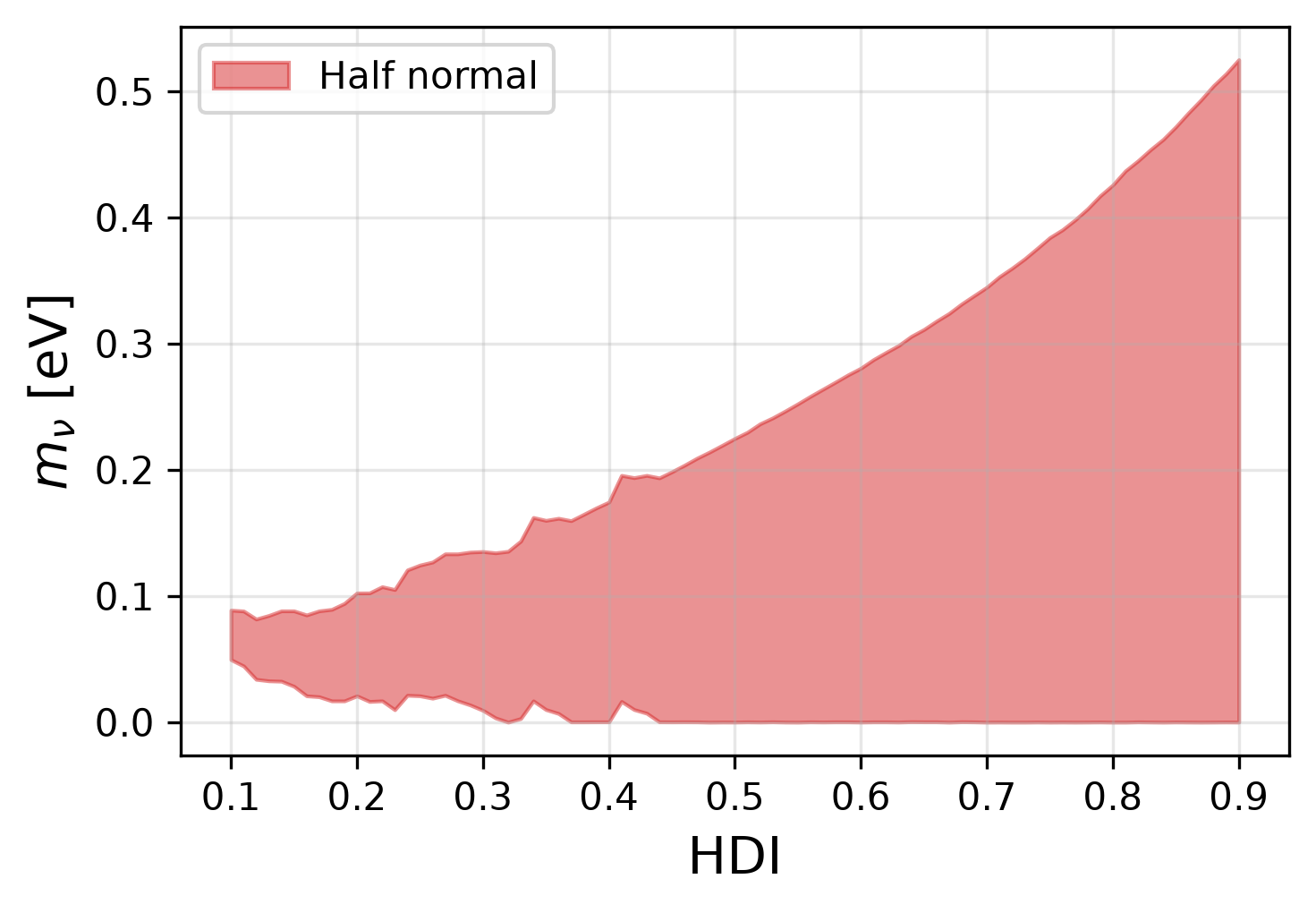}
    \par\nobreak
    \makebox[0.48\textwidth]{(a) Model 2}%
    \hfill
    \makebox[0.48\textwidth]{(b) Model 2}
    \par\medskip

    \includegraphics[width=0.48\textwidth]{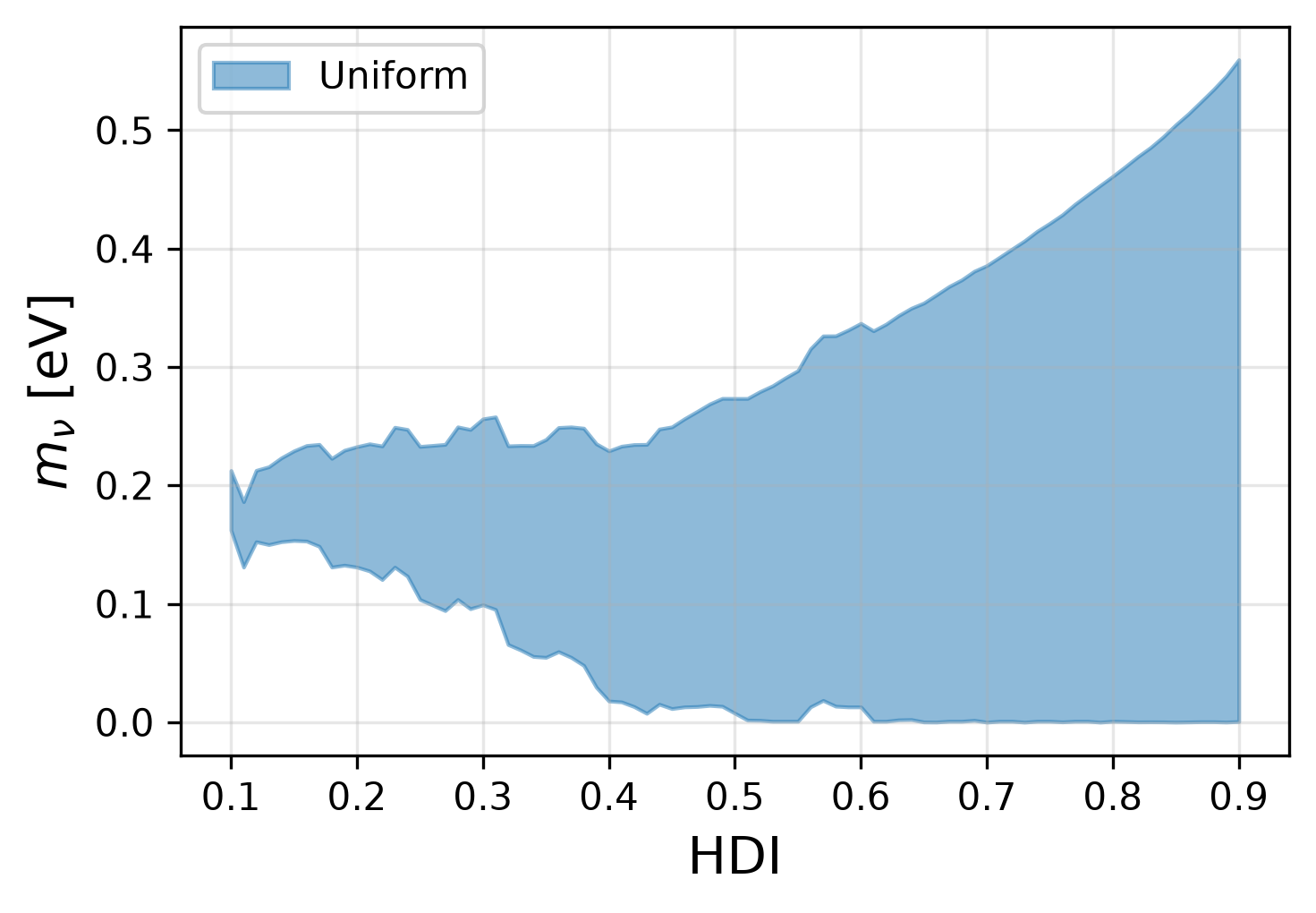}%
    \hfill
    \includegraphics[width=0.48\textwidth]{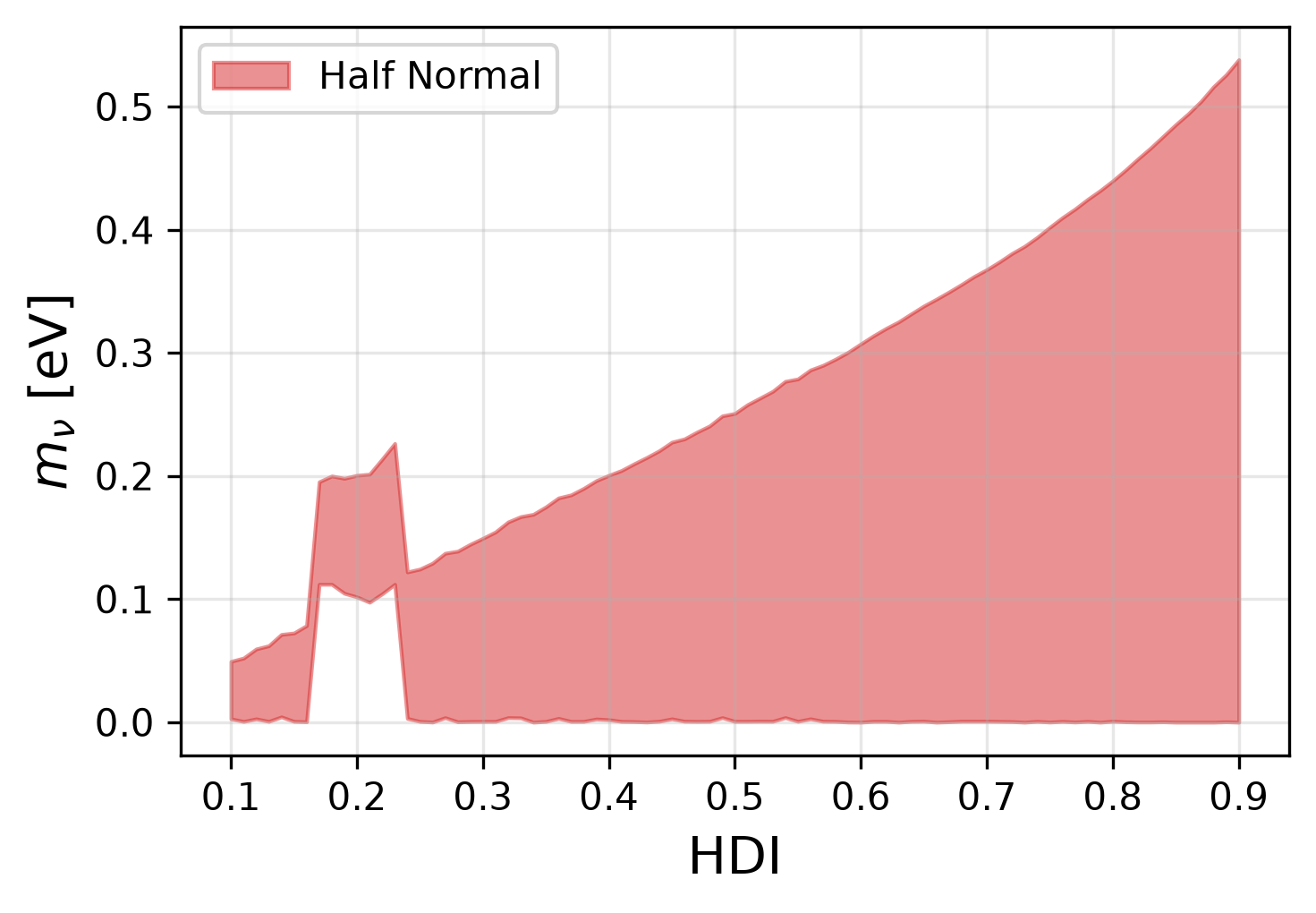}
    \par\nobreak
    \makebox[0.48\textwidth]{(c) Model 3}%
    \hfill
    \makebox[0.48\textwidth]{(d) Model 3}
    \par\medskip
    
    \caption{$m_\nu$ credible intervals as a function of the HDI intervals for two different priors for $m_\nu$. In one case Uniform[0,1] eV, and in the other a Normal(0, 1 eV) truncated at 0 and 1 eV. Upper and lower panels corresponds to Models 2 and 3, respectively.  This same plot for different seeds can be found in Fig.~\ref{fig:moneyplots}.  See text for discussion on fluctuations for small HDIs.}
    \label{fig:moneyplot}
\end{figure}

In the presented frameworks, Models 2 and 3, we have samples of the full posterior which are marginalized and collected into histograms for $m_\nu$ in Figs.~\ref{fig:results0}a and \ref{fig:results3}a, where the 90\% HDIs are accumulated in zero.  One can also inspect how the HDI intervals behave from less to more probability.  We do this exercise in Fig.~\ref{fig:moneyplot} (and Fig.~\ref{fig:moneyplots} for other seeds).  We observe that for probabilities below $\sim$ 30\% these intervals are noisy, and in particular more noisy in Model 3.  This does not mean at all that the neutrino mass is different from zero, but it is interesting to observe this behavior and study its progress with upcoming data.  In addition, a more detailed study shall be performed to assess whether selecting retarding energies above 18563 eV can provide more precise results on the neutrino mass.

The results in Figs.~\ref{fig:validation}, \ref{fig:results0} and \ref{fig:results3} are presented as marginal posterior distributions. Examining correlations in the joint posterior provides complementary insight into how the model accommodates the data. In particular, these correlations reveal degeneracies between parameters that produce similar changes in the predicted spectrum and help identify which combinations of spectral modifications are supported by the inference.

\begin{figure}[htbp]
    \centering
    \includegraphics[width=0.32\textwidth]{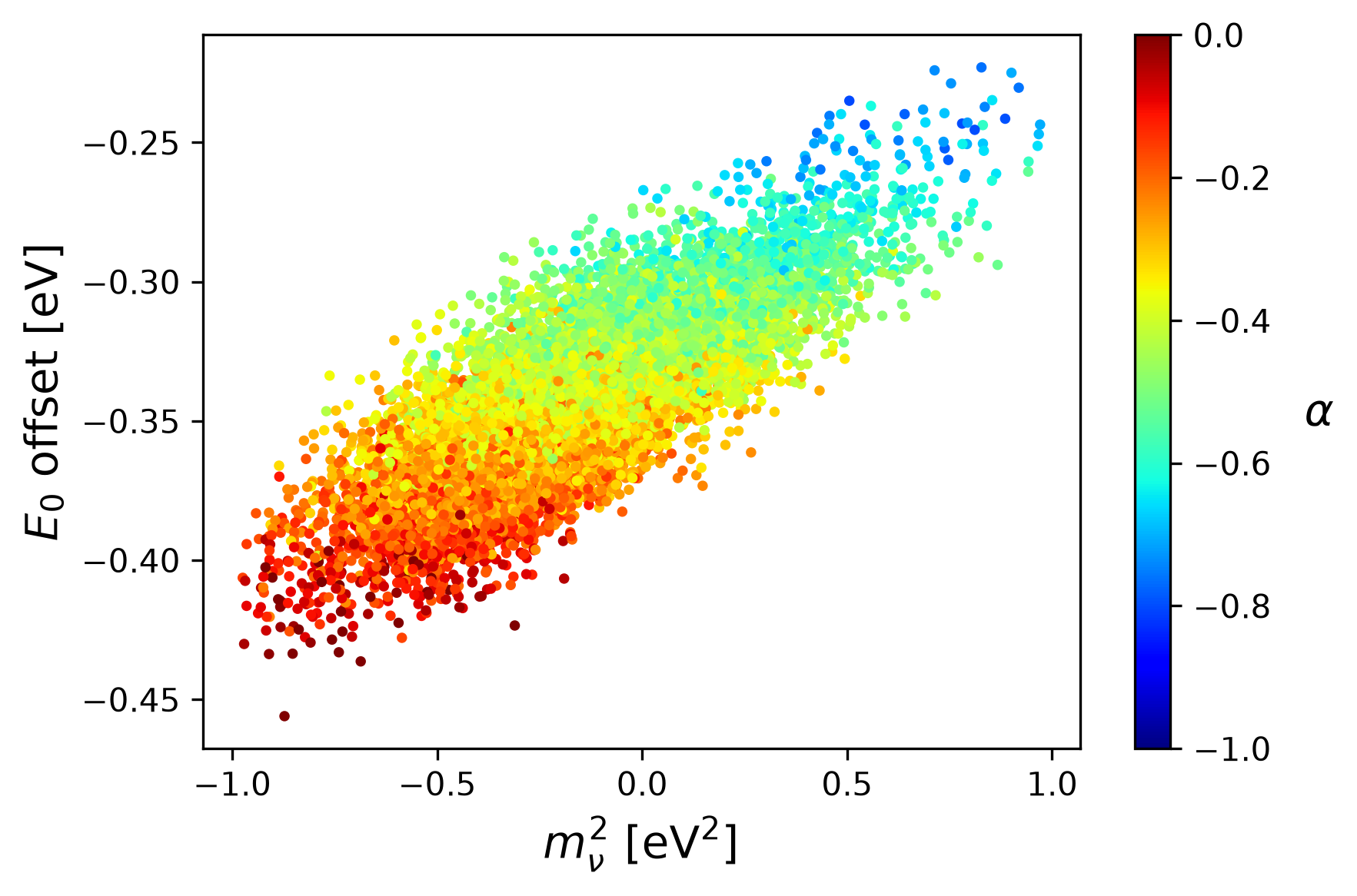}%
    \includegraphics[width=0.32\textwidth]{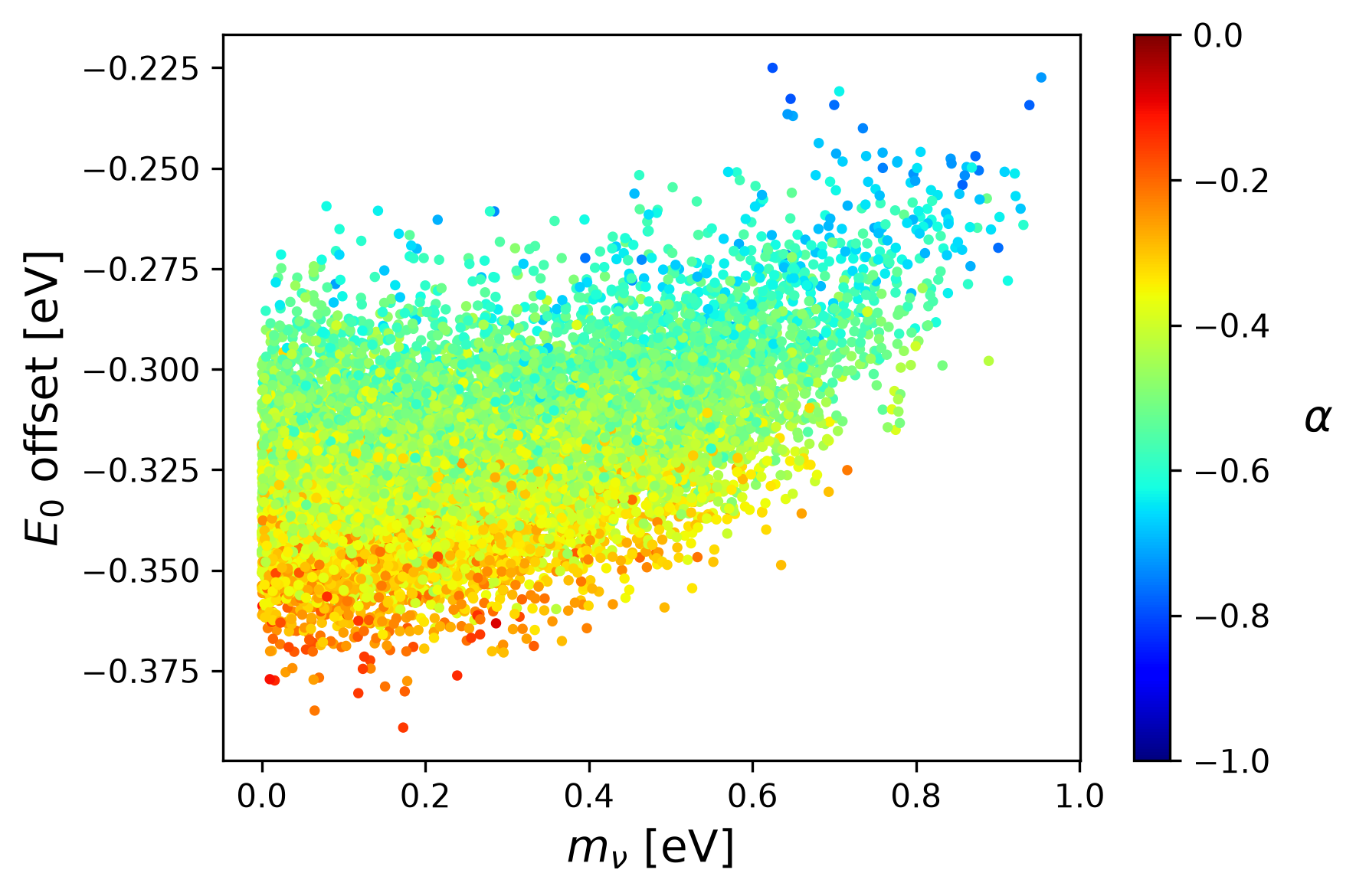}%
    \includegraphics[width=0.32\textwidth]{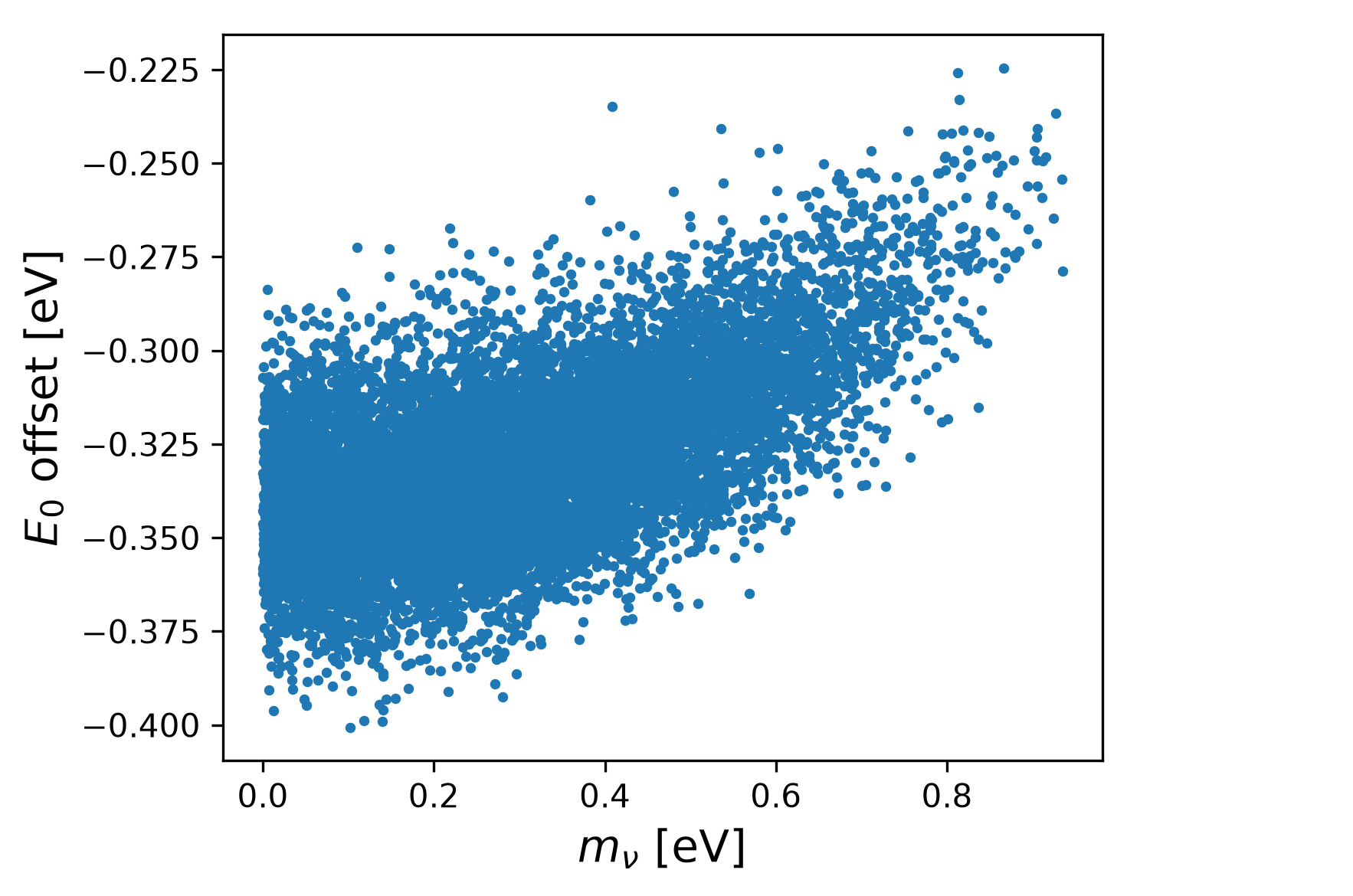}
    \par\nobreak
    \makebox[0.32\textwidth]{(a)}%
    \makebox[0.32\textwidth]{(b)}%
    \makebox[0.32\textwidth]{(c)}
    \par
    
    \includegraphics[width=\textwidth]{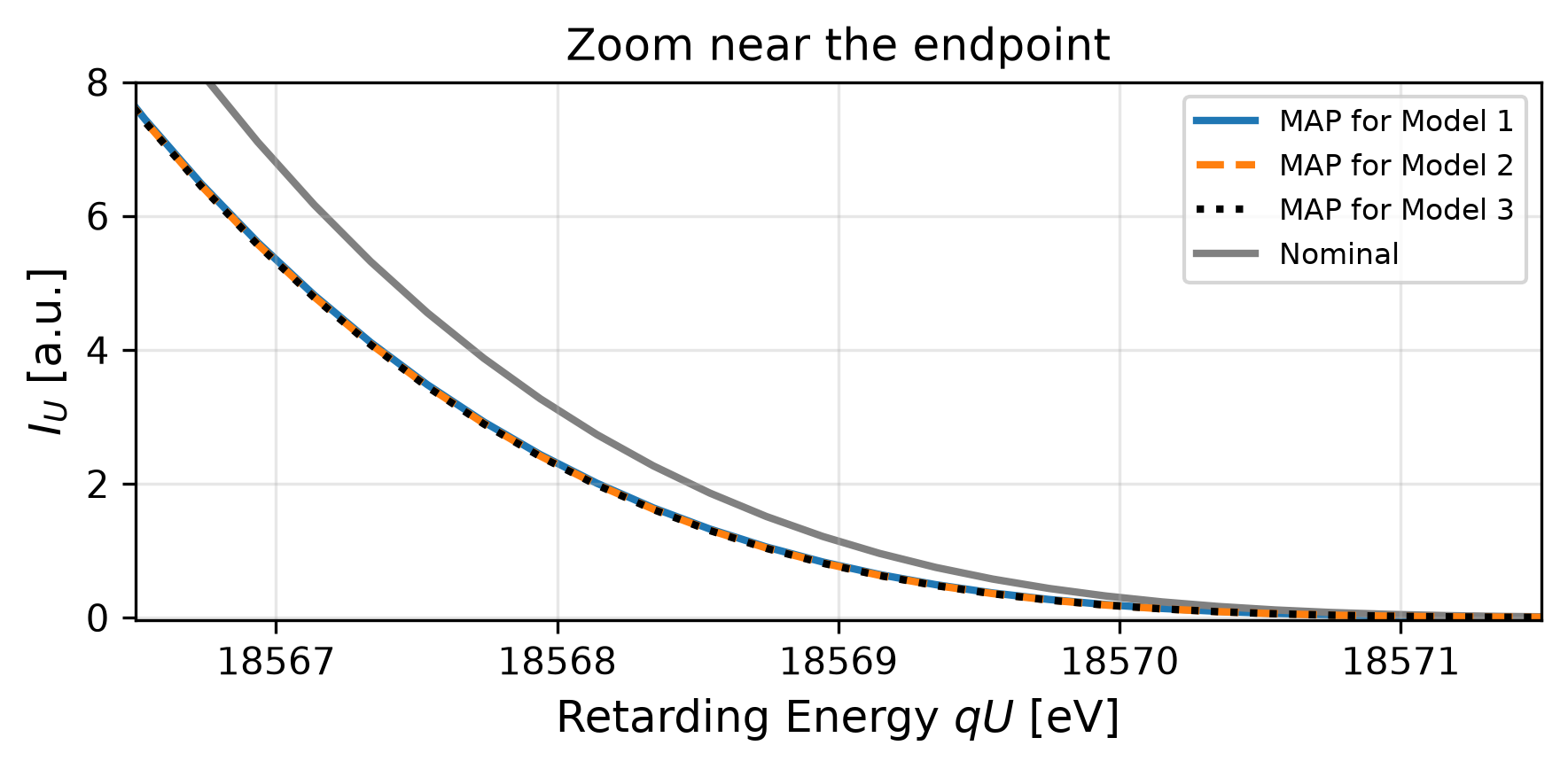}
    \par\nobreak
    \makebox[\textwidth]{(d)}
    \par
    \caption{(a), (b) and (c) Joint posterior samples as a function of the relevant parameters of each model for Models 1, 2 and 3, respectively.  Observe that for $m^2_\nu$ and $m_\nu$ plots (a) and (b) match, just that they are plotted against the relevant variable of their corresponding model.   (d) Integrated spectrum close to the endpoint for all three models, and the nominal integrated spectrum from which the inference starts.  We find that in all models it is possible to qualitatively reproduce the same integrated spectrum close to the endpoint. }
    \label{fig:discussion}
\end{figure}

Figures~\ref{fig:discussion}a, \ref{fig:discussion}b and \ref{fig:discussion}c show, for the three models discussed above, joint posterior samples and their dependence in $m_\nu$, $E_0$ and --for Models 1 and 2-- $\alpha$.  This dependence encodes which variation of the parameters can leave the integrated spectra approximately invariant in its more likely configuration.  This dependence is forged in the observables in which the parameters are more sensitive to the data.  From Section \ref{sec:experiment} we can learn that $m_\nu$ affects mainly observations with retarding energies close to the endpoint; on the contrary, $\alpha$ affects observations with retarding energies below $\sim 18560$ eV, whereas the offset in $E_0$ affects the observations of all the retarding energies.   Moreover, the observations affected by $m_\nu$ have less electrons arriving, therefore not only the constant backgrounds are more relevant, but also their relative Poisson uncertainties are larger.  This makes more difficult to determine $m_\nu$.  On the other hand, for retarding energies below $\sim 18560$ eV, the integrated spectrum is affected by $\alpha$ through the transmission function, which yields a relative modification.  However, here the integrated spectra are larger, and therefore have less relative Poisson uncertainty.  Since $m_\nu$ and $\alpha$ affect the integrated spectra in different regions of the retarding energy, in the posterior they see each other only through $E_0$.  That is, in the posterior they are {\it conditionally independent}.  We have verified that for fixed $E_0$, the posterior samples have independent $m_\nu$ and $\alpha$.

\begin{figure}[htbp]
    \centering
    \includegraphics[width=0.49\textwidth]{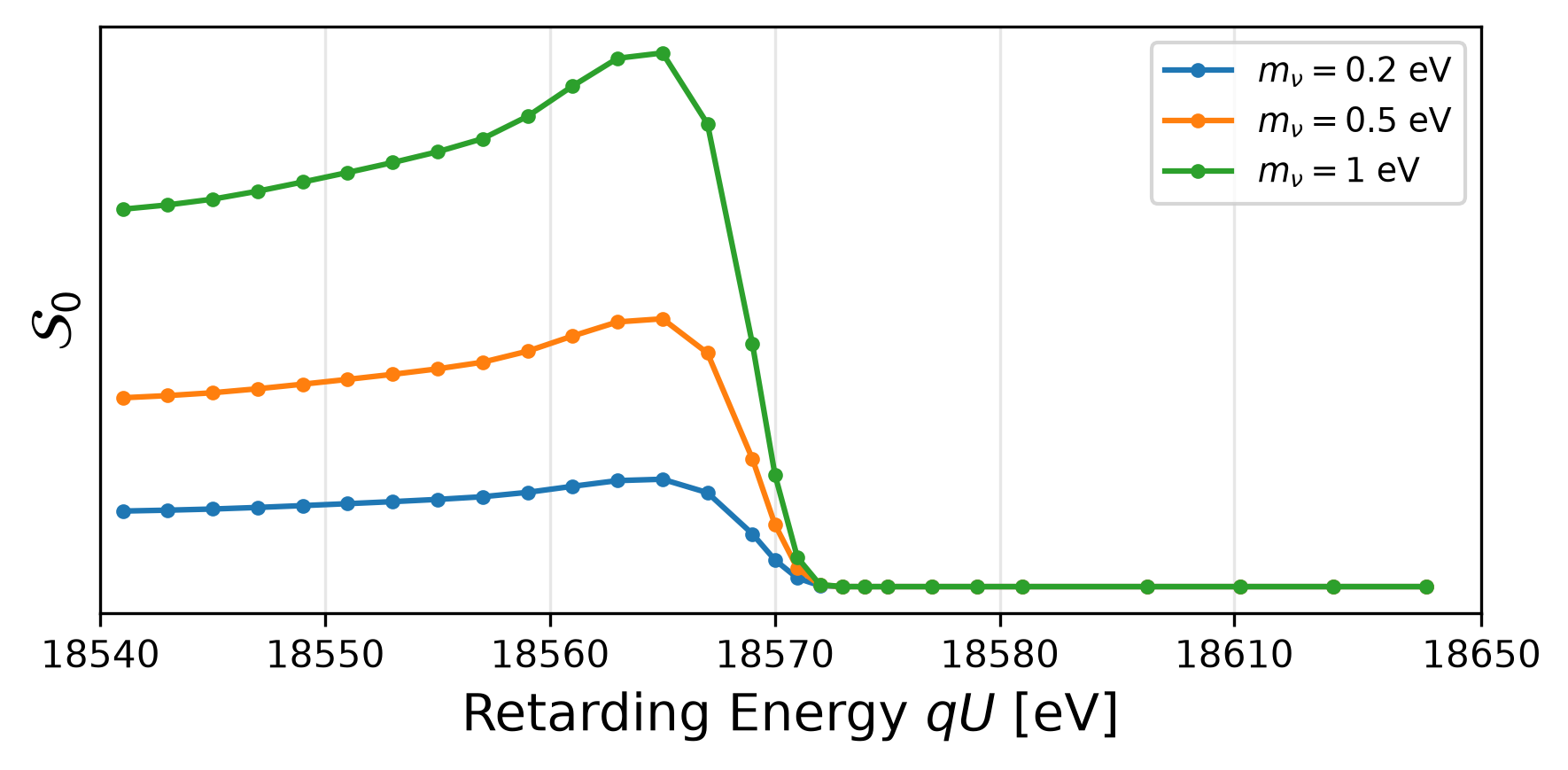}%
    \includegraphics[width=0.49\textwidth]{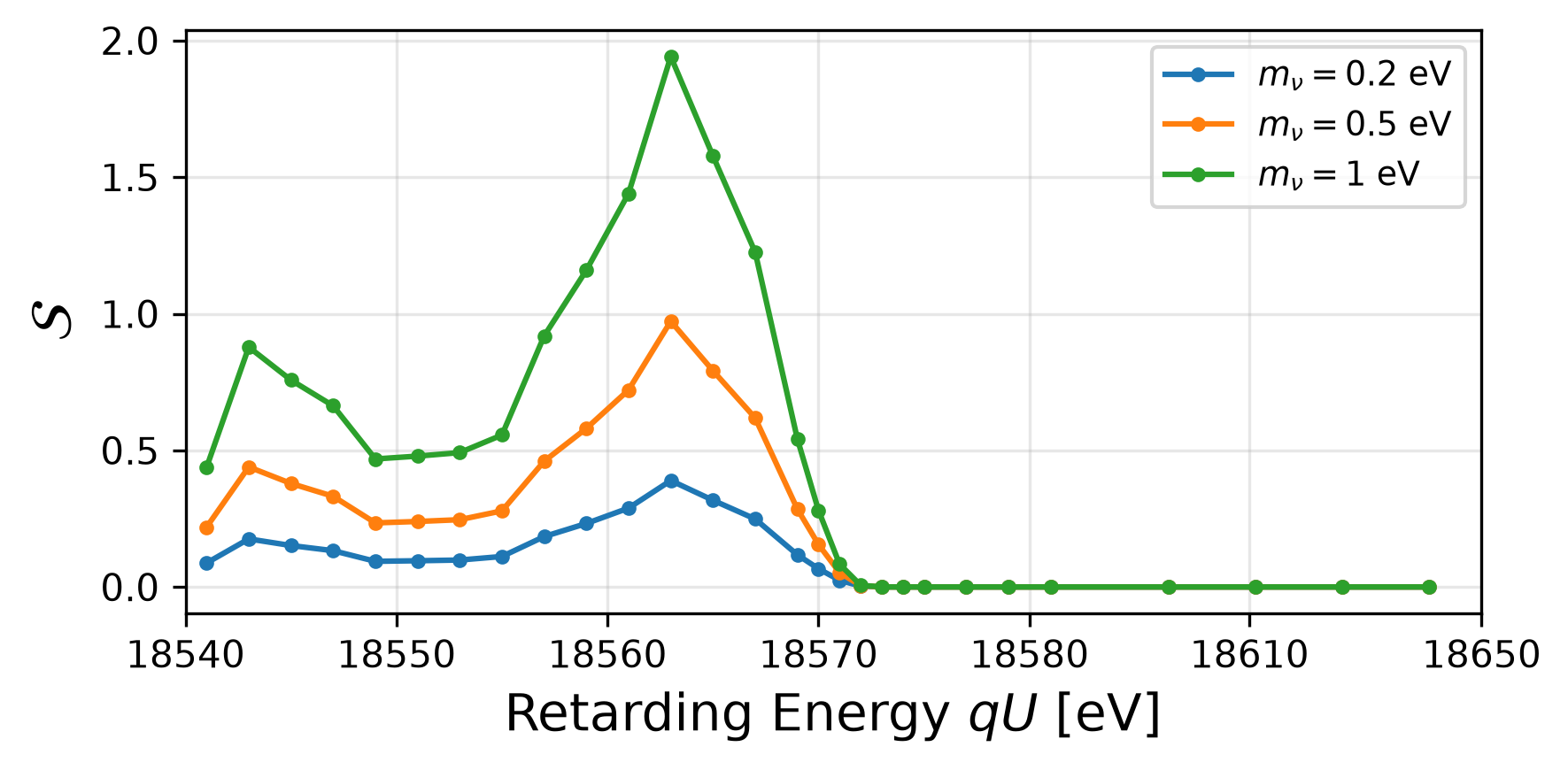}
    \par\nobreak
    \makebox[0.49\textwidth]{(a)}%
    \makebox[0.49\textwidth]{(b)}
    \par

    \caption{Expected significance as a function of the retarding energy within the simplified scenario in Eq.~\ref{eq:signal-background} and \ref{eq:significance}.  In (a) we use the MAP for the inferred parameters that represent the state of the system and assume equal measuring times for all retarding energies; whereas in (b) we use the true KATRIN times of observation for each setpoint.}
    \label{fig:significance}
\end{figure}

We can study a simplified scenario on the performance of each retarding energy in distinguishing a given neutrino mass.  If we disregard uncertainties in $\alpha$ and other parameters, then by analyzing the argument of the Poisson distribution in Eq.~\ref{likelihood}, we can divide $I_U$ into a signal component that depends on the neutrino mass, and a background component independent of it, as follows:
\begin{equation}
    A \,I_U + B = A \,(I(U, m_\nu=0) - \Delta I (U, m_\nu)) + B ;
\label{eq:signal-background}
\end{equation}
where we have defined $A=L/I_0$, we have dropped the retarding potential and patch indexes, and defined 
$$\Delta I (U, m_\nu)= I(U, m_\nu=0) - I(U, m_\nu)$$
as the signal that we are interested in measuring.  From Eq.~\ref{eq:signal-background}, therefore, the signal significance for a time observation lasting $\Delta t$ is 
\begin{equation}
    {\cal S} (U,m_\nu, \Delta t) =  \frac{A\, \Delta I (U, m_\nu)\, \sqrt{\Delta t}}{\sqrt{A\,I(U, m_\nu=0)  + B}} \equiv {\cal S}_0 \, \sqrt{\Delta t} .
    \label{eq:significance}
\end{equation}
From the above equation one can notice that if the retarding energy is too close to the endpoint, then the signal $\Delta I (U, m_\nu)$ is covered by the background $B$, whereas if the retarding energy is much lower than the endpoint, then the signal is covered by the bulk of the integrated spectrum, $I(U, m_\nu=0)$.  Hence, one can expect to find an optimal retarding energy in between.   We can use the MAP values for $A$ and the backgrounds, averaging over the patches, to assess --within this simplified scenario-- which is the best retarding energy for each $m_\nu$.  In Fig.~\ref{fig:significance}, we plot ${\cal S}_0$ and ${\cal S}$.  Here we observe that, as expected, there is an optimal retarding energy. Its location has a negligible dependence on $m_\nu$, and is around $qU_{optimal} \approx 18565$ eV.  By observing how ${\cal S}$ peaks in the most sensitive retarded potential indicated by ${\cal S}_0$, we can conclude that the observing times chosen by KATRIN seem to also maximize a sensitivity in this direction.

\subsection{Follow-up}
\label{followup}
The results presented so far are a first exploration of Bayesian probabilistic modeling techniques applied to public KATRIN's data.  The consolidation or shifts of these results require further work in terms of the probabilistic model.  Many of these tasks would benefit by adding computational resources, and most of them need more detailed understanding of the system and how to implement them in the probabilistic model.  We describe in the following paragraphs some further work on the presented model that would improve its robustness.

If the objective would be to have calibrated posteriors, then it would be required to include all parameters in the model and use calibrated priors for them.  It should be assessed whether including correlation between the parameters beyond first order multinormal, could improve the precision.  Also, Hamiltonian Monte Carlo could provide faster convergence, provided the model could be implemented in {\tt Stan}.  In any case, the computing resources needed for such a task goes beyond the authors' current possibilities.  Also in this direction one could consider adding the previous campaigns, although Penning traps should be incorporated into the model.

Another potential advantage in implementing a Bayesian model is to exploit hierarchies, since this usually provides more identifiability and convergence to the model.  For instance, one could craft a model for the magnetic field in each patch in such a way that there is a dependence on a single random variable and then 14 variations with some parameters to be learned with the data.  Then these magnetic fields become conditionally independent which could enhance the inference.  Similar arguments hold for other parameters.

Other direct improvements and simple to implement with more computing resources are adding bins to the curves, and adding parameters to the numerical {\tt spline} method.  The latter being an important RAM consumer when creating the grid. It would be interesting also to study different numerical methods.  In particular {\tt Stan} includes a built-in function for numerical integrals.  We have tried it with good perspectives, but the current {\tt spline} method resulted faster; at least in the current implementation.

From a statistical point of view, we have verified some of the diagnostics for the current model, as it is for instance the $\hat R$ computation for all the parameters \cite{bayesianworkflow}, which all yield below 1.01.   However, there are more diagnostic checks.  A good follow-up would be to simulate data and assess the models' abilities to extract the corresponding parameters.  Also important would be to perform a posterior predictive check \cite{bayesianworkflow} to assess how well the model explains the data.  It would also be interesting to assess how well the joint MAP model is in agreement with the Poisson uncertainties in the data.

Considering the fluctuations for small HDIs found in Figs.~\ref{fig:moneyplot} and~\ref{fig:moneyplots}, simulated datasets similar to the data and generated across a range of neutrino masses, including zero, would help to characterize the frequency and structure of these fluctuations and assess their dependence on the finite data or underlying physical parameters, in addition to also reflect other aspects of the model or inference procedure.

Finally, it is worth studying whether Model 3 offers an improvement over Model 2. In principle, including more data should improve inference, even if the additional data introduce a new source of uncertainty, provided that this uncertainty is correctly modeled. A potential problem arises, however, if the uncertainty associated with electron–tritium scattering is not adequately modeled or if a systematic bias remains unaccounted for. A more detailed study of this issue could therefore help improve inference on the neutrino mass.

Summarizing, the above are just a few ideas of how one could improve the current exploratory work.  The experiment is very sophisticated, the data is excellently measured and it is very well organized \cite{zenodo}, therefore there are plenty of very appealing paths to follow-up.

\section{Conclusions}
\label{sec:conclusions}

We have applied Bayesian probabilistic modeling to KATRIN KNM5 data to
explore spectral-model dependencies and their implications for neutrino-mass
inference. The framework introduces phenomenological flexibility in two
ingredients with substantial effects on the measured spectrum: the
electron--tritium scattering energy-loss distribution and the molecular
final-state distribution (FSD). The priors controlling these variations
are centered on nominal predictions but are not calibrated to independent
experimental or theoretical uncertainties. The resulting constraints
must therefore be interpreted as conditional on the adopted model and
priors.

We studied three model configurations. Model~1 follows KATRIN in treating
$m_\nu^2$ as a fit parameter that can take negative values through a
prescribed extension of the spectrum. This provides a limited consistency
check of our framework: the inferred mass-squared and endpoint-energy
constraints are broadly consistent with the corresponding KATRIN results,
despite differences in the statistical treatment and the parameters
allowed to vary. Model~2 instead treats $m_\nu$ as a physical parameter
with prior support restricted to $m_\nu\geq 0$, dispensing with the
negative-mass-squared extension. Its marginalized mass posterior has
substantial density near zero, and its $90\%$ highest-density interval
(HDI) yields a constraint broadly consistent with KATRIN's reported
limit.

Model~3 applies the physical-mass formulation to a near-endpoint subset
of the data, selected to suppress contributions from inelastically
scattered signal electrons. This reduces sensitivity to the shape of the
scattering energy-loss distribution and restricts the relevant FSD
variations to the lowest-energy component. Despite using fewer
measurements, this configuration yields a $90\%$ mass HDI similar to
that of Model~2, together with compatible endpoint-energy constraints.
This comparison motivates further investigation of the trade-off between
the information supplied by a broader measurement range and the
additional modeling uncertainties associated with it. The present
results do not establish that the restricted analysis is more precise
or less biased; such an assessment requires dedicated studies with
simulated data and alternative uncertainty models.

Beyond the marginal mass constraints, the joint posterior provides
insight into parameter dependencies and alternative descriptions of the
measured spectrum. In particular, imposing the physical mass boundary
is accompanied by a shift in the inferred scattering energy-loss
distribution toward smaller losses. The spectra evaluated at the joint
maximum a posteriori estimates of the three models are nearly
indistinguishable over the near-endpoint range shown, illustrating how
different parameter combinations can produce similar spectral
predictions. These dependencies are useful for identifying which
modeling assumptions and external constraints deserve closer scrutiny.

The comparison of two mass priors gives similar $90\%$ HDIs within the
limited alternatives explored. At lower enclosed probabilities, the
estimated HDIs exhibit seed-dependent fluctuations, to which we assign
no physical significance. Establishing the robustness of the mass
constraints requires broader prior-sensitivity tests, numerical and
sampling checks, and validation of the model against observed and
simulated data.

This work constitutes an initial exploratory analysis.  It illustrates how Bayesian probabilistic modeling can be used to
investigate spectral assumptions, expose parameter dependencies, and
compare analyses with different sensitivities to systematic effects.
The extensions discussed above provide a path toward determining which
of these findings persist beyond the assumptions adopted here.

\begin{acknowledgments}
We acknowledge the KATRIN Collaboration's outstanding achievements in the design, construction, and precision operation of the experiment. We are particularly grateful for their commitment to open science through the public release and clear documentation of their data, which made this study possible. We thank S.~Jaroslav and A.~Lokhov for valuable and fruitful conversations.

We also thank M.~Szewc, C. Margoissian and F.~Ravanedo for insightful discussions. E.A.~thanks the participants of the Voyages Beyond the SM Institute, where this work was presented and discussed in depth. We acknowledge the use of computing resources made available by the Buenos Aires Province Technology Research Funding (FITBA).
\end{acknowledgments}

\appendix

\section{Numeric implementation in STAN}
\label{spline}
Direct numerical evaluation of the spectral integrals entering \Eq{I_U} at every step of Hamiltonian Monte Carlo would entail a substantial computational cost. We therefore precompute the contribution of a single final state, without its probability weight, and interpolate this contribution during posterior sampling. Introducing the effective endpoint $\mathcal{E}=E_0-V_l$, we define
\begin{equation}
\mathcal{I}_{jp}(\mathcal{E},m_\nu^2,\alpha)
=
\int_{qU_{jp}}^{E_{\max}(\mathcal{E},m_\nu^2)}
S_0(E;\mathcal{E},m_\nu^2)\,
\mathcal{T}_p(E,qU_{jp};\alpha)\,\mathrm{d}E ,
\label{eq:elementary-integral}
\end{equation}
where $qU_{jp}$ is the effective retarding energy at setpoint $j$ in detector patch $p$, including the patch-dependent voltage offset, and $S_0$ denotes the beta-decay spectral contribution before multiplication by the final-state probability and the overall signal normalization. The effective transmission function $\mathcal{T}_p$ includes the electron-transport effects retained in our model and depends on the scattering parameter $\alpha$. The upper integration limit $E_{\max}(\mathcal{E},m_\nu^2)$ and the functional form of $S_0$ for negative $m_\nu^2$ follow the spectral extension specified in \Eq{eq:extension}; for $m_\nu^2 \ge 0$, the limit reduces to the physical endpoint $E_{\max}=\mathcal{E}-\sqrt{m_\nu^2}$. Contributions with no allowed integration interval (where $qU_{jp} > E_{\max}$) are set to zero. For each setpoint and patch, we evaluate \Eq{eq:elementary-integral} on a grid in $\mathcal{E}$ and $m_\nu^2$ at discrete values of $\alpha$. Since the excitation energy enters through the shift $\mathcal{E}=E_0-V_l$, the same tables can be used for different FSD shapes: their probability weights are evaluated during sampling and applied when summing over final states, rather than fixed in the precomputed integrals.

For each setpoint, detector patch, and scattering layer $\alpha_a$, we construct a bicubic Hermite interpolant on the non-uniform grid in $(\mathcal{E},m_\nu^2)$. Within a cell bounded by endpoint nodes $\mathcal{E}_i,\mathcal{E}_{i+1}$ and squared-mass nodes $M_b,M_{b+1}$, we introduce the dimensionless coordinates
\begin{equation}
t=\frac{\mathcal{E}-\mathcal{E}_i}{\mathcal{E}_{i+1}-\mathcal{E}_i},
\qquad
u=\frac{m_\nu^2-M_b}{M_{b+1}-M_b},
\label{eq:hermite-coordinates}
\end{equation}
and approximate the elementary integral by
\begin{equation}
\widetilde{\mathcal{I}}_{jp,a}(\mathcal{E},m_\nu^2)
=
\sum_{r=0}^{3}\sum_{s=0}^{3}c_{rs}\,t^r u^s ,
\label{eq:hermite-interpolant}
\end{equation}
where the dependence of the coefficients on the cell, setpoint, patch, and scattering layer is left implicit. The 16 coefficients are determined by the integral values, the first derivatives with respect to both coordinates, and the mixed derivative at the four vertices of the cell. These derivatives are estimated from the tabulated integrals using finite differences that account for the non-uniform grid spacing. All coefficients are computed before sampling and supplied to {\tt Stan} as fixed data. Since neighboring cells share the same nodal values and derivative estimates, the Hermite construction yields an interpolant with continuous first derivatives (${\cal C}^1$) in $\mathcal{E}$ and $m_\nu^2$, before the positivity prescription described below is applied.

During sampling, values of the scattering parameter between consecutive layers, $\alpha_a\leq\alpha\leq\alpha_{a+1}$, are evaluated by linear interpolation,
\begin{equation}
\widetilde{\mathcal{I}}_{jp}(\mathcal{E},m_\nu^2,\alpha)
=
(1-w_\alpha)\widetilde{\mathcal{I}}_{jp,a}(\mathcal{E},m_\nu^2)
+
w_\alpha\widetilde{\mathcal{I}}_{jp,a+1}(\mathcal{E},m_\nu^2),
\qquad
w_\alpha=\frac{\alpha-\alpha_a}{\alpha_{a+1}-\alpha_a}.
\label{eq:alpha-interpolation}
\end{equation}
Since bicubic Hermite interpolation does not guarantee positivity between nodes, negative interpolated contributions are set to zero before summing over final states. This clipping operation can introduce additional discontinuities
in the first derivatives at zero crossings. Consequently, the full
numerical approximation is continuous but is not guaranteed to be
globally ${\cal C}^1$. The resulting spectral integral for each setpoint and patch is
\begin{equation}
I_{jp}
=
\sum_l P_l\,
\max\!\left[
\widetilde{\mathcal{I}}_{jp}(E_0-V_l,m_\nu^2,\alpha),\,0
\right],
\label{eq:interpolated-fsd-sum}
\end{equation}
where the discrete probabilities $P_l$ are computed from the current FSD parameters and normalized to unity on the fixed excitation-energy grid. The signal normalization, patch-dependent backgrounds, relative efficiencies, and measurement times are then applied to obtain the expected Poisson counts. Parameter domains are restricted so that all evaluations, including the shifted endpoints $E_0-V_l$, remain within the tabulated domain, avoiding extrapolation. The linear treatment of $\alpha$ is a computational compromise adopted to limit the cost of precomputation, storage, and evaluation. Although the interpolant is continuous across scattering layers, its derivative with respect to $\alpha$ need not be continuous there. A tricubic Hermite construction could extend the ${\cal C}^1$
interpolation to all three coordinates before positivity clipping,
at the cost of additional derivative estimates and interpolation
coefficients. The clipping prescription would nevertheless retain
the possibility of non-differentiable zero crossings.

To provide a rough assessment of the numerical accuracy of the tabulated approximation, we compare the interpolated predictions with direct numerical evaluations at a given choice of parameters.  A more robust assessment should scan over all parameters and retarding energies, which would need considerable more resources.  We express the discrepancies on the statistical scale of the measurement by converting both predictions into expected counts,

\begin{equation}
\mu^x_{jp}
=
t_{j}\eta_{jp}
\left[A\mathcal{I}^x_{jp}+B_p\right],
\qquad
x\in\{\mathrm{interp},\mathrm{ref}\},
\label{eq:validation-expected-counts}
\end{equation}
where $t_{j}$ is the measurement time, $\eta_{jp}$ is the relative efficiency, and the signal normalization $A$ and background rate $B_p$ are held fixed between evaluations. We then define
\begin{equation}
|z_{jp}|
=
\frac{
|\mu^{\mathrm{interp}}_{jp}-\mu^{\mathrm{ref}}_{jp}|
}{
\sqrt{\mu^{\mathrm{ref}}_{jp}}
}.
\label{eq:poisson-scaled-discrepancy}
\end{equation}

Since a Poisson distribution with mean $\mu^{\mathrm{ref}}_{jp}$ has standard deviation $\sqrt{\mu^{\mathrm{ref}}_{jp}}$, this quantity measures the separation between the two numerical predictions in units of the expected Poisson fluctuation, rather than their agreement with the observed counts.

\begin{figure}[H]
    \centering
    \includegraphics[width=0.5\linewidth]{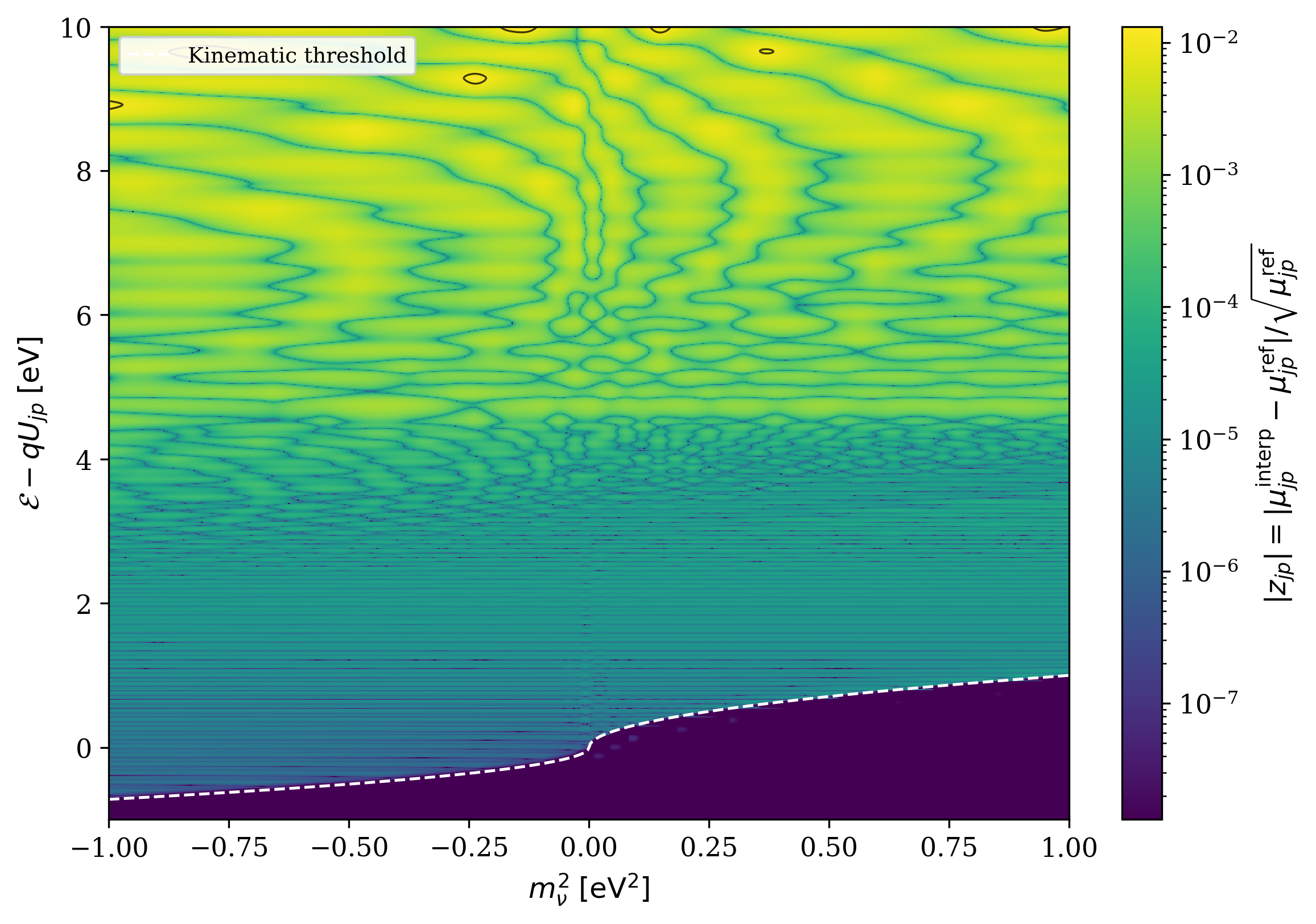}
    \caption{Discrepancy between interpolated and reference predictions, expressed in units of the reference Poisson standard deviation, as a function of $m_\nu^2$ and $\mathcal{E}-qU_{jp}$ for a fixed setpoint and detector patch at $\alpha=0$. The dashed line marks the kinematic threshold.}
    \label{fig:interpolation-validation}
\end{figure}

Figure~\ref{fig:interpolation-validation} shows this discrepancy as a function of $m_\nu^2$ and the effective endpoint relative to the retarding energy, $\mathcal{E}-qU_{jp}$, for a fixed setpoint and detector patch at $\alpha=0$. The dashed line marks the kinematic threshold, below which the reference spectral integral vanishes. Throughout the displayed domain, the separation remains of order $10^{-2}$ Poisson standard deviations or smaller, with the largest discrepancies occurring at higher excess energies. Near the threshold, where a small reference integral can lead to large local relative errors, the discrepancy remains small on the Poisson scale. Thus, for the configuration, exposure, and fixed normalization and background considered here, the numerical differences are small compared with the expected statistical fluctuations. 

\section{Additional details for the inference problem}
\label{details}
\begin{figure}[htbp]
    \centering
    \includegraphics[width=0.48\textwidth]{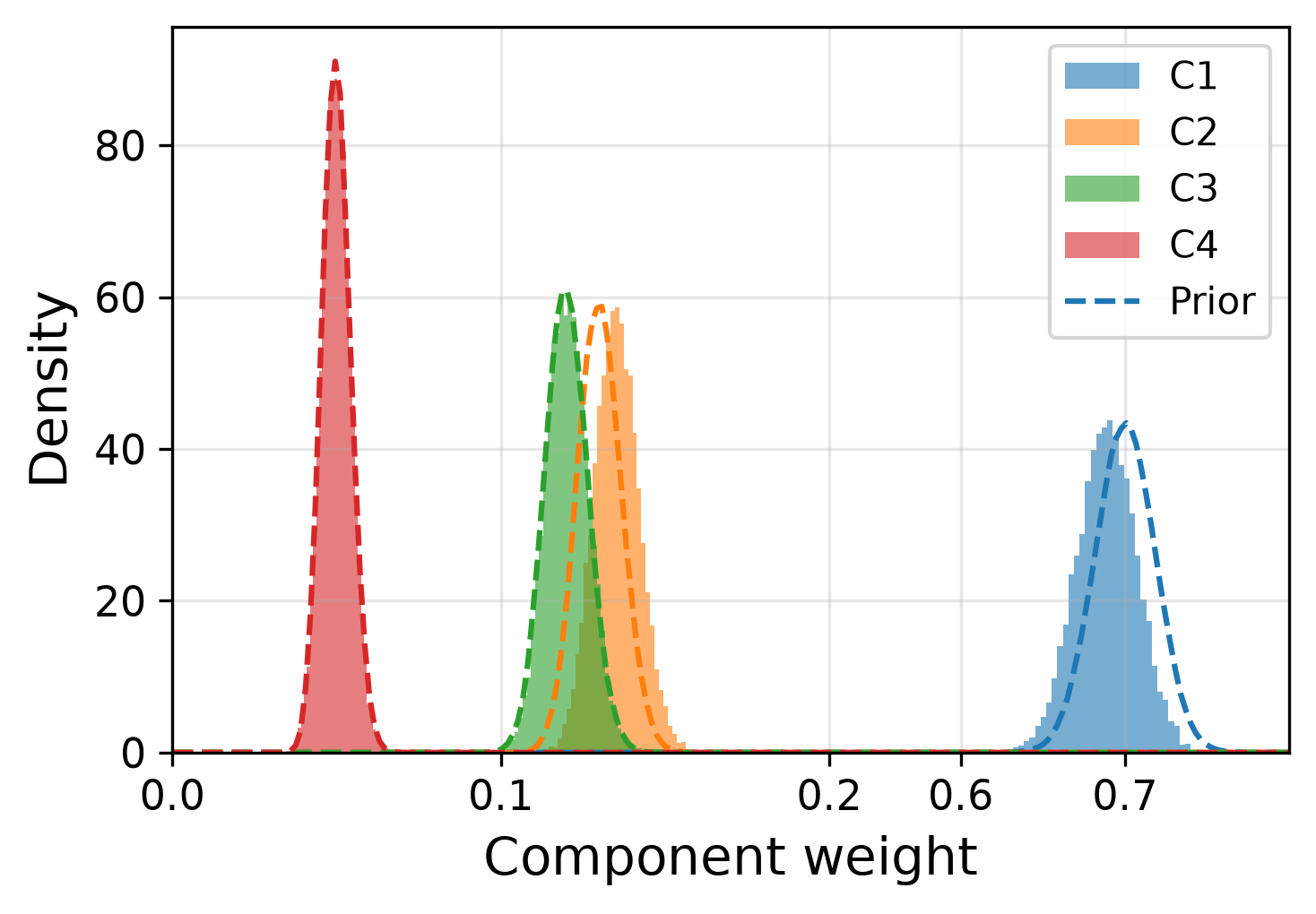}%
    \hfill
    \includegraphics[width=0.48\textwidth]{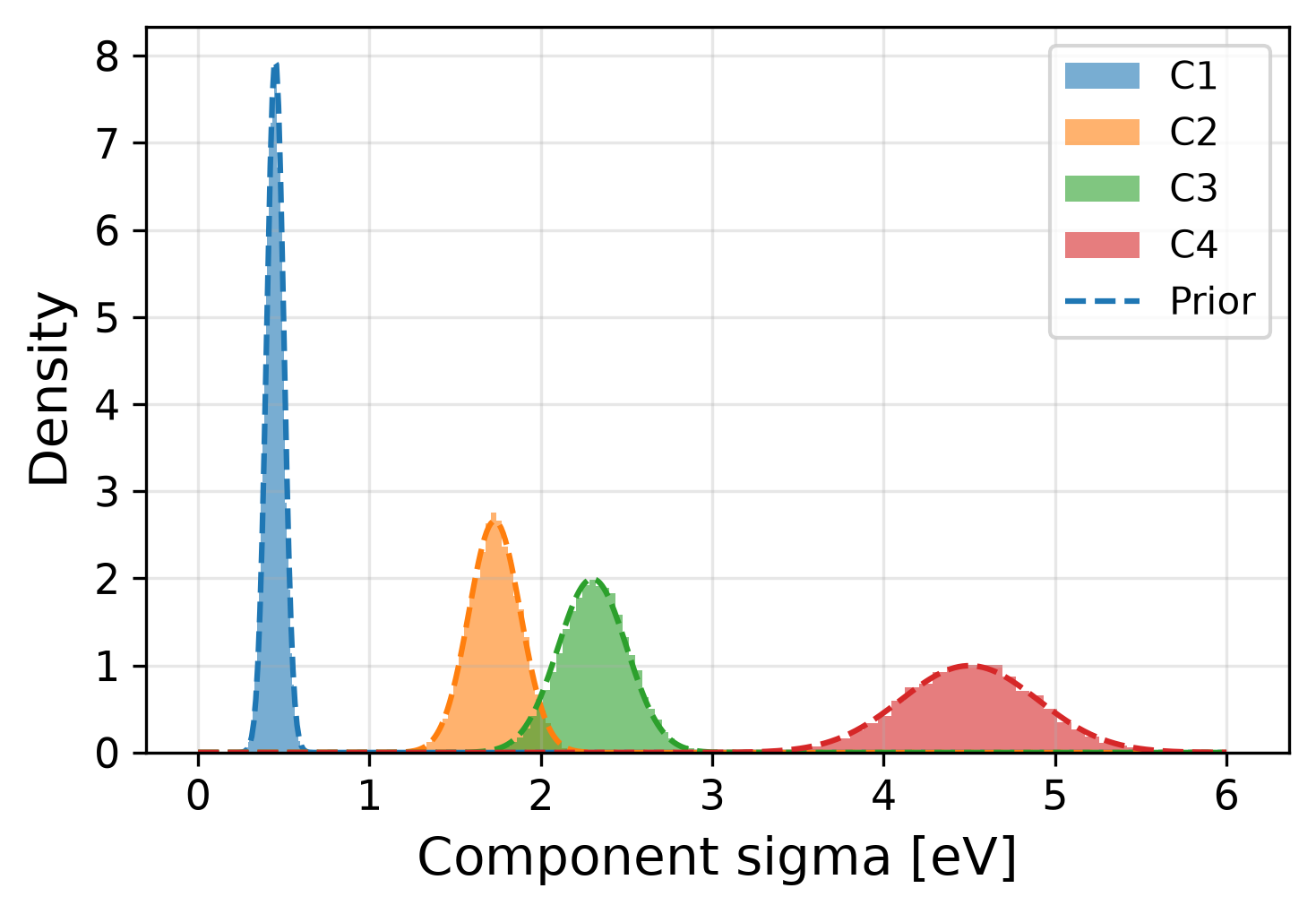}
    \par\nobreak
    \makebox[0.48\textwidth]{(a)}%
    \hfill
    \makebox[0.48\textwidth]{(b)}
    \par\medskip
    \includegraphics[width=0.48\textwidth]{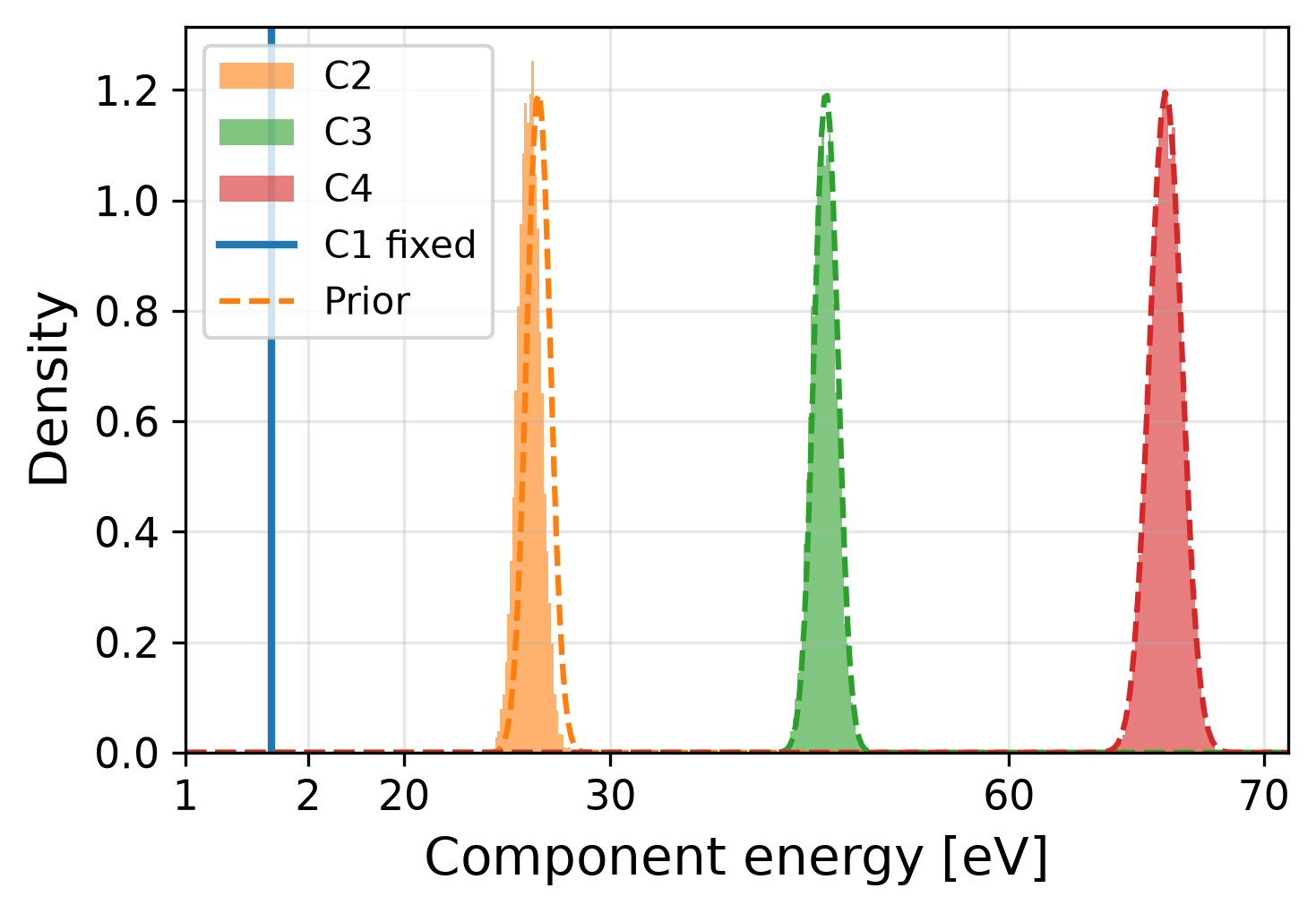}%
    \hfill
    \includegraphics[width=0.48\textwidth]{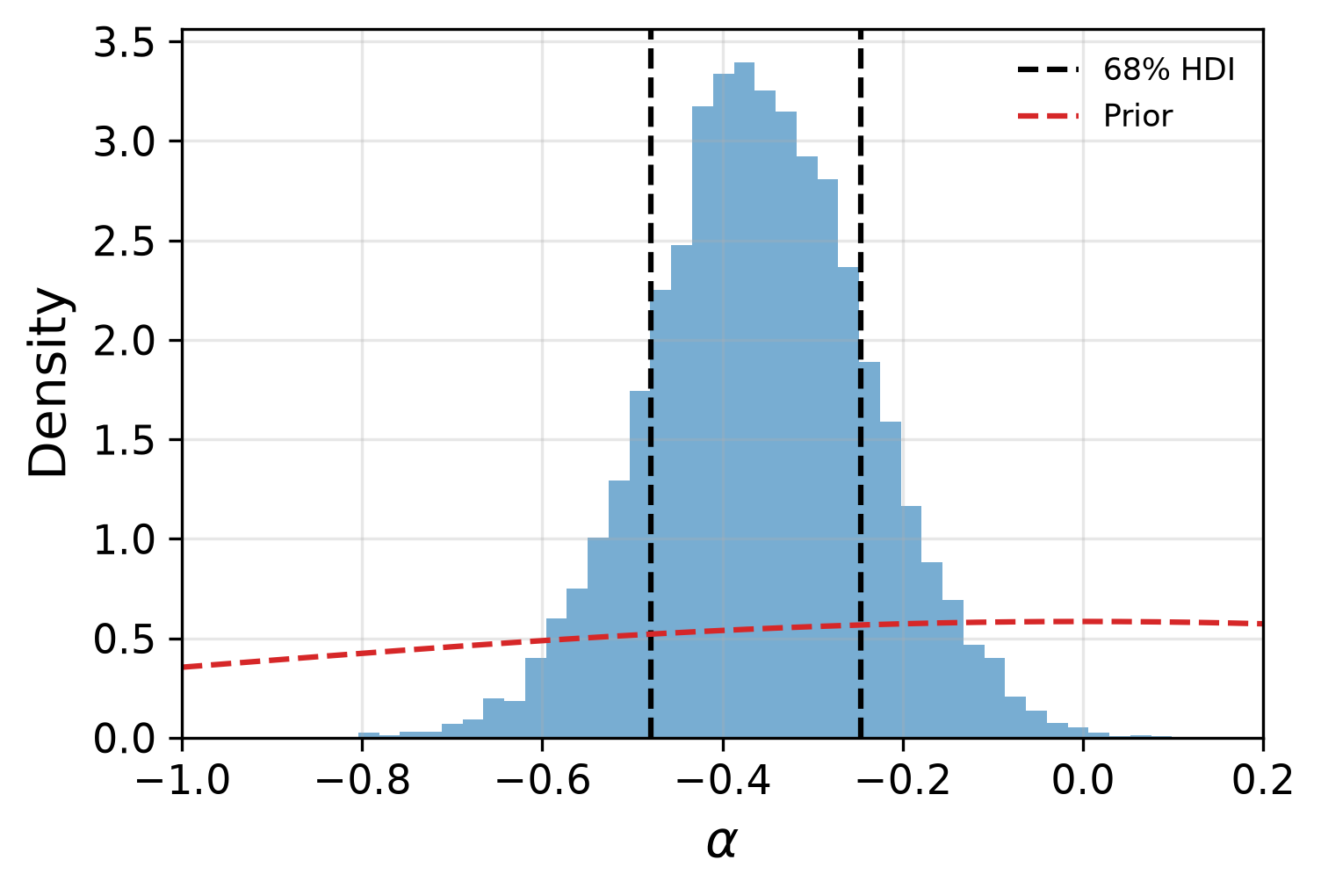}
    \par\nobreak
    \makebox[0.48\textwidth]{(c)}%
    \hfill
    \makebox[0.48\textwidth]{(d)}
    \par
    \caption{Details in the parameter inference corresponding to the model that partially validates against KATRIN, Fig.~\ref{fig:validation}}
    \label{fig:detailed-inference-validation}
\end{figure}

\begin{figure}[htbp]
    \centering
    \includegraphics[width=0.48\textwidth]{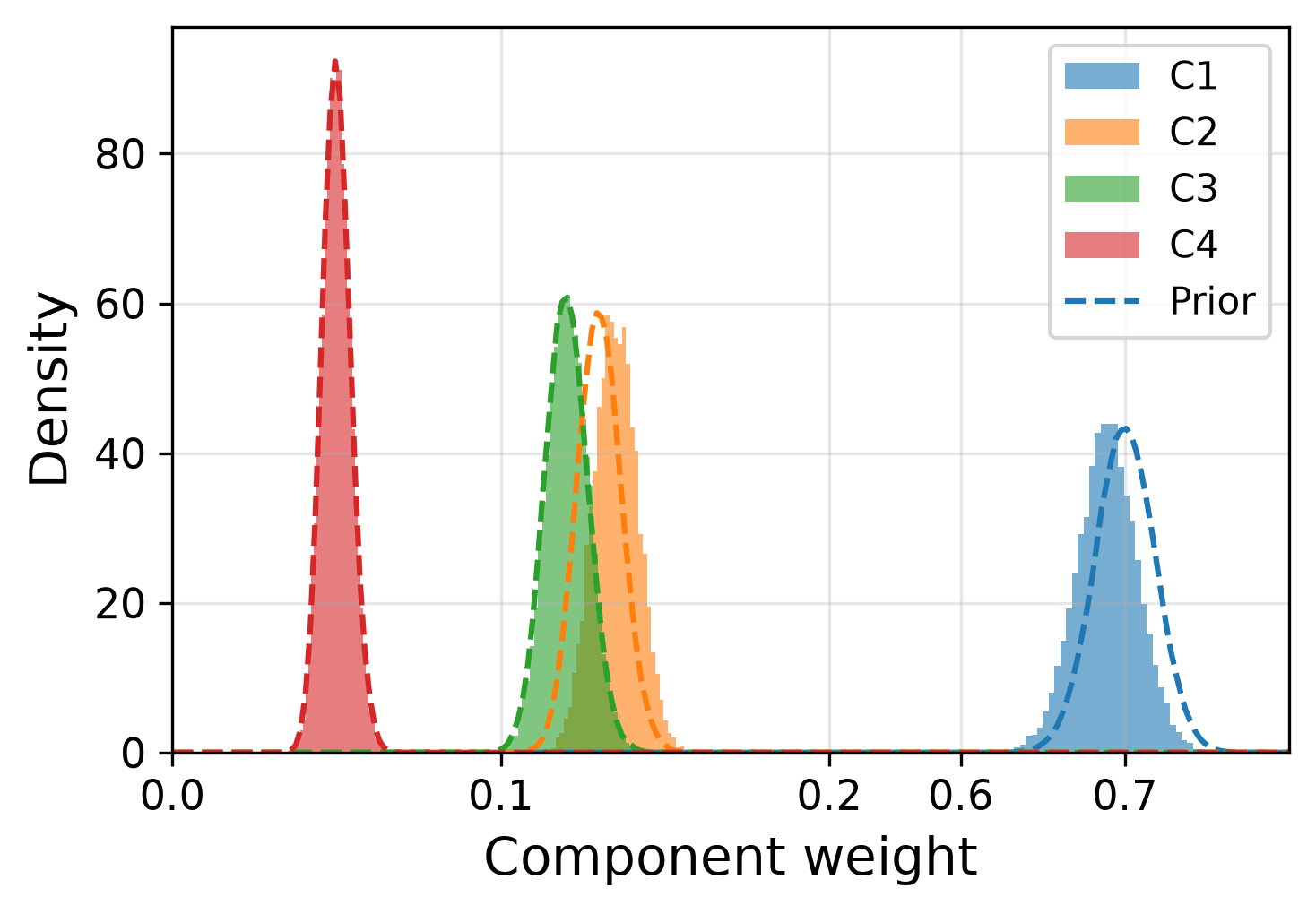}%
    \hfill
    \includegraphics[width=0.48\textwidth]{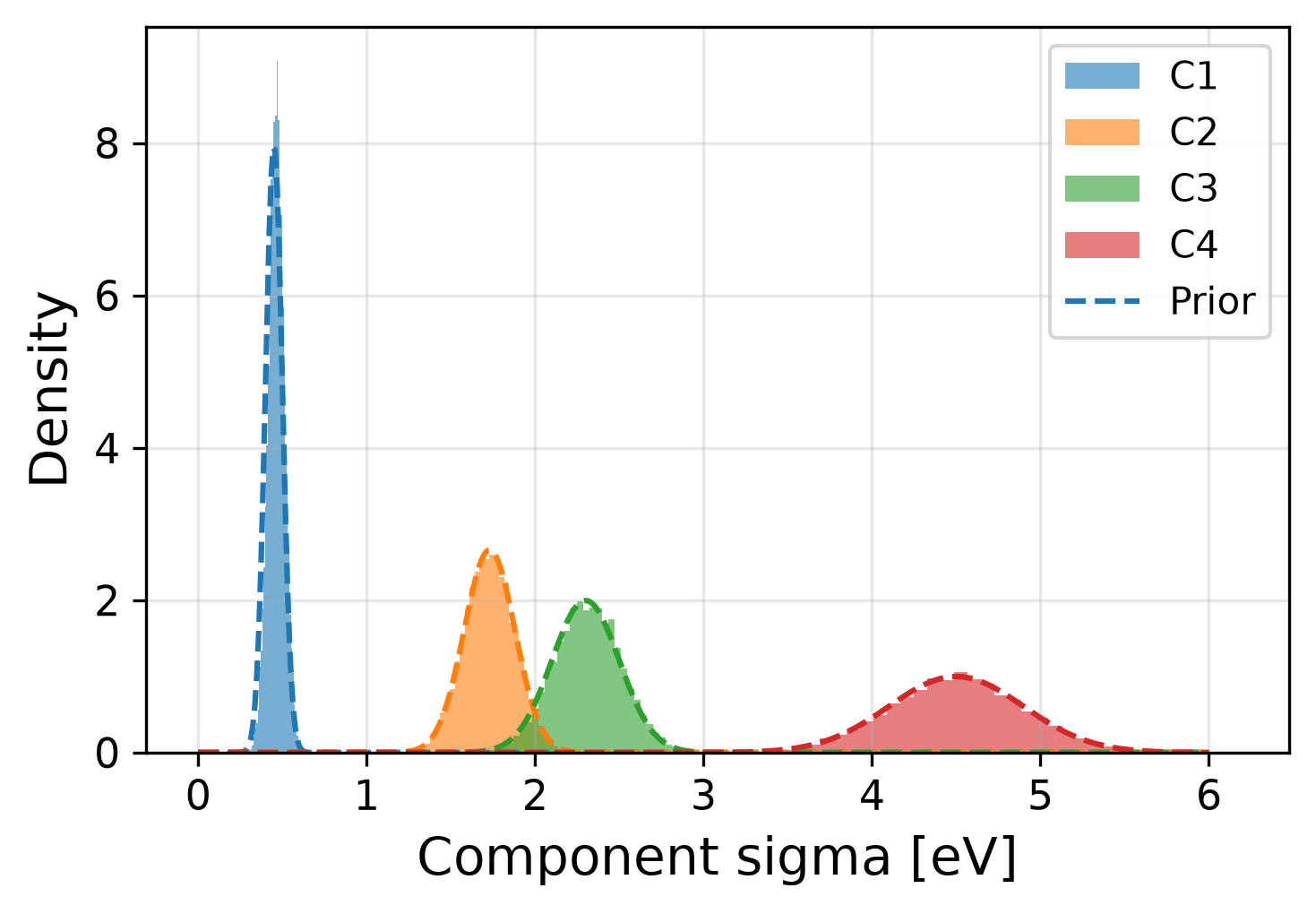}
    \par\nobreak
    \makebox[0.48\textwidth]{(a)}%
    \hfill
    \makebox[0.48\textwidth]{(b)}
    \par\medskip
    \includegraphics[width=0.48\textwidth]{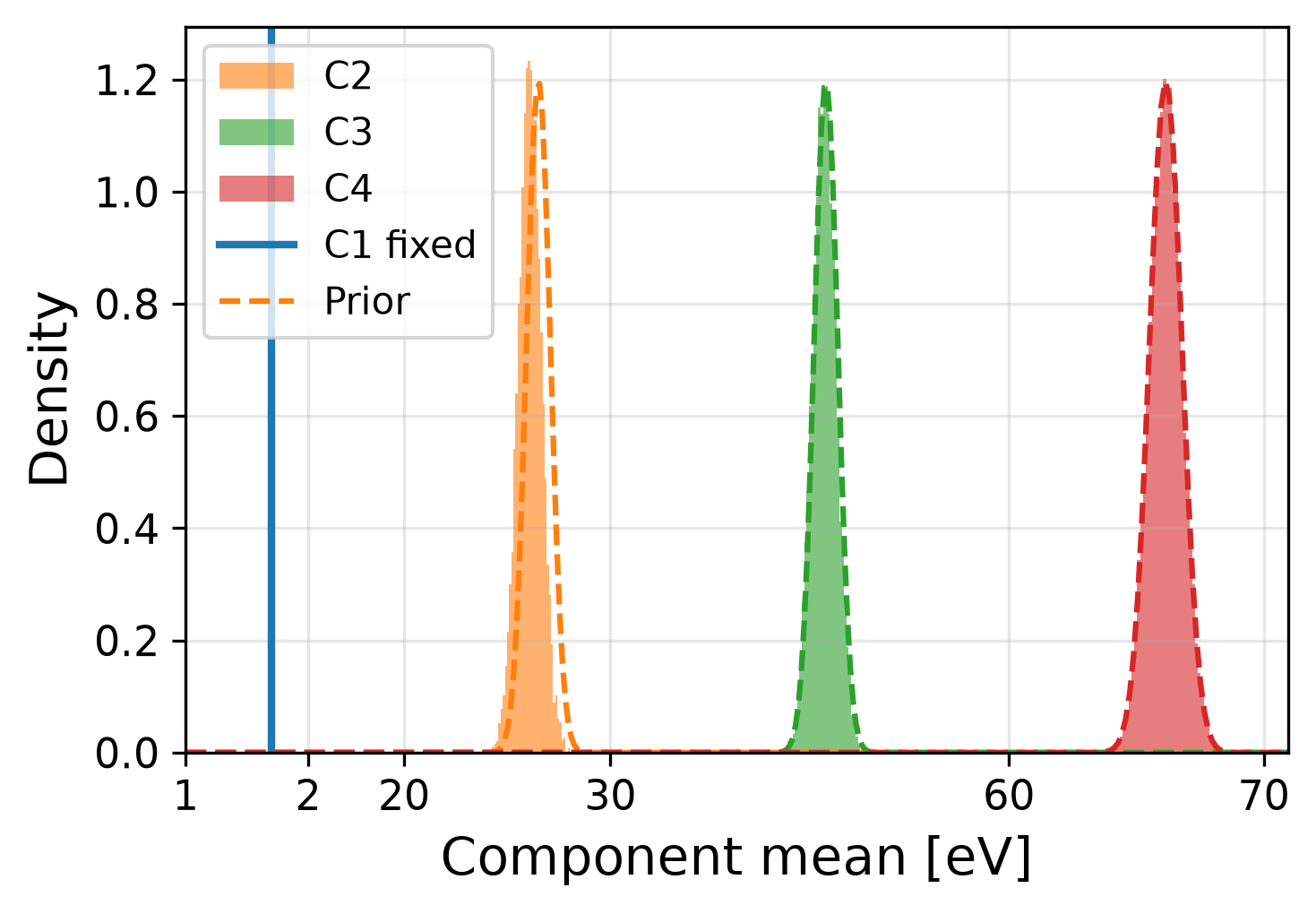}%
    \hfill
    \includegraphics[width=0.48\textwidth]{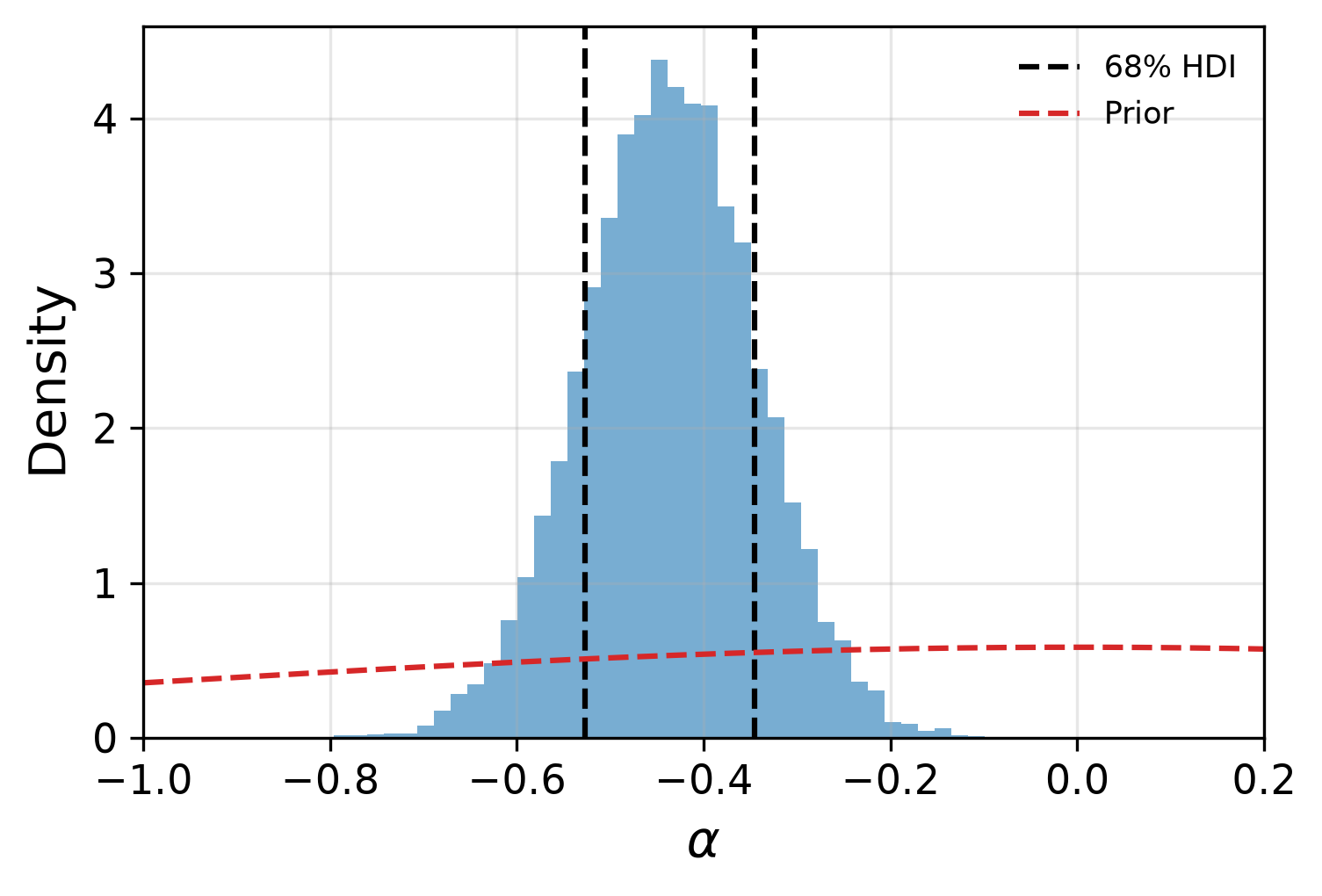}
    \par\nobreak
    \makebox[0.48\textwidth]{(c)}%
    \hfill
    \makebox[0.48\textwidth]{(d)}
    \par
\caption{Details in the parameter inference corresponding to the main model in this article, Fig.~\ref{fig:results0}}    
\label{fig:detailed-inference-results}
\end{figure}

\begin{figure}[htbp]
    \centering
    \includegraphics[width=0.48\textwidth]{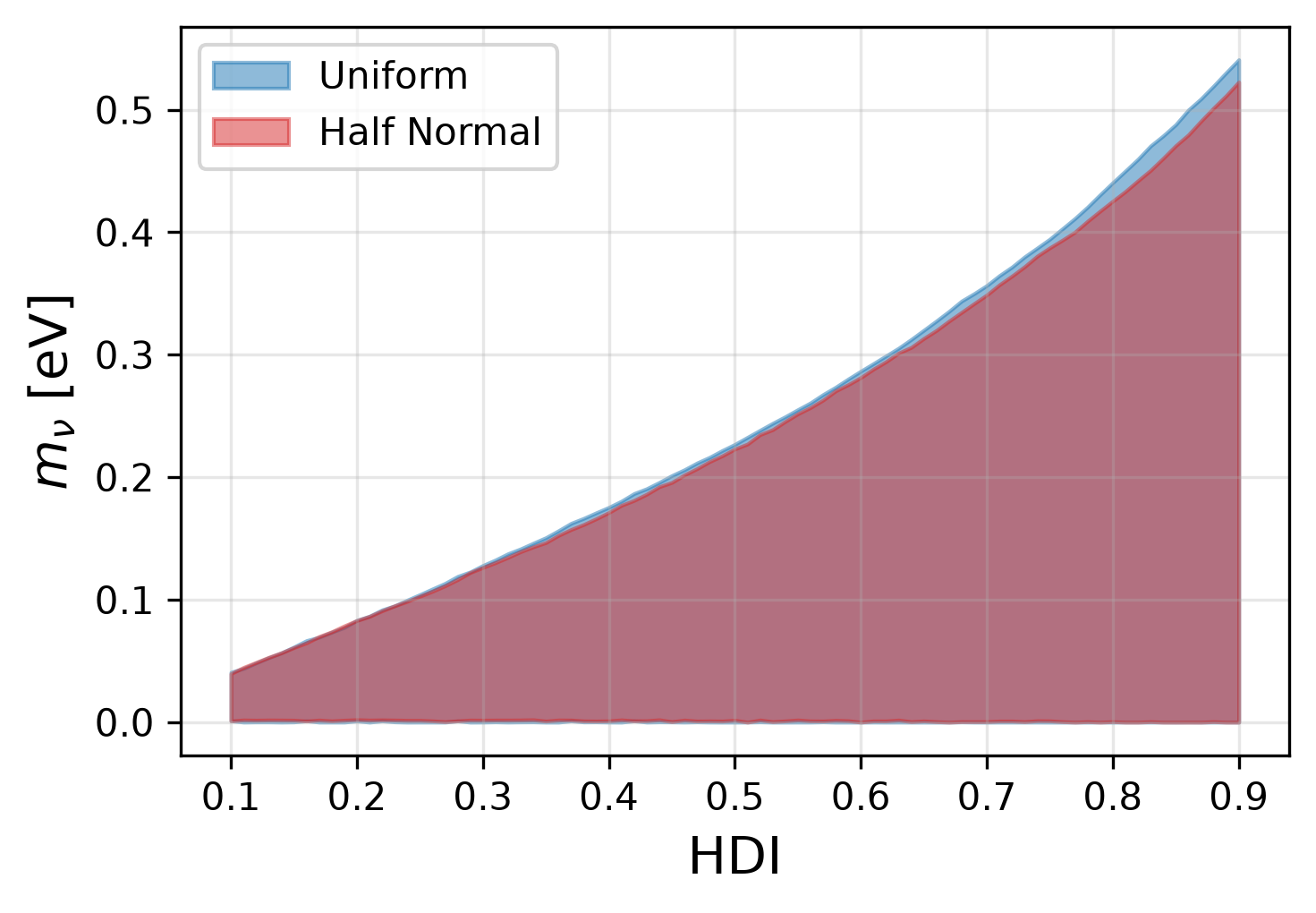}%
    \hfill
    \includegraphics[width=0.48\textwidth]{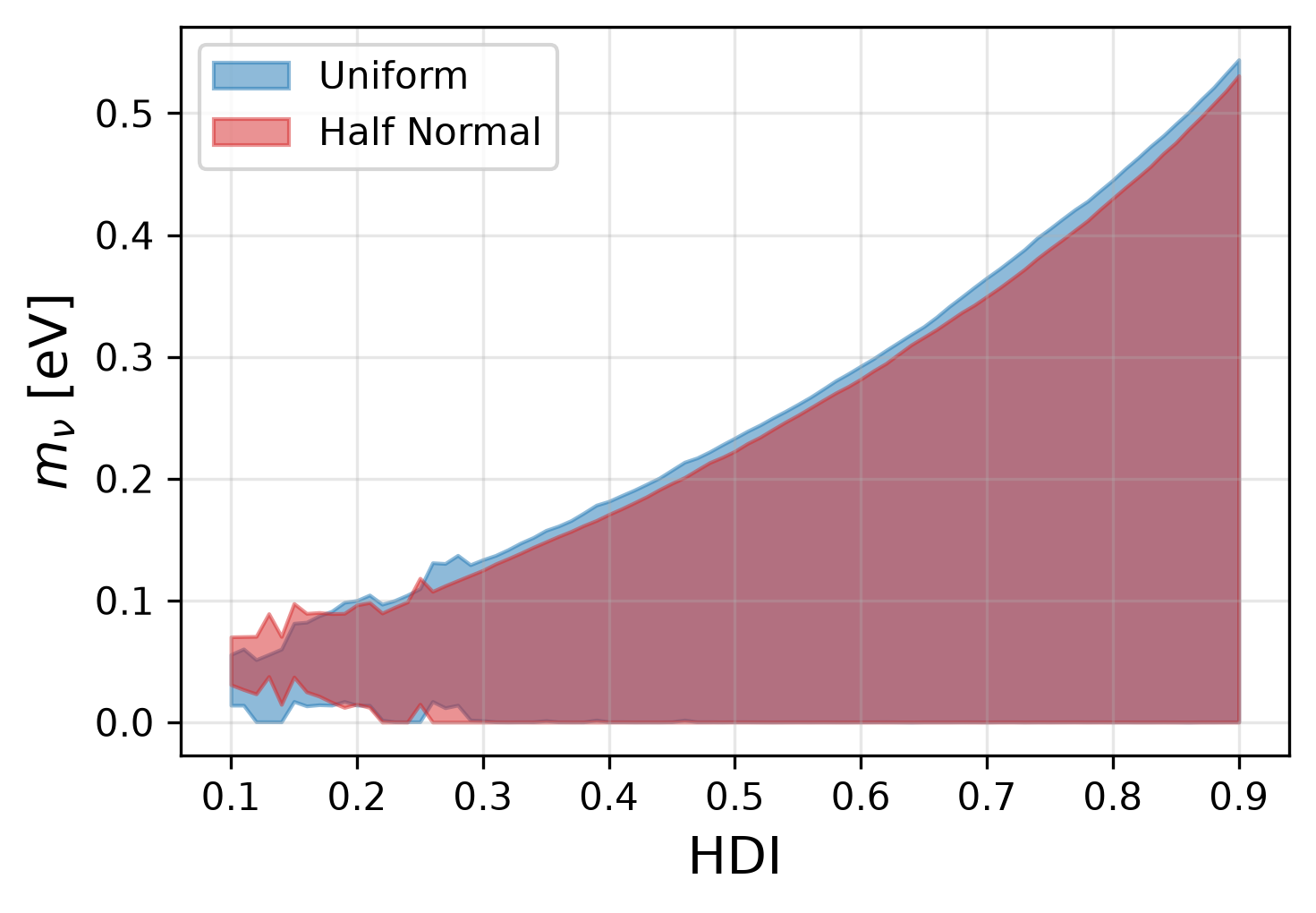}
    \par\nobreak
	\makebox[0.48\textwidth]{Seed 12 (Model 2)}%
    \hfill
	\makebox[0.48\textwidth]{Seed 123 (Model 2)}
    \par\medskip
    \includegraphics[width=0.48\textwidth]{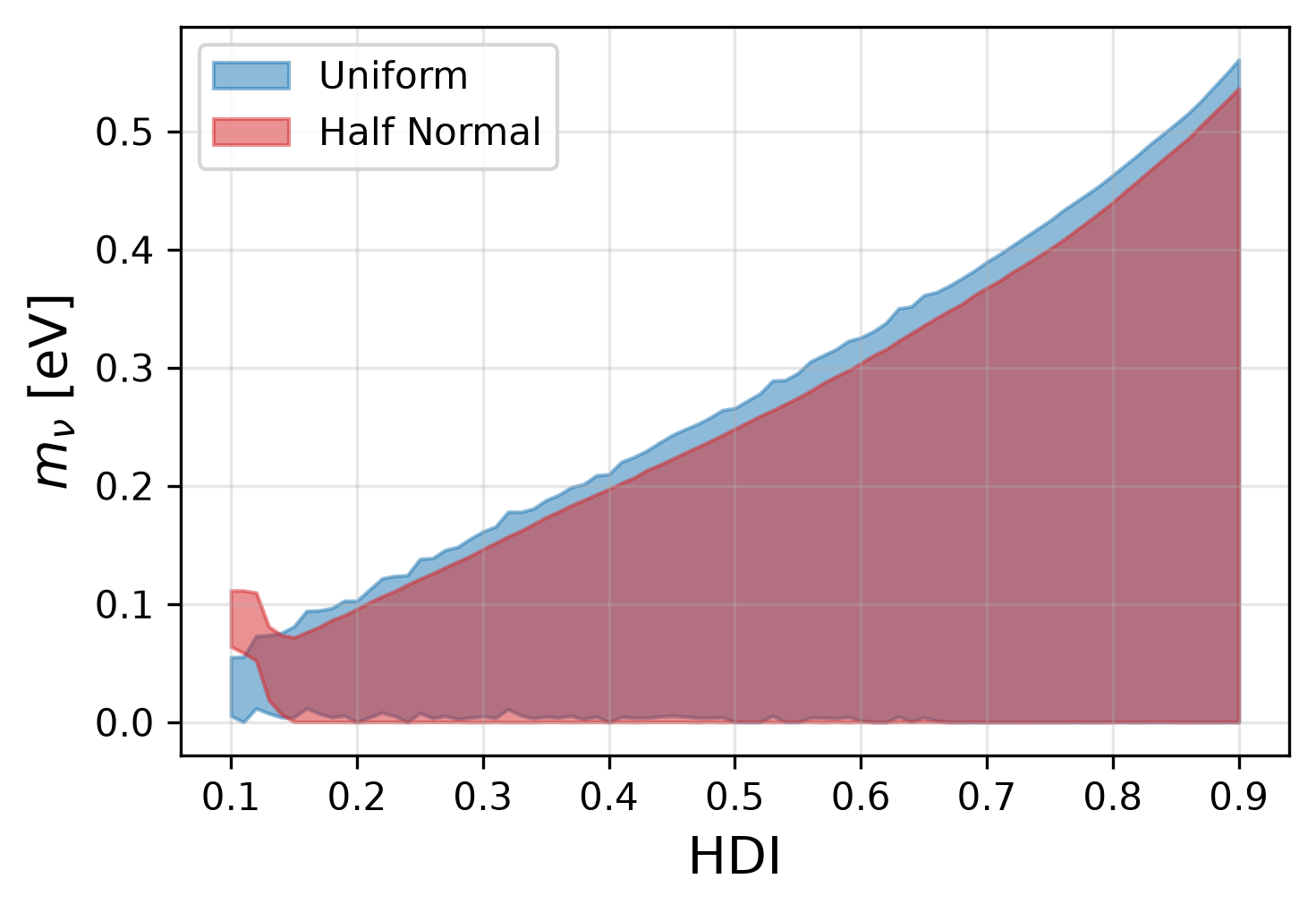}%
    \hfill
    \includegraphics[width=0.48\textwidth]{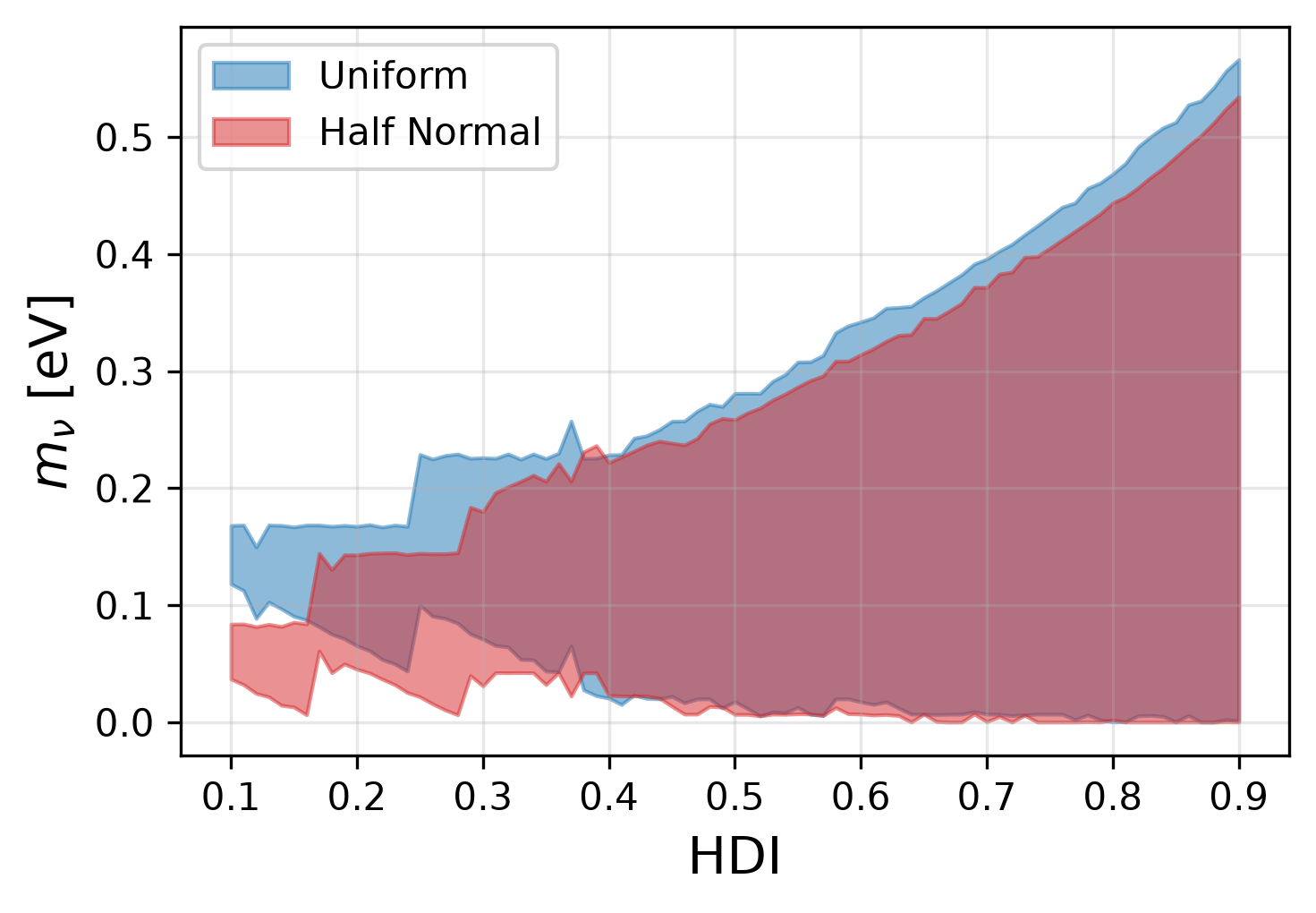}
    \par\nobreak
	\makebox[0.48\textwidth]{Seed 12 (Model 3)}%
    \hfill
	\makebox[0.48\textwidth]{Seed 123 (Model 3)}
    \par
    \caption{$m_\nu$ credibility as a function of the HDI intervals, as in Fig.~\ref{fig:moneyplot} but including both priors in each plot and for different random seeds.}
    \label{fig:moneyplots}
\end{figure}

We show in Figs.~\ref{fig:detailed-inference-validation} and \ref{fig:detailed-inference-results} the details on the priors and posteriors for other relevant parameters in the models inferred in section \ref{sec:results}.  In Fig.~\ref{fig:moneyplots} we show an HDI study for different random seeds to assess the robustness of the results.


\bibliography{biblio}
\end{document}